\documentclass[12pt,twoside]{article}
\pdfoutput=1
\usepackage{amsmath,amsfonts,physics,amssymb,amsthm,amssymb,bbm,bm}
\usepackage{pdfsync}
\usepackage{graphicx,import,wrapfig}
\usepackage[utf8]{inputenc}
\usepackage{CJKutf8}
\usepackage{empheq}
\usepackage[all]{xy}
\usepackage{stmaryrd}
\usepackage{rotating}
\usepackage[dvipsnames,x11names]{xcolor}  
\usepackage{slashed}
\usepackage{cancel}
\usepackage{array, makecell} %
\usepackage{comment}
\usepackage{tikz-cd}
\usetikzlibrary{positioning}
\usepackage{hhline}
\usepackage{cancel}
\usepackage{pifont}
\usepackage{dsfont}
\usepackage{stackengine}
\usepackage[breakable]{tcolorbox}
\usepackage{mathrsfs}
\usepackage{booktabs}
\usepackage{float}
\usepackage{changepage}
\usepackage[normalem]{ulem}
\usepackage{abraces}
\usepackage{multicol}
\usepackage[12pt]{moresize}
\usetikzlibrary{shapes.geometric,calc}

\usepackage{tensor}
\usepackage{makeidx}
\usepackage{caption}
\usepackage{titlesec}
\usepackage{leftidx}

\usepackage[pagebackref]{hyperref}
\renewcommand*{\backref}[1]{}
\renewcommand*{\backrefalt}[4]{\small{
    \ifcase #1%
          \or (Cited on page~#2.)%
          \else (Cited on pages~#2.)%
    \fi%
    }}
\hypersetup{colorlinks,linkcolor={RedViolet},citecolor={Blue},urlcolor={Blue},
pdflang={en-CA},
pdfsubject={Physics},
}

\usepackage{orcidlink}

\allowdisplaybreaks %long equations break on two pages
\numberwithin{equation}{section}

\usepackage{etoolbox}
\makeatletter
\patchcmd{\hyper@makecurrent}{%
    \ifx\Hy@param\Hy@chapterstring
        \let\Hy@param\Hy@chapapp
    \fi
}{%
    \iftoggle{inappendix}{%true-branch
        \@checkappendixparam{chapter}%
        \@checkappendixparam{section}%
        \@checkappendixparam{subsection}%
        \@checkappendixparam{subsubsection}%
        \@checkappendixparam{paragraph}%
        \@checkappendixparam{subparagraph}%
    }{}%
}{}{\errmessage{failed to patch}}

\newcommand*{\@checkappendixparam}[1]{%
    \def\@checkappendixparamtmp{#1}%
    \ifx\Hy@param\@checkappendixparamtmp
        \let\Hy@param\Hy@appendixstring
    \fi
}
\makeatletter

\newtoggle{inappendix}
\togglefalse{inappendix}

\apptocmd{\appendix}{\toggletrue{inappendix}}{}{\errmessage{failed to patch}}
\usepackage[scr=boondoxo,scrscaled=1.1]{mathalpha}

\usepackage[top=2.54cm, bottom=2.54cm, left=2.54cm, right=2.54cm]{geometry}

\newcommand{\C}{{\mathbb C}}
\newcommand{\N}{{\mathbb N}}

\newcommand{\cA}{{\mathcal A}}
\newcommand{\Lez}{\mathcal{K}}

\def\be#1\ee{\begin{align}#1\end{align}}
\newcommand{\bs}{\begin{subequations}}
\newcommand{\es}{\end{subequations}}
\newcommand{\nn}{\nonumber}

\usepackage[numbers,sort&compress]{natbib}
\makeatletter
\newcommand{\oset}[3][0ex]{%
  \mathrel{\mathop{#3}\limits^{
    \vbox to#1{\kern-2\ex@
    \hbox{$\scriptstyle#2$}}}}}
\makeatother

\def\rd{\mathrm{d}}
\def\pa{\partial}

\newcommand{\DYM}{\mathcal{D}}
\newcommand{\bDYM}{\overbar{\mathcal{D}}}

\newcommand{\Dz}{D_z}
\newcommand{\Dbz}{D_{\bar{z}}}

\newcommand{\pui}[1][1]{\pa_u^{-#1}}

\newcommand{\Lp}{\mathtt{L}^+}
\newcommand{\Lm}{\mathtt{L}^-}
\newcommand{\Mp}{\mathtt{M}^+}
\newcommand{\Mm}{\mathtt{M}^-}

\newcommand{\bulkYM}{\nabla^A}
\newcommand{\Dwhite}{\Delta_{\vartriangleright,\blacktriangleright}}
\newcommand{\Dblack}{\Delta_{\blacktriangleright}}

\newcommand{\Lop}{\mathbb{L}}
\newcommand{\sfLop}{\mathsf{L}}

\newcommand{\overbar}[1]{\mkern 3mu\overline{\mkern-3.5mu#1\mkern-2mu}\mkern 2mu}

\newcommand{\overbarD}[1]{\mkern 2mu\overline{\mkern-1.5mu#1\mkern-3mu}\mkern 3mu}

\newcommand{\overbarT}[1]{\mkern 3mu\overline{\mkern-2.5mu#1\mkern-1.5mu}\mkern 2mu}

\newcommand{\overbarQ}[1]{\mkern 2mu\overline{\mkern-1.5mu#1\mkern-1.5mu}\mkern 2mu}

\newcommand{\overbarA}[1]{\mkern 5mu\overline{\mkern-5mu#1}\mkern 2mu}

\newcommand{\overbarJ}[1]{\mkern 1mu\overline{\mkern-1mu#1}\mkern 2mu}

\newcommand{\bA}{\overbarA{\mathcal{A}}}

\newcommand{\bQ}{\overbarQ{\mathsf{Q}}}
\newcommand{\bbbQ}{\overbarT{\mathds{Q}}}
\newcommand{\bbbQn}[2]{\overbarT{\mathds{Q}}_{#1}^{(#2)}}
\newcommand{\bQcal}{\overbarT{\Qcal}}

\newcommand{\bz}{\bar{z}}
\newcommand{\bw}{\bar{w}}
\renewcommand{\bm}{\overbar{m}}
\newcommand{\bY}{\overbar{Y}}
\newcommand{\bD}{\partial_{\bar{z}}}

\newcommand{\bsfV}{\overline{\mathsf{V}}}

\newcommand{\bg}{\bar{g}}
\newcommand{\bq}{\bar{q}}

\newcommand{\bbbA}{\overbarD{\mathds{A}}}
\newcommand{\bbbB}{\overbarD{\mathds{B}}}

\newcommand{\bsfPat}{\overbarT{\sfPat}}

\newcommand{\overhat}[1]{\mkern 5mu\widehat{\mkern-2.5mu#1\mkern-1mu}\mkern 2mu}

\newcommand{\tQ}{\mkern1mu\widetilde{\mathsf{Q}}}
\newcommand{\tbQ}{\ensurestackMath{\stackon[0.8pt]{\overbarQ{\mathsf{Q}}}{\text{\scalebox{1.25}{\texttildelow}}}}}

\newcommand{\tcO}{\widetilde{\mathcal{O}}}
\newcommand{\tPat}{\widetilde{\mathsf{E}}}
\newcommand{\tASD}{\widetilde{\mathsf{K}}}
\newcommand{\tSD}{\widetilde{\mathsf{G}}}

\newcommand{\bbA}{\mathds{A}}
\newcommand{\bbB}{\mathds{B}}

\newcommand{\np}[2]{\phi_{#1}^{(#2)}}
\newcommand{\bnp}[2]{\bar{\phi}_{#1}^{(#2)}}
\newcommand{\nps}[1]{\phi_{#1}}
\newcommand{\bnps}[1]{\bar{\phi}_{#1}}

\newcommand{\bbQ}{\mathds{Q}}
\newcommand{\bbQn}[2]{\mathds{Q}_{#1}^{(#2)}}

\newcommand{\g}{\mathfrak{g}}
\newcommand{\cO}{\mathcal{O}}

\newcommand{\Pat}{\mathbb{E}}
\newcommand{\cPat}{\mathcal{E}}

\newcommand{\ASD}{\mathbb{J}}
\newcommand{\SD}{\mathbb{G}}
\newcommand{\ASDK}{\mathbb{H}}
\newcommand{\sfPat}{\mathsf{E}}
\newcommand{\sfASD}{\mathsf{J}}
\newcommand{\sfSD}{\mathsf{G}}
\newcommand{\sfASDK}{\mathsf{H}}
\newcommand{\sfV}{\mathsf{V}}

\newcommand{\Ccel}[1]{\mathcal{C}^\textsf{cel}_{(#1)}(\mathscr{S})}
\newcommand{\Ccar}[1]{\mathcal{C}^\textsf{car}_{(#1)}(\scri)}

\newcommand{\Ccarg}[1]{\mathcal{C}^\textsf{car}_{(#1)}(\scri,\g)}
\newcommand{\CcargM}[1]{\mathcal{C}^\textsf{car}_{(#1)}(\mathscr{M},\g)}
\newcommand{\dCar}{\delta}

\newcommand{\Pair}[1]{\big\langle #1\big\rangle}
\newcommand{\SymProd}[1]{\big\{ #1\big\}}

\newcommand{\adA}{\mathrm{ad}_{\cA}}

\newcommand{\scri}{\mathscr{I}\mkern-2mu}

\newcommand{\Qcal}{\mathcal{Q}}

\NewDocumentCommand{\Q}{gg}{
  \mathsf{Q}
  \IfValueT{#1}{_{#1}}
  \IfValueT{#2}{^{(#2)}}
}

\newcommand{\SDeq}{\overset{\text{\scalebox{1.24}{\textsc{sd}}}}{=}}
\newcommand{\heq}{\hat{\,=\,}}

\newcommand{\bfm}[1]{\boldsymbol{#1}}

\newcommand{\bep}{\bfm{\epsilon}}

\usepackage{tikz}

\newcounter{dingstart}
\definecolor{myorange}{RGB}{223, 109, 20}

\definecolor{argile}{RGB}{239, 239, 239}
\definecolor{beige}{RGB}{254, 253, 240}

\begin{document}

\title{\textbf{Higher-Spin Charge Aspects\\
beyond Self-Dual Yang-Mills}}
\author{Nicolas Cresto\,\orcidlink{0009-0006-7263-8777}$^1$\thanks{nicolas.cresto@oist.jp}\,,
Laurent Freidel\,\orcidlink{0000-0001-6964-0100}$^2$\thanks{lfreidel@pitp.ca}\,,
Javier Peraza\,\orcidlink{0000-0002-0310-9082}$^2$\thanks{jperaza@pitp.ca}
}
\date{\small{\textit{
$^1$Qubits and Spacetime Unit,\\
Okinawa Institute of Science and Technology Graduate University\\
(\begin{CJK}{UTF8}{min}沖縄科学技術大学院大学\end{CJK}), Onna, Okinawa 904 0495, Japan\\
\medskip
$^2$Perimeter Institute for Theoretical Physics,\\ 31 Caroline Street North, Waterloo, Ontario, N2L 2Y5, Canada\\ 
}}}

\maketitle

\begin{abstract}
    Four-dimensional Yang-Mills contains two integrable sectors, self-dual and anti-self-dual. 
    Each sector possesses an infinite tower of symmetry charges labeled by a spin $s$. 
    In this work, we propose a change of variables 
    which generalizes the $S$-algebra symmetry charges when the two chiralities interact and simplifies the analysis and resolution of the YM equations of motion. 
    In terms of these charges, the Yang-Mills equations acquire a triangular structure in the spin grading. 
    This formulation naturally lends itself to a new type of perturbative expansion in two independent parameters, $g$ and $\bar{g}$, associated with the two chiralities. 
    The triangular structure of the equations allows us to organize the perturbative construction of the full theory as a succession of linear problems around its integrable sectors, in terms of $g,\bar{g}$. 
    In particular, in the limit  $g\to 0$, we reveal two charge aspects.
    One is associated with the $S$-algebra charge and the other with the ASD curvature.
    We prove that the bound in the degree in $\bar{g}$ of the $S$-algebra charge aspects generalizes to all orders in the $g$-expansion.
    From this perspective, the new higher-spin variables provide a coordinate system in field space in which classical integrability becomes an organizing principle for their nonlinear dynamics.
\end{abstract}

\newpage

\tableofcontents

\section{Introduction}

A remarkable property of four-dimensional Yang-Mills theory (YM) is that it contains two integrable sectors, namely self-dual (SD) and anti-self-dual (ASD). 
Each admits a Lax representation and a description in terms of holomorphic data on twistor space \cite{Ward:1977ta}. 
It is natural to ask whether the integrable structure of these two sectors can be used not only to describe particular families of solutions of YM, but also to organize the dynamics of the full theory. 
This raises the question: to what extent does the integrable structure of SDYM survive in the full theory?

One of the lessons of celestial holography is that four-dimensional scattering amplitudes exhibit a much richer symmetry structure than the one determined by the conservation of global charges (electric, color, Poincaré).
In YM and gravity, an infinite tower of conformally soft operators is organized into asymptotic higher-spin algebras \cite{Strominger:2021mtt,Guevara:2021abz}. 
While these algebras have a natural interpretation in the integrable sectors of the corresponding theories \cite{Kmec:2024nmu, Kmec:2025ftx, Freidel:2026iia}, their origin in the soft expansion of scattering amplitudes suggests a more general role. 

The spacetime realization of the $S$-algebra is associated with a particularly simple form of the asymptotic evolution equations \cite{Freidel:2023gue, Cresto:2025bfo, Kmec:2025ftx}. 
It was even recently proven to have a realization in the bulk as a 1-form symmetry for SDYM \cite{Freidel:2026iia}. 
Given an infinite collection of Lie algebra $\g$-valued charge aspects $\Qcal_s$, the asymptotic equations of motion (EOM) take the form
\begin{equation}\label{eq:basic_recursion}
    \cPat_s:=\pa_u \Qcal_s-\DYM \Qcal_{s-1}=0, \qquad s\geq 0,
\end{equation}
where $\DYM=D+[\cA,\cdot]_\g$ is the asymptotic gauge covariant derivative on the sphere.
Similar equations hold for charges in the other chirality $\bQcal$. 
The first two equations in this hierarchy are exact EOM of YM. 
For higher spins, however, they represent a truncation of the latter.

In this paper, we present a formulation for full YM in which the two chiralities are treated on an equal footing as building blocks of the theory.
We introduce two independent perturbative parameters, $g$ and $\bg$, called \emph{asymptotic holomorphic and antiholomorphic coupling constants}, and denote by $\Q$ our new \emph{asymptotic higher-spin charge aspects}.
Importantly, they do not align with either the SD or ASD sector but instead mix both sectors in a way motivated by (and compatible with!) the $S$-algebra recursion relation \eqref{eq:basic_recursion}.
The following relations hold, see \eqref{bbQevol}:

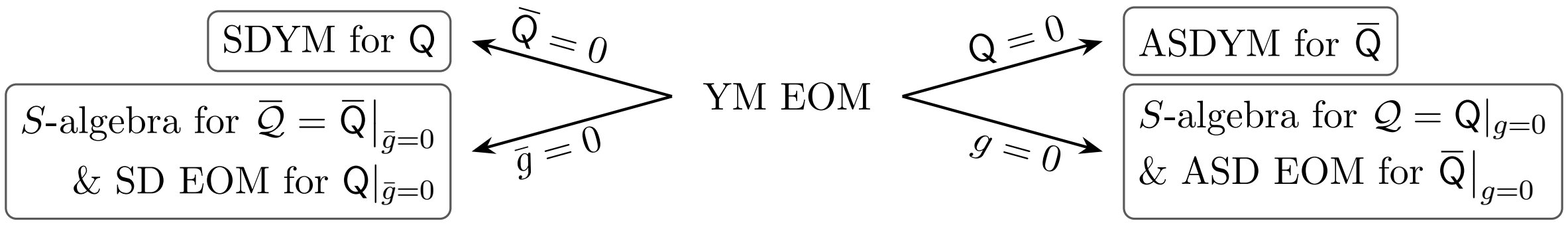
\begin{center}
\begin{tikzpicture}[
  x=1cm,y=1cm,
  >={Stealth[length=2mm,width=1.35mm]},
  flow/.style={-{Stealth}, line width=0.8pt},
  annotation/.style={
    font=\small,
    inner sep=2pt,
    sloped
  },
  result/.style={
    font=\small,
    draw=black!65,
    rounded corners=3pt,
    fill=white,
    line width=0.6pt,
    inner sep=4pt,
    align=center
  },
]

\node[font=\small] at (0,0) {$\mathrm{YM\ EOM}$};

\coordinate (L) at (-1.15,0);
\coordinate (R) at ( 1.15,0);

\draw[flow] (L) -- (-3.15, 0.55);
\draw[flow] (L) -- (-3.15,-0.55);

\path (L) -- (-3.15,0.55)
  node[pos=0.60, annotation, above] {$\bQ=0$};

\path (L) -- (-3.15,-0.55)
  node[pos=0.60, annotation, below] {$\bg=0$};

\node[result, anchor=east] at (-3.35,0.55)
  {$\mathrm{SDYM\ for}\ \Q$};

\node[result, anchor=east] at (-3.35,-0.55)
  {\shortstack[r]{
    $S\text{-algebra for }\bQcal
       =\bQ\big|_{\bg=0}$\\
    $\&\ \mathrm{SD\ EOM\ for}\
       \Q|_{\bg=0}$
  }};

\draw[flow] (R) -- (3.15, 0.55);
\draw[flow] (R) -- (3.15,-0.55);

\path (R) -- (3.15,0.55)
  node[pos=0.60, annotation, above] {$\Q=0$};

\path (R) -- (3.15,-0.55)
  node[pos=0.60, annotation, below] {$g=0$};

\node[result, anchor=west] at (3.35,0.55)
  {$\mathrm{ASDYM\ for}\ \bQ$};

\node[result, anchor=west] at (3.35,-0.55)
  {\shortstack[l]{
    $S\text{-algebra for }\Qcal=\Q|_{g=0}$\\
    $\&\ \mathrm{ASD\ EOM\ for}\
       \bQ\big|_{g=0}$
  }};
\end{tikzpicture}
\end{center}

In other words, we shall show that the leading order in the $g$-expansion of $\Q$ is precisely the $S$-algebra charge aspects $\Qcal$, with the key feature that they still depend, in the limit $g\to 0$, on both SD and ASD components of the curvature. 
This limit also retains the $\bQ$ charges which depend only on the ASD curvature components and form the ASD background.
A similar doubling of charges was first revealed in the twistor treatment of ASD Yang-Mills as positive and negative helicity charges \cite{Kmec:2025ftx}.
We thus identify variables in which the expansion of the full theory in the two asymptotic coupling constants is naturally centered around the symmetry pattern \eqref{eq:basic_recursion} $\cPat=0$.

Historically, the study of the charge aspects \eqref{eq:basic_recursion} was initiated by FPR in \cite{Freidel:2021ytz} for gravity and subsequently extended to YM in \cite{Freidel:2023gue}. 
In YM, the original prescription was to identify the charge aspects $\tQ_s$ with the coefficients of the radial expansion of the Newman-Penrose (NP) scalar $\nps0$,
\begin{equation} \label{intro1}
    \nps0= \sum_{s=0}^{\infty} \frac{(-1)^s}{s!} \frac{\bDYM^s\tQ_{s+1}}{r^{s+3}}.
\end{equation}
The higher-spin evolutions have been re-derived as a Gauss' law charge conservation that follows from a $BF$ formulation of SDYM in twistor space \cite{Kmec:2025ftx}. 
These conservation laws describe the evolution of linear ASD perturbations around a SD background.
This establishes an important connection between the asymptotic hierarchy and the integrability of SDYM.
However, there is a crucial distinction between the definition of the charge aspects, and their evolution.
As shown in \cite{Cresto:2025bfo}, it is the recursive form of the evolution equations, rather than the particular identification of the charge aspects with the coefficients of the NP scalar $\nps0$, that realizes the $S$-algebra. 
This suggests that there may be a more natural choice of variables, in which the asymptotic higher-spin structure is manifest without having to impose self-duality from the outset.
This is precisely the feature of our $\Q$ compared to the original $\tQ$.

A clue comes from the Lax formulation for SDYM and ASDYM. In terms of the inverse radial coordinate $\rho=1/r$, consider the two pairs of operators $(\Lm,\Mm)$ and $(\Lp,\Mp)$ such that
\bs \label{LaxOp}
\be 
    \Lm&=\bulkYM_{\bz}+q\bulkYM_u, &\Mm&=\bulkYM_\rho-q\bulkYM_z,\\
    \Lp&=\bulkYM_z-q\bulkYM_u, &\Mp&=\bulkYM_\rho+q\bulkYM_{\bz}.
\ee
\es
The commutativity of $(\Lm,\Mm)$ characterizes the SD sector (while the commutativity of $(\Lp,\Mp)$ amounts to ASDYM). 
Upon interpreting the spectral parameter $q$ as a spin-shifting operator acting on a graded vector $\bbQ$,\footnote{By this we mean $\bbQ=(\bbQ_{-1},\bbQ_0,\bbQ_1,\ldots)^{\mathrm T}$ and $(q\bbQ)_s = \bbQ_{s+1}$.}
the $S$-algebra evolution equations can be understood as the asymptotic projection of $\Lp\bbQ=0$. 
Importantly, while the commutativity of the Lax operators requires a restriction to one of the two integrable sectors, the radial equation itself can be used to define the charge aspects in the full theory, i.e.~the operator $\Mp$ shall provide the definition of the charge aspects. 
We therefore introduce a new set of variables through the radial equation
\be\label{bbQrecursionIntro}
    \Mp\bbQ=0,\qquad \Q_s:=\left.\bbQ_s\right|_{\rho=0},
\ee
and analogously for its conjugate $\bbbQ$. 
In this way, we retain one half of the Lax system using $\Mp\bbQ=0$ as the defining relations for the new variables, while the other half, namely the evolution equations $\Lp\bbQ=0$, does not hold in full YM. 
The departure from integrability is then encoded in the EOM of the new variables $(\Q_s,\bQ_s)$.

Next, we discuss some other consequences of this field space redefinition, in addition to the aforementioned $\Q=\Qcal+\cO(g)$.
First, the mixed quadratic interactions $\big[\tQ,\tbQ\big]_\g$ appearing in the EOM for the original higher-spin objects $\tQ$ can be absorbed into the definition of the new charges, up to terms of higher order.
In particular, the evolution equations take the form\footnote{Similarly to the notation $\cPat$, $\sfPat_s:=\partial_u \Q_s-\DYM \Q_{s-1}$.}
\be
    \bDYM^{s-1}\sfPat_s\heq\sfSD_{s-1}(\Q,\Q)+\cO(2,\bar 1),
\ee
once evaluated on-shell of the leading order EOM for $\{\Q_n\}_{n=2}^{s-1}$. 
$\sfSD_s$ is quadratic in $\Q$ and has the same functional form as in the self-dual truncation.
$\cO(2,\bar 1)$ denotes terms at least quadratic in $\Q$ and linear in $\bQ$.

Second, the redefinition reveals a triangular structure of the EOM, given by
\be \label{eq:intro6}
    \sfLop (\Q,\bQ)\,\sfPat =\sfSD(\Q,\Q)+\sfASDK(\bQ;\Q,\Q),
\ee
where $\sfLop$ is lower triangular in the spin grading. The equation determining $\sfPat_s$ involves only variables of spin less than or equal to $s$.
Consequently, the inversion of an infinite dimensional differential operator reduces to a recursive sequence of differential equations, where only the inverse of $\bD$ is required.
This last point is possible because the diagonal of $\sfLop$ solely involves $\bDYM$.

Third, \eqref{eq:intro6} follows by recursively deriving the exact YM EOM $\Pat_1=0$---which is nothing else than one of the NP equations, cf.~\eqref{YMm}---with respect to $\rho$.
This algorithm provides recursive formulas in spin degree for the various interaction currents $\sfSD_s$, $\sfASDK_s$ and $\sfASD_s$ (out of which $\sfLop$ is built).

Finally, under the rescaling $\Q \mapsto g \Q$, $\bQ \mapsto \bg \bQ$, the charge aspects are organized as a double perturbative series in the asymptotic coupling constants:
\be 
    \Q_s(g,\bg)=\sum_{p=0}^{\infty} g^p  \Q_s^{(p)} \quad \text{ where }\quad \Q_s^{(p)}=\sum_{q=0}^{s+1} \bg^{\bq} \Q{s}{p,\bq}.
\ee 
They satisfy the remarkable property
\begin{equation} \label{boundIntro}
    \boxed{\deg_{\mkern1mu\bg} \Q_s\leq s+1}
\end{equation}
which was already a feature of the $S$-algebra aspect $\Qcal_s=\Q_s^{(0)}$!
In other words, the bound \eqref{boundIntro} is valid non-perturbatively in $g$ and is controlled by the $S$-algebra recursion pattern $\cPat=0$.
Moreover, the EOM for $\Q$ take the form, for $s\geq 1$,
\begin{equation} \label{intro7}
    \boxed{\ \bDYM^{s-1}\sfPat_s =g\Big(\sfSD_{s-1}(\Q,\Q)-\bg\sfASD_{s-1}(\Q,\bQ;\sfPat)+\bg\sfASDK_{s-1}(\bQ;\Q,\Q)\Big)\ }.
\end{equation}
The fact that $g$ multiplies the right hand side (RHS) as a whole, combined with the bound \eqref{boundIntro}, are among the main achievements of this paper.
\textit{It tells us that $g$ determines a perturbative expansion of the full YM dynamics around the $S$-algebra recursion pattern and that the latter controls the expansion in $\bg$.} 
The algorithm for consistently solving any $\Q_s^{(p,\bq)}$ and $\bQ_s^{(p,\bq)}$ in this double expansion is summarized by \autoref{fig:diagram_bootstrap}.
This procedure appears to be new.

The paper is organized as follows.
We start by introducing the notation for the metric, conformal weights, and vector spaces under consideration in \autoref{sec:Preliminaries}.
We present the YM EOM in the Newman-Penrose formalism in \autoref{sec:NP} and discuss the Green's functions of $\bD$ and $\bDYM$, as well as the useful notion of holomorphic frame in \autoref{sec:holomorphicframe}.
\hyperref[Sec:HigherSpin]{Section 3} defines the object $\bbQ_s$, whose pullback on $\scri$ is our new asymptotic higher-spin charge aspect $\Q_s$.
Next, \autoref{sec:bbQevol} deals with their dynamics and derives the aforementioned triangular structure of the EOM and the recursion relations for the currents $\SD,\ASDK,\ASD$.
We summarize what has been achieved until that point in \autoref{sec:recap}.
Then, in \autoref{sec:Leznov}, we restrict ourselves to the SD sector and connect $\Q$ to the Leznov potential \cite{Leznov:1986mx, parkes1992cubic, Chalmers:1996rq}.
The couplings $g$ and $\bg$ are defined in \autoref{sec:HoloCoulping}.
We then move to \autoref{sec:Perturbative} where we explore the structure of the perturbative expansion in $g,\bg$.
In particular, \autoref{sec:SalgebraCharges} proves that the leading order in $g$ of $\Q$ is the $S$-algebra charge $\Qcal$.
We can also fix $\bQ$ as a non-dynamical background and solve the EOM efficiently in the $g$-expansion, as discussed in \autoref{sec:gExpansion}.
Finally, \autoref{sec:PerturbativeConstruction} shows how to consistently solve for $\Q_s$ and $\bQ_s$ at any order in $g,\bg$.
In addition to the appendices \ref{APPQevol}, \ref{app:proof_recursive_formulas}, \ref{app:CurrentMatching}, \ref{app:gbgExp} and \ref{app:solution_perturbative_2} gathering technical results, we point the interested reader to \autoref{app:historicalComparison}, where we give a detailed account of the relationship between the historical variables $\tQ$, synonym of the NP scalar $\nps0$, and the new charge aspects $(\Q,\bQ)$.

\paragraph{Glossary:} We use 4 types of higher-spin objects:
\begin{itemize}
    \item $\bbQ(r,u,z,\bz)$ is a generalization of the NP scalars for higher spin weights, cf.~\eqref{nps}.

    \item $\Q(u,z,\bz)$ is our new asymptotic higher-spin charge aspect, defined as $\Q:=\bbQ|_\scri$ in \eqref{NewChargeAnsatz}.

    \item $\Qcal(u,z,\bz)$ is the charge aspect of the $S$-algebra, defined as the solution of the evolution equations $\cPat=0$, cf.~\eqref{eq:basic_recursion}. In \eqref{eq:Q_linear_Qcal} it is proven that $\Qcal=\Q|_{g=0}$. 

    \item $\tQ(u,z,\bz)$ is related to the NP scalar $\nps0$ according to \eqref{intro1}. It denotes the historical field redefinition between NP scalars and higher-spin variables.
   
    \item $\Pat,\SD,\ASD,\ASDK,\Lop$ are quantities appearing in the EOM of $\bbQ$ according to \eqref{bbQevol}. $\sfPat,\sfSD,\sfASD,\sfASDK,\sfLop$ are the same quantities evaluated at $\scri$.

    \item $\tPat,\tSD,\tASD$ appear in the EOM of $\tQ$, cf.~\eqref{tQevol}.    
\end{itemize}

\section{Preliminaries} \label{sec:Preliminaries}

\paragraph{Metric and tetrad:}
Throughout the text, we use the flat Bondi coordinates $(u,r,z,\bz)$ \cite{Donnay:2022wvx}, for which the line element reads
\be 
\label{ret-metric2}
ds^2 = -2 \rd u \,\rd r +  2r^2\rd z \,\rd \bz,
\ee 
and the 4-dimensional volume form of Minkowski space $\mathscr{M}$ is given by
\begin{equation}
    \bep=ir^2\,\rd r\wedge\rd u\wedge\rd z\wedge\rd \bz.
\end{equation}

We denote the null dyad onto a sphere of radius $r$ as $m=\frac{1}{r}\pa_z$ and $\bm=\frac{1}{r}\pa_{\bz}$. 
Combined with the null vectors $\pa_u$ and $\pa_r$, they form the Newman-Penrose (NP) null tetrad which appears in the definition of the NP scalars \cite{Newman:1968uj}. 
Recall that a symmetric and traceless tensor $O_{\left\langle A_1\ldots A_s\right\rangle}$ of spin $s$ on the (punctured) unit sphere ($r=1$) $\mathscr{S}$ has two independent components, denoted $O_s$ and $O_{-s}$:
\begin{equation}
O_{\left\langle A_1\ldots A_s\right\rangle}=O_s\,\bm_{A_1}\ldots\bm_{A_s}+O_{-s}m_{A_1}\ldots m_{A_s}.
\end{equation}
$s$ is the helicity of the field and $\pa_z$ and $\bD$ act as raising and lowering operators.

\paragraph{Carrollian weight and helicity:}
A Carrollian field $\Phi(u,z,\bz) \in \Ccar{\dCar,s}$ of Carrollian weight\footnote{$(\delta,s)$ label $\mathrm{SL}(2,\C)$ representations \cite{gelfand1966generalized}.} $\delta$ and helicity $s$ admits the action of supertranslations $\delta_T\Phi= T\pa_u \Phi$ and transforms under sphere diffeomorphisms as\footnote{For $\mathcal Y\in\mathrm{Diff}(S)$ we have that $\mathcal Y=\bY\bD+Y\pa_z$.}
\be
\delta_{\mathcal Y}  \Phi 
= \big(Y\pa_z + \tfrac12 (\delta  + u\pa_u + s) \pa_z Y   \big)\Phi
+ \left(\bY\bD+\tfrac12 (\delta + u\pa_u  - s)\bD\bY \right) \Phi .
\label{sDeltaDefCarroll}
\ee

Introducing homogeneous coordinates $\lambda_\alpha$ on the sphere $\mathbb{CP}_1$, such that $z= \lambda_1/\lambda_0$, an element of $\Ccar{\dCar,s}$ is equivalently described as a homogeneous section over $\scri$ of degree $n=-(\delta+s)$ and $\bar n=-(\delta-s)$, cf. \cite{Eastwood_Tod_1982}. 
It transforms as 
\begin{equation} \label{defCarrollHomogeneous}
    \Phi(|a|^2 u, a \lambda_\alpha,\bar{a} \bar{\lambda}_{\dot{\alpha}})=a^{-(\delta+s)}\bar a^{-(\delta-s)}\Phi(u, \lambda_\alpha, \bar{\lambda}_{\dot{\alpha}}),\qquad a\in\C^*.
\end{equation}

One can get a celestial field $\Ccel{\dCar,s}$ from the restriction of a Carrollian field $\Ccar{\dCar,s}$ at the cut $u=0$ of null infinity.
In general, diagonalizing the operator
\begin{equation}
\hat\Delta = \delta + u\pa_u
\end{equation}
in the boost basis, one can decompose a Carrollian field into a collection of celestial fields of conformal dimension $\Delta$, with $\Delta$ the eigenvalue of $\hat{\Delta}$ \cite{Pasterski:2017kqt,Freidel:2022skz, Cotler:2023qwh, Mitra:2024ugt}. This reduces to the usual definition of a conformal primary field in 2d \cite{francesco2012conformal, Barnich:2021dta, Donnay:2021wrk} when $Y$ ($\bY$) is (anti-)holomorphic. In this case, the operators $\pa_z$ and $\bD$ are, respectively, operators of celestial weight $(1,1)$ and $(1,-1)$.

\paragraph{Graded spaces and actions:}

We make use of graded spaces to organize the hierarchical structure of the spin algebra, and most of the expressions can be written in closed form. 
We define the graded vector spaces $\sfV_n$ and $\bsfV_n$ as
\begin{equation} \label{gradedSpace}
    \text{$\sfV$}_n :=\bigoplus_{s=-1}^\infty\CcargM{n,s}, \qquad \bsfV_n:=\bigoplus_{s=-1}^\infty\CcargM{n,-s},
\end{equation}
where $\CcargM{n,s}$ denotes a $\g$-valued field in the bulk $\mathscr{M}$ which once restricted to $\scri$ transforms as a Carrollian field of weights $(n,s)$, cf.~\eqref{sDeltaDefCarroll}.
The covariant derivative $\Dbz$ acts on these spaces according to
\begin{align}
    \Dbz :&\,\sfV_n\to\sfV_{n+1} & \Dbz:&\,\bsfV_n\to\bsfV_{n+1} \\
    &~\bbA\mapsto\Dbz\bbA, & &~\bbbA\mapsto\Dbz\bbbA, \nn
\end{align}
such that\footnote{For consistency in the definition, we define $(\Dbz\bbbA)_{-1}:=0$.}
\begin{equation}
    \big(\Dbz\bbA\big)_s\equiv\Dbz\bbA_{s+1} \qquad\textrm{and}\qquad \big(\Dbz\bbbA\big)_s\equiv\Dbz\bbbA_{s-1}.
\end{equation}
We get similar statements for $\Dz$ upon complex conjugation. 

On these spaces, one defines three bilinear operations, useful in what follows:

\begin{itemize}
    \item The pairing $\Pair{\cdot\,,\cdot}:\sfV_n\times\sfV_m\to\sfV_{n+m}$ is defined such that
\begin{equation} \label{eq:def_pairing_spin}
    \Pair{\bbA,\bbB}_s:=\big[\bbA_{-1},\bbB_{s+1}\big]_\g - 2 \big[\bbA_0,\bbB_s\big]_\g + \big[\bbA_1,\bbB_{s-1}\big]_\g.
\end{equation}

    \item The actions $\vartriangleright\,:\sfV_n\times \bsfV_m\to\bsfV_{n+m}$ and $\blacktriangleright\,:\bsfV_n \times\sfV_m\to\sfV_{n+m}$ take the form
\begin{equation} \label{eq:defWhiteBlackActions}
    \big(\bbA\vartriangleright\bbbB\big)_s :=\big[\bbA_1, \overbarD{\bbB}_{s+1}\big]_\g \qquad\textrm{and}\qquad \big(\bbbA\blacktriangleright\bbB\big)_s:=\big[\bbbA_1, \bbB_{s+1}\big]_\g.
\end{equation}
They are the complex conjugates of one another.
\end{itemize}

\subsection{Newman-Penrose formalism \label{sec:NP}}

In this work, we consider Yang-Mills theory in vacuum, with the usual Lagrangian given by $\mathcal{L}_{\textsc{ym}} = -\frac{1}{4} \Tr(F_{\mu \nu} F^{\mu \nu} )$.
We work with Lie algebra valued quantities, i.e. $A_\mu=A_\mu^a T_a$ with $\{T_a\}$ a basis of anti-hermitian Lie algebra generators. 
Throughout this work, the overbar denotes complex conjugation of the coefficients in the fixed Lie algebra basis ($\overline{\phi_aT^a}:= \overline{\phi_a} \, T^a $). This differs from Hermitian conjugation in a matrix representation, for which anti-Hermitian generators imply $(\phi_aT^a)^\dagger=-\overline{\phi_a} \, T^a$.

\paragraph{Equations of motion:}

By considering the self-dual part of the field strength, $F^+_{\mu\nu}\equiv\frac12\big(F_{\mu\nu}-i(\star F)_{\mu\nu}\big)$, the equations of motion (EOM) and the Bianchi identities take the form\footnote{$\nabla_\mu$ is the covariant derivative in the bulk. 
In flat Bondi coordinates, only three Christoffel symbols are non-zero: $\Gamma^z_{rz}=\frac1r$, $\Gamma^{\bz}_{r\bz}=\frac1r$ and $\Gamma^u_{z\bz}=r$.} 
\begin{equation} \label{YMEOM}
\nabla_\mu F^{+\mu}_{~~~\nu} = \big[F^{+}_{\mu\nu}, A^\mu\big]_\g.
\end{equation}
We recast the latter in terms of the NP scalars \cite{Newman:1968uj}, which relate to the field strength as follows:\footnote{Recall that, e.g., $F_{rm}=\frac{1}{r}F_{rz}$.}
\begin{subequations}
\label{NPscalars}
\begin{align}
    \nps2 &\equiv \frac1r F_{\bz u}= \frac1r F^+_{\bz u}, \\
    \nps1 &\equiv \frac12 \left( F_{ru}+ \frac{1}{r^2} F_{\bz z} \right)=F_{ru}^+ = \frac{1}{r^2} F^+_{\bz z}, \\
    \nps0 &\equiv \frac1r F_{rz}= \frac1r F_{rz}^+.
\end{align}
\end{subequations}
According to \autoref{sec:Preliminaries}, $\nps2,\nps1$ and $\nps0$ respectively have dimension and helicity $(\delta,s)=(1,-1)$, $(0,0)$ and $(-1,1)$.

The projection of \eqref{YMEOM} along $\pa_r$ and $\pa_{\bz}$ gives rise to radial evolution equations, while the projection along $\pa_u$ and $\pa_z$ corresponds to temporal evolution equations:
\bs
\label{YMNPradial}
\begin{align}
\big(2+r\pa_r\big)\nps1 &=\bD\nps0+r j_r, & r\pa_u\nps1 &= \pa_z\nps2 - r j_u, \\
\big(1+r\pa_r\big)\nps2 &=\bD\nps1+ j_{\bz}, & r\pa_u\nps0 &= \pa_z\nps1-j_z,
\end{align}
\es
where
\bs
\label{currentYM}
\begin{align}
j_r &=-\big[A_r,\nps1\big]_\g+\frac{1}{r}\big[A_{\bz},\nps0\big]_\g, & 
j_u &=\big[A_u,\nps1\big]_\g-\frac{1}{r}\big[A_z,\nps2\big]_\g, \\
j_z &=-\big[A_z,\nps1\big]_\g +r\big[A_u,\nps0\big]_\g, &
j_{\bz} &=\big[A_{\bz},\nps1\big]_\g -r\big[A_r,\nps2\big]_\g. 
\end{align}
\es
We refer the reader to \cite{Newman:1968uj} for the original equations in the case of Maxwell theory and to Chapter 3 of \cite{Cresto:2025fbc} for a detailed account for YM. 
By imposing the radial gauge $A_r=0$, these equations simplify to
\bs
\label{YMNP}
\begin{empheq}[box=\fbox]{align}
\big(2+r\pa_r\big)\nps1 &=D_{\bz} \nps0,\label{YMr}\\
\big(1+r\pa_r\big)\nps2 &=D_{\bz}\nps1,\label{YMbm}\\
r D_u\nps1 &= D_z\nps2,\label{YMu}\\
r D_u\nps0 &= D_z\nps1, \label{YMm}
\end{empheq}
\es
where $D_\mu:=\pa_\mu +[A_\mu,\cdot]_\g$ is the gauge covariant derivative.

\paragraph{Asymptotic expansion:}\label{secNAGTI:Asymp}
We are interested in solutions of \eqref{YMEOM} that are analytic around $r=\infty$ (cf.~\cite{Strominger:2017zoo, Nagy:2024jua}). 
In particular, we assume that the peeling theorem holds, meaning that we discard any logarithmic behavior.
We thus consider the large $r$ expansions employed by \cite{Newman:1968uj} with fall-offs consistent with the boundary conditions suggested by soft theorems. 
The fall-off conditions also follow from homotopy algebra relations, independently of physical input \cite{Diaz-Jaramillo:2025gxw}. 
We work in the radial gauge where $A_r=0$ and we also impose $A^{(0)}_u=0$ on $\scri$. The fall-off conditions for the gauge field are thus
\begin{subequations}
\label{radialexp}
\begin{equation}
A_u=\sum_{s=1}^\infty\frac{A_u^{(s)}}{r^s},\qquad A_z=\sum_{s=0}^\infty\frac{A_{z}^{(s)}}{r^s}. \label{ansatzAs}
\end{equation}
Concerning the Newman-Penrose scalars, this amounts to
\begin{equation}
\nps2=\frac{1}{r}\sum_{s=0}^\infty\frac{\np{2}{s}}{r^s},\qquad \nps1=\frac{1}{r^2}\sum_{s=0}^\infty\frac{\np{1}{s}}{r^s}, \qquad
\nps0=\frac{1}{r^3}\sum_{s=0}^\infty\frac{\np{0}{s}}{r^s}. \label{ansatzphis}
\end{equation}
\end{subequations}
The asymptotic data consist of $\big(A_z^{(0)},A_{\bz}^{(0)}\big)$ and their conjugate variables $\big(\pa_u A_{\bz}^{(0)},\pa_u A_z^{(0)}\big)$. 
To lighten the notation, we denote $\cA\equiv A_z^{(0)}\in\Ccarg{1,1}$ and $\bA\equiv A_{\bz}^{(0)}\in\Ccarg{1,-1}$. 
We also introduce the asymptotic gauge covariant derivative
\begin{equation}
    \DYM :=\pa_z+[\cA,\cdot]_\g, \label{gaugecovd}
\end{equation}
that incorporates only the radiative phase space variable.

\subsection{Holomorphic frames \label{sec:holomorphicframe}}

\paragraph{Invertibility of $\partial_{\bar z}$:}
If $f \in \Ccel{\Delta,s}$ has homogeneous degrees $n=-(\Delta+s), \; \bar n=-(\Delta-s)$, then, in the affine chart where $\lambda_0 \neq 0$, we can write $f(z,\bz) = F(1,z,\bar 1 , \bz)$, where $F(\lambda_{\alpha},\bar\lambda_{\dot\alpha})$ is homogeneous of weight $n$ and $\bar n$ in $\lambda_{\alpha}$ and $\bar\lambda_{\dot\alpha}$ respectively.\footnote{We use the convention $F(\lambda_0 , \lambda_1 , \bar{\lambda}_{\dot{0}} ,\bar{\lambda}_{\dot{1}})$.} 
In the complementary chart, $\lambda_1\neq 0$, with $\zeta = \lambda_0 / \lambda_1 = 1/z$, the same field is represented by 
\begin{equation} \label{eq:inv_cond}
    f_{\infty}(\zeta,\bar \zeta) = F(\zeta,1,\bar{\zeta} ,\bar 1 ) = F\left( \zeta \left( 1,\frac1\zeta \right),\bar{\zeta} \left(\bar 1 ,\frac{1}{\bar \zeta} \right) \right) = \zeta^{n}\bar \zeta^{\bar n} f\!\left(\frac1\zeta,\frac1{\bar \zeta}\right).  
\end{equation}
Thus, a local expression $f(z,\bz)$ defines a smooth global section on the sphere when the right-hand side of \eqref{eq:inv_cond} extends smoothly to $\zeta=0$ \cite{gelfand1966generalized}. 
The powers $n,\bar n $ therefore determine the divergence in the affine coordinates, namely $f(z,\bz)\overset{|z|\to\infty}{=}z^n\bz^{\bar n}f_\infty(0,\bar 0)$, where $f_\infty(0,\bar 0)$ is a constant.

Consider the equations
\be \label{eq:holomorphic_scalar_eq}
\bD f = S,
\ee 
where $f \in \Ccel{\Delta,s}$ and $S\in\Ccel{\Delta+1,s-1}$ is a source. 
In this paper, we work with flat Bondi coordinates (where the sphere is punctured once and thus reduces to the plane $\C$) and are thus concerned with the inverse of $\bD$.
A local solution is unique only modulo a holomorphic function $h(z)$,
\be 
f = f_0 + h(z), \qquad \bD f_0 = S,\qquad \bD h(z) = 0.
\ee 
There is no condition at $z=\infty$, so $h$ is an arbitrary holomorphic function with the same weights as $f$.

To characterize the Green's function $\bD^{-1}$, we use the following Cauchy-Pompeiu integral formula \cite{kelliher}.
For a bounded domain $\Omega \subset \mathbb C$, with a smooth oriented boundary and $\bD f$ at least continuous, we have that 
\begin{equation} \label{eq:Cauchy_Green}
    f(z,\bz) := \frac{1}{2\pi} \int_\Omega \frac{\partial_{\bar w} f}{z-w}\,\rd^2w +\frac{1}{2\pi i} \oint_{\partial \Omega} \frac{f(w,\bar w)}{w-z}\,\rd w, \qquad z \in \Omega,
\end{equation}
where $\rd^2w=i \rd w\wedge \rd\bar w$.
For a quick proof, fix $z\in\Omega$ and take the one-form $\alpha = \frac{f(w,\bar w)}{w-z} \rd w$.
Using $\pa_{\bar w}\frac1{w}=2\pi\delta^{(2)}(w-z)$ (pay attention to the choice of measure), its derivative is given by $\rd\alpha = i \frac{\partial_{\bar w} f}{w-z} \rd^2w+2\pi if(z,\bz)\delta^{(2)}(w-z)\rd^2w$.
Integrating over $\Omega$, the result follows from Stokes' theorem.
The first term of \eqref{eq:Cauchy_Green} plays the role of $f_0$ after identifying $\pa_{\bw}f=S(w,\bw)$ and the second term plays the role of $h(z)$.

Therefore, to solve \eqref{eq:holomorphic_scalar_eq} on the plane, take $\Omega = \C$ and define
\begin{equation} \label{pabzInverse}
    \pa_{\bz}^{-1}S(z,\bz) := \frac{1}{2\pi} \int_{\C} \frac{S(w,\bar w)}{z-w}\,\rd^2w.
\end{equation}
The ``integration constant'' $h(z)$ then becomes a contour integral around infinity:
\begin{equation}
    h(z):=\frac{1}{2\pi i} \oint_{w=\infty} \frac{f(w,\bar w)}{w-z}\,\rd w.
\end{equation}
We \textit{neglect} this kernel in the following, but we hope to come back to it in a future investigation.

\paragraph{Remark:}
In the particular case where $f=o(1)$ at infinity,\footnote{This happens if $f$ can be extended as a global section onto the regular sphere and that $\Delta>0$. 
Indeed, according to what we said after \eqref{eq:inv_cond}, this means that the behavior of $f$ at infinity is $f=\cO(|z|^{-2\Delta})=o(1)$.}
we can take $\Omega=B_R(0)$ and let $R\to\infty$ while keeping $z$ fixed. 
Then, the boundary term $h(z)=0$ because
\begin{equation}
    \left| \frac{1}{2\pi i} \oint_{|w|=R} \frac{f(w,\bar w)}{w-z}\,\rd w \right| \leq \frac{R}{R-|z|} \sup_{|w|=R}|f(w,\bar w)| \longrightarrow 0.
\end{equation}

\paragraph{Remark:}
If $\mathscr{S}$ is the regular sphere, the injectivity of $\bD$ depends on the sign of $s$: it is injective if $s>0$, whereas $\dim\ker\bD=1-2s$ if $s\leq 0$.
In both cases, it becomes finite dimensional due to the regularity condition mentioned after \eqref{eq:inv_cond}.
This kernel is independent of $\Delta$ and depends only on $s$.
Instead of giving the general proof (see \cite{donaldson_riemann_2011, Etingof:2024swh}), we impose $\Delta=s$ for simplicity,\footnote{This assumption can be relaxed \cite{donaldson_riemann_2011, Etingof:2024swh}; see in particular the demonstration in terms of spin spherical harmonics, which is valid for any $\Delta$.} so that $\bD f$ transforms covariantly under the change of patch $\zeta=\frac1z$ described in \eqref{eq:inv_cond}.
From the comment after \eqref{eq:inv_cond}, $f=\cO(|z|^{-2s})$ at infinity.
If $s>0$, $f$ is bounded, holomorphic, and thus constant by Liouville's theorem. 
Therefore, $f$ vanishes to satisfy the decay at infinity and the kernel of $\bD$ is empty.
If $s\leq 0$, then $f=\sum_{k=0}^{-2s}f_kz^k$ satisfies $\bD f=0$ and the kernel is $1-2s$ dimensional as announced.
This result is also commonly phrased using spin-spherical harmonics $Y^s_{\ell,m}$ and the $\bar\eth$ operator \cite{ethop, Eastwood_Tod_1982}.
In that case, equation \eqref{eq:holomorphic_scalar_eq} is replaced by $\bar \eth \tilde f = \tilde S$, where $\tilde f = P^\Delta f$ and $\tilde S = P^{\Delta+1}S$ are the sections over the sphere obtained from the corresponding sections $f$ and $S$ over $\C$ after the conformal mapping, determined by $P$, between the flat and sphere metrics.\footnote{For instance, $P\propto 1+z\bz$ for the round sphere.}
For example, the fact that $\bar\eth$ has a kernel if $s\leq 0$ follows from $\bar\eth Y^s_{\ell,m}\propto -\sqrt{(\ell+s)(\ell-s+1)}Y^{s-1}_{\ell,m}$.
Since $\bar\eth Y^s_{-s,m}=0$, the vector space spanned by $Y^s_{\ell,m},\,m=-\ell,\ldots,\ell$ when $\ell=-s$ is $1-2s$ dimensional.
This kernel ambiguity can be fixed by prescribing a peculiar Green's function; cf.~\cite{Newman:1989}. 
If $s \geq 1$, the kernel is trivial, but $\bar\eth$ is not surjective, so that a solution exists only if
\begin{equation}
\int_{S^2} \overline{Y}^{s-1}_{\!s-1,m} \tilde S\, \rd^2 z=0, \qquad m=-(s-1),\ldots,s-1.
\end{equation}

\paragraph{Holomorphic Wilson line:}
The holomorphic Wilson line \cite{Karabali:1996iu,Bullimore:2011ni,Bu:2022dis} provides the holomorphic frame to solve the non-abelian analogue of \eqref{eq:holomorphic_scalar_eq}. 
To see this, define the holomorphic frame $U$ by
\be
    \bD  U = -\bA U.
\ee 
Using \eqref{eq:Cauchy_Green} we obtain an integral equation, 
\begin{equation} 
    U(z,\bz) = H(z)-\bD ^{-1}\!\left(\bA U\right)(z,\bz),
\label{eq:M_integral_eq} 
\end{equation} 
where $H(z)$ is the holomorphic integration constant. A choice of boundary condition, for instance $U(\infty) \to \mathbbm 1$, fixes this ambiguity to $H(z)=\mathbbm 1$, in analogy to the scalar case.
Recursively substituting the integral equation into itself then gives\footnote{This is the equivalent of a path ordered exponential for complex variables.}
\be
U(z,\bz)
=
\mathbbm{1} + \sum_{n=1}^{\infty} \frac{(-1)^n}{(2\pi)^n} \int_{\C^n} \frac{ \rd^2 w_1\cdots \rd^2 w_n\, \bA(w_1,\bar w_1)\cdots \bA(w_n,\bar w_n) }{ (z-w_1)(w_1-w_2)\cdots(w_{n-1}-w_n) }.
\ee
Once the holomorphic frame is constructed, the $(0,1)$ part of the connection is trivialized, which is useful when dealing with equations of the form
\be \label{POEsource}
\bDYM Q = S,
\ee 
where $\bDYM:= \bD + [\bA , \cdot]_{\g}$, $Q$ is a $\g$-valued charge aspect, and $S$ a source. 
Using that $\bA:= U \pa_{\bz} U^{-1}$, \eqref{POEsource} is recast as
\be 
\bD \big(U^{-1} Q U \big) = U^{-1} S U.
\ee 
Again, the local solution reads
\be \label{solInhomogeneousPathOrderedExp}
Q = U \left( h(z) + \pa^{-1}_{\bz} ( U^{-1} S U) \right) U^{-1}
\ee 
for some holomorphic function $h(z)$. 
As in the scalar case, suitable boundary conditions can be imposed for $Uh(z)U^{-1}$ to determine the solution.
In the following, we denote
\begin{equation} \label{bDYMinverse}
    \bDYM^{-1}S:=U \bD^{-1}( U^{-1} S U)U^{-1}.
\end{equation}

\section{New holomorphic variables for Yang-Mills \label{Sec:HigherSpin}}

In this section, we introduce the new variables $(\bbQ ,\bbbQ)$, on which YM equations have a novel recursive form. 
We organize the new variables in a spin $s$ hierarchy, by analogy with the $S$-algebra tower of higher-spin charges \cite{Freidel:2023gue,Cresto:2025bfo, Kmec:2025ftx}. 
The first three variables in the hierarchy are closely related to the NP scalars used in the previous section. 
The value of $(\bbQ,\bbbQ)$ on $\scri$ \emph{defines} what we call the asymptotic higher-spin charge aspect $(\Q,\bQ)$.
After writing the equations of motion in terms of $(\bbQ,\bbbQ)$ in \autoref{sec:bbQevol}, we define in \autoref{sec:HoloCoulping} the two asymptotic coupling constants $g$ and $\bg$, which allow us to develop a perturbation theory in \autoref{sec:Perturbative}.
In particular, we show how the expansion in $\bg$ is triangular with respect to $s$.
We also draw the connection with self-duality and relate $\Q$ to the Leznov potential in \autoref{sec:Leznov}.

\subsection{Extension of Newman-Penrose scalars to arbitrary spin}

We start by defining a generalization $\nps{s}\in\CcargM{s-1,1-s},\,s\leqslant 2$ of the NP scalars $\nps2,\nps1$ and $\nps0$. The $\nps{s}$ are defined recursively via a generalization of the radial equations \eqref{YMNPradial}. They thus satisfy (by definition for $s\leq 0$)
\begin{equation}
    \big(3-s+r\pa_r\big)\nps{s}:=\Dbz\nps{s-1}.
\end{equation}
By extending the peeling fall-off, we extract the objects $\bbQ_s\in\CcargM{2,s}$ as follows:
\begin{equation} \label{nps}
    \nps{s}=:\frac{\bbQ_{1-s}}{r^{3-s}}, \qquad s \leq 2.
\end{equation}
We denote by $\bbQ$ the graded vector of all $\bbQ_s$, i.e.~$\bbQ\in\sfV_2$ and $\bbbQ\in\bsfV_2$. The radial equations for $\nps{s}$ lead to the corresponding equations for $\bbQ_s$, namely,
\begin{equation}
    r^2\pa_r\bbQ_s=\Dbz \bbQ_{s+1}, \qquad s\geq -1,
\end{equation}
which are exact for $s=-1,0$ and serve as the defining property for higher spin weights. 
Changing the variable to $\rho=1/r$, in terms of the graded vector notation, we equivalently get
\begin{equation} \label{radialbbQ}
    \boxed{\pa_\rho\bbQ=-\Dbz \bbQ}.
\end{equation}
The conjugated charges, $\bbbQ_s$ are defined analogously and satisfy the conjugated version of the above equation. The first few charges\footnote{The $\bbQ_s$ could be called \textit{higher-spin Newman-Penrose scalars}. Here we just refer to them as `charges' for short, since the context is clear and because of the definition \eqref{NewChargeAnsatz}.} represent the self dual components of the curvature in these conformal coordinates, namely the NP scalars: Using that $\rd \rho =- \frac{1}{r^2}\rd r$ we indeed obtain that 
\begin{subequations}
\label{NPscalars2}
\begin{align}
    -F_{u\bz} &= r\phi_2= \bbQ_{-1}, \\
    -\frac12\big( F_{\rho u}+F_{z\bz}\big) 
    &= r^2 \nps1= \bbQ_0, \\
    -F_{\rho z}&=r^3 \nps0=\bbQ_1,
\end{align}
\end{subequations} 
and similarly for $\bbbQ$.

Finally, we define the \textit{asymptotic higher-spin charge aspects} $\Q_s,\,s\geq -1$ as follows:
\begin{equation} \label{NewChargeAnsatz}
    \boxed{\Q_s:=\bbQ_s\big|_{\rho=0}}  \quad \in\,\Ccarg{2,s}.
\end{equation}

As we shall see in the next section, the coupling constants $g,\bg$ allow us to connect these variables with the $S$-algebra charge aspects $\Qcal_s$.

\paragraph{Remark:}
The objects $\bbQ_{-1},\bbQ_0,\bbQ_1$ are components of the field strength, while $\bbQ_s$ for $s\geq 2$ are generalizations.
They appear naturally as components of the uplift of the $B$ field to twistor space \cite{Kmec:2025ftx} and as 1-form symmetry bulk generators of the $S$-algebra \cite{Freidel:2026iia}.
Equation \eqref{radialbbQ} implies that all $\bbQ_s$ are fully determined by the set of higher-spin charge aspects on $\scri$, namely $\Q$ and $\bQ$, defined by \eqref{NewChargeAnsatz}.
The aspects $(\Q,\bQ)$ are then related to the usual NP scalars. 
The $\bbQ_s$ are thus physical in that sense.
We give a more detailed discussion of the statements of this remark in \autoref{app:QtQ}. 
As an example, we find that the first 3 terms in the $\rho$ expansion of the first new higher-spin NP scalar, namely $\bbQn{2}{0},\bbQn{2}{1}$ and $\bbQn{2}{2}$, are related to the field strength according to\footnote{$\bDYM^{-1}$ is defined in \eqref{bDYMinverse}.}
\bs \label{bbQvsFmunu}
\begin{align}
    \bbQn{2}{0} &=-\bDYM^{-1}\np{0}{1}, \\
    \bbQn{2}{1} &=-\bDYM^{-1}\Big(2\np{0}{2}+\big[\bnp{0}{0},\bDYM^{-1}\np{0}{1}\big]_\g\Big), \\
    \bbQn{2}{2} &=-\frac12\bDYM^{-1}\left(6\np{0}{3}+ \Big[\bDYM\bnp{0}{0},\bDYM^{-2}\Big(2\np{0}{2}+ \big[\bnp{0}{0},\bDYM^{-1}\np{0}{1}\big]_\g\Big)\Big]_\g\right. \\
    &\qquad\quad\qquad \left. +\,3\Big[\bnp{0}{0},\bDYM^{-1}\Big(2\np{0}{2}+\big[\bnp{0}{0},\bDYM^{-1}\np{0}{1}\big]_\g\Big) \Big]_\g+ \Big[\bnp{0}{1},\bDYM^{-1}\np{0}{1}\Big]_g\right) \nn\\
    &\quad+\frac12\Big[\bnp{0}{0},\bDYM^{-2}\Big(2\np{0}{2}+ \big[\bnp{0}{0},\bDYM^{-1}\np{0}{1}\big]_\g\Big)\Big]_g. \nn
\end{align}
\es

\subsection{Evolution equations \label{sec:bbQevol}}

Since we are \emph{by definition} imposing the radial evolution for $\bbQ$, the remaining equations are the time evolution in the $u$-direction. 
The latter are conveniently written in terms of the basic pattern,
\begin{equation} \label{Edef}
    \Pat_s:=D_u\bbQ_s-\Dz\bbQ_{s-1}\quad \in~\CcargM{3,s},
\end{equation} 
which is known to be the origin of the $S$-algebra when projected onto $\scri$, \cite{Freidel:2023gue, Cresto:2025bfo}. 
The equations \eqref{YMu} and \eqref{YMm} are simply
\be 
 \boxed{ \Pat_0=\Pat_1=0} .
\ee 
Consequently, since the equation $\Pat_1=0$ is valid in the bulk, we can derive an arbitrary number of times with respect to $\rho$ and conclude that
\begin{equation} \label{paRhosPat}
    \pa_\rho^s\Pat_1=0,\quad s\in\N.
\end{equation}
This is the starting point in the derivation of the evolution equations. Observe that using \eqref{radialbbQ}, \eqref{NPscalars2}, the fact that $[D_\mu,D_\nu]\,\cdot=[F_{\mu\nu},\cdot]_\g$ and recalling that we are in radial gauge so that $D_\rho = \pa_\rho$, we can evaluate the radial evolution of $\Pat_s$, for an arbitrary $s\geq 1$,
\begin{align} \label{paRhoPatInterm}
    \pa_\rho \Pat_s &=-D_u\Dbz\bbQ_{s+1} +\Dz\Dbz\bbQ_s
    +\big[F_{\rho u}, \bbQ_s\big]_\g- \big[F_{\rho z}, \bbQ_{s-1}\big]_\g \nn\\
    &=-\Dbz\big(D_u \bbQ_{s+1}-\Dz\bbQ_s\big) +\big[F_{\rho u}+F_{z\bz}, \bbQ_s\big]_\g- \big[F_{\rho z}, \bbQ_{s-1}\big]_\g
    -\big[F_{u\bz},\bbQ_{s+1}\big]_\g \nn \\
    &=-\Dbz\Pat_{s+1} \underbrace{-2\big[\bbQ_0,\bbQ_s\big]_\g +\big[\bbQ_1,\bbQ_{s-1}\big]_\g+\big[\bbQ_{-1}, \bbQ_{s+1}\big]_\g}_{\text{\scalebox{1.3}{$:=\Pair{\bbQ,\bbQ}_s$}}}.
\end{align}
This allows us to recursively generate the time evolution equations for higher values of $s$. We write it in a compact form using the pairing \eqref{eq:def_pairing_spin}:\footnote{$\Pat$ naturally stands for the graded vector of all $\Pat_s$, $s\geq 0$, namely $\Pat\in\big(\text{$\sfV_3$}\backslash\, \CcargM{3,-1}\big)$.}
\begin{align} \label{paRhoPat}
    \boxed{-\pa_\rho \Pat=\Dbz\Pat -\Pair{\bbQ,\bbQ}} \quad \in\sfV_4.
\end{align}
The reader should keep in mind that while $\Dbz$ (and $\Dz$) satisfies the Leibniz rule on the Lie algebra bracket $[\cdot\,,\cdot]_\g$, it does not with the pairing \eqref{eq:def_pairing_spin}.
Notice also the special value $\Pair{\bbQ,\bbQ}_0=0$. The fact that the source term $\Pair{\bbQ,\bbQ}$ on the RHS of \eqref{paRhoPat} is quadratic in the charges $\bbQ$ plays an important role in the following.

Thanks to \eqref{paRhoPat}, we see that \eqref{paRhosPat} constrains $\Pat_{s+1}$. Using \eqref{paRhosPat} combined with \eqref{paRhoPat}, we find that the radial derivatives of $\Pat_1$ are sourced by three types of terms: purely quadratic in $\bbQ$, linear in $\Pat$, and the rest at least linear in $\bbbQ$ and quadratic in $\bbQ$. 
Indeed, \eqref{paRhosPat} takes the remarkable form\footnote{As the reader can see, we chose the label $s$ to refer to the degree of $\Pat_s$ appearing in \eqref{LopDef}. 
The spin weight of \eqref{bbQevol} is always 1 (since it is a rewriting of \eqref{paRhosPat}).}
\bs \label{bbQevol}
\begin{equation} 
    \boxed{(\Lop \Pat)_s  =\SD_{s-1} +\ASDK_{s-1}},\quad s\geq 1,
\end{equation}
where 
\begin{equation} \label{LopDef}
    (\Lop \Pat)_s := \Dbz^{s-1} \Pat_s + \ASD_{s-1},\quad s\geq 1\qquad\textrm{and}\qquad (\Lop\Pat)_0:=\Pat_0.
\end{equation}
\es
The source term $\SD_s=\SD_s(\bbQ,\bbQ)$ is quadratic in $\bbQ$ while $\ASD_s= \ASD_s (\bbQ,\bbbQ; \Pat)$ depends linearly on the pattern $\Pat$. $\ASDK_s(\bbbQ;\bbQ,\bbQ)$ is at least quadratic in $\bbQ$ and both $\ASD$ and $\ASDK$ are at least linear in $\bbbQ$. These source terms satisfy the recursion relations summarized below.

For illustration, we give the first two sets of terms. Evaluating \eqref{paRhoPat} at degree 1,\footnote{And using $\Pat_1=0$, which means that $\SD_0=\ASD_0=\ASDK_0=0$.} we immediately identify
\begin{equation} \label{spin1currentBis}
    \SD_1=\Pair{\bbQ,\bbQ}_1,\qquad \ASD_1=0,\qquad\ASDK_1=0.
\end{equation}
Besides,\footnote{$\ASD_0=\ASD_1=0$ can simply be viewed as a consequence of $\Pat_0=\Pat_1=0$.}
\begin{align} \label{spin2currentBis}
    \SD_2= \Dbz\Pair{\bbQ,\bbQ}_2+ \Pair{\Dbz\bbQ,\bbQ}_1+\Pair{\bbQ,\Dbz\bbQ}_1 , \qquad \ASD_2=\big[\bbbQ_1,\Pat_2\big]_\g, \qquad \ASDK_2=0,
\end{align}
which means
\begin{align} \label{EvolbbQ3}
    \Dbz^2\Pat_3 +\big[\bbbQ_1,\Pat_2\big]_\g
    =\SD_2 &=\Dbz\big[\bbQ_{-1},\bbQ_3\big]_\g+ \big[\bbQ_{-1},\Dbz \bbQ_3\big]_\g-\big[\Dbz\bbQ_0,\bbQ_2\big]_\g \nn\\
    &-3\big[\Dbz \bbQ_1,\bbQ_1\big]_\g-5\big[\bbQ_0,\Dbz\bbQ_2\big]_\g.
\end{align}
The general forms of $\SD, \ASD$ and $\ASDK$ can be found by iteratively computing $\pa_\rho$ of the previous equation, as in \eqref{paRhoPatInterm}. In \autoref{app:proof_recursive_formulas}, we compute $\SD_3,\ASD_3$ and $\ASDK_3$ (which is the first non-zero $\ASDK_s$) and show that in general, for $s\geq 1$, the currents satisfy the following recursions.
$\SD_s$ is built from $\SD_{s-1}$ and $\Pair{\bbQ,\bbQ}_s$, while $\ASD_s$ is determined by $\ASD_{s-1}$ and $\Pat_s$, according to
\bs \label{patternGJK}
\begin{empheq}[box=\fbox]{align} 
    \SD_s( \bbQ, \bbQ) &= \Dbz^{s-1} \Pair{\bbQ,\bbQ}_s +\SD_{s-1}(\Dbz\bbQ,\bbQ)+\SD_{s-1}(\bbQ,\Dbz\bbQ),\\
    \ASD_s(\bbQ,\bbbQ;\Pat)&=\big(\Dblack(\Dbz^{s-1}\Pat)\big)_1+\ASD_{s-1}(\Dbz\bbQ,\bbbQ;\Pat)+\ASD_{s-1}(\bbQ,\Dz\bbbQ;\Pat) \\
    &+\ASD_{s-1}(\bbQ,\bbbQ;\Dbz\Pat)+\Dwhite\ASD_{s-1}(\bbQ,\bbbQ;\Pat), \nn
\end{empheq}
where $\vartriangleright, \blacktriangleright$ were introduced in \eqref{eq:defWhiteBlackActions} and the operator $\Dblack$ replaces every instance of $\Dbz$ with $\bbbQ\blacktriangleright$ instead of that particular $\Dbz$.
Similarly, the operator $\Dwhite$ replaces each $\Dz$ by $\bbQ\vartriangleright$ and each $\Dbz$ by $\bbbQ\blacktriangleright$. See equation \eqref{defDblack} and the comments after equation \eqref{spin4current} for more details.
The recursion for $\ASDK_s$ is more complicated and involves $\ASDK_{s-1},\SD_{s-1}$ and $\ASD_{s-1}$:
\begin{empheq}[box=\fbox]{align} 
    \ASDK_s(\bbbQ;\bbQ,\bbQ) &= \ASDK_{s-1}(\Dz \bbbQ;\bbQ,\bbQ)+\ASDK_{s-1}(\bbbQ;\Dbz\bbQ,\bbQ) +\ASDK_{s-1}(\bbbQ;\bbQ,\Dbz\bbQ) \\
    &+\ASD_{s-1}\big(\bbQ,\bbbQ;\Pair{\bbQ,\bbQ}\big) +\Dblack\SD_{s-1}(\bbQ,\bbQ)+\Dwhite\ASDK_{s-1}(\bbbQ;\bbQ,\bbQ). \nn
\end{empheq}
\es
Notice that the dependency in $\bbbQ$ of $\ASD$ and $\ASDK$ always enters as $\big(\Dz^{n-1}\bbbQ\big)_1=\Dz^{n-1}\bbbQ_n,\,n\geq 1$.

A direct consequence of the above recursive formulas is that $\Lop$ is a triangular operator on $\{ \Pat_s\}_{s\geq0}$. In other words, from \eqref{patternGJK}, we can inductively show that
\be \label{eq:def_J_linear_coef}
    \ASD_s (\bbQ, \bbbQ ; \Pat) = \sum_{i=0}^{s} \ASD_{s,i} (\bbQ, \bbbQ)\,\Pat_i ,
\ee 
where $ \ASD_{s,i} (\bbQ, \bbbQ)$ is a linear operator acting only on $\Pat_i$. 
We capitalize on this property in \autoref{sec:Perturbative}.
For concreteness and since we need this expression in what follows, we give the first few entries of the operator $\Lop$:
\begin{equation} \label{LopTriangular}
    \Lop\Pat = \left( \begin{matrix}
    1 \\
    0 & 1 \\
    0 & 0 & \Dbz \\
    0 & 0 & \text{ad}_{\bbbQ_1} & \Dbz^2 \\
    0 & 0 & \text{ad}_{D_z \bbbQ_2} & 2 \text{ad}_{\bbbQ_1}\Dbz + \Dbz \text{ad}_{\bbbQ_1} & \Dbz^3 \\
    \vdots & \vdots & \vdots & \vdots & \vdots & \ddots
\end{matrix} \right)
\left(\begin{matrix}
    \Pat_0 \\
    \Pat_1 \\
    \Pat_2 \\
    \Pat_3 \\
    \Pat_4 \\
    \vdots
\end{matrix} \right).
\end{equation}

The important fact is that \textit{evaluating such relation \eqref{bbQevol} on $\scri$ using \eqref{NewChargeAnsatz} leads to an EOM for $\Q_{s}$, whose solution turns into an algebraic problem}, as we show in \hyperref[sec:gExpansion]{subsections} \ref{sec:gExpansion} and \ref{sec:PerturbativeConstruction}.

\subsection{What we have achieved so far \label{sec:recap}}

We introduced a new set of variables $\bbQ,\bbbQ$.
The latter is a field redefinition from the usual field strength.
More precisely, cf.~\eqref{bbQvsFmunu}, it is a non-local (onto the sphere) transformation of the Newman-Penrose scalars and their complex conjugate, namely of the self-dual and anti-self-dual parts of $F_{\mu\nu}$.
The relevant information in $(\bbQ,\bbbQ)$ is their value $(\Q,\bQ)$ on $\scri$, see \eqref{NewChargeAnsatz}, which determines their entire radial dependence thanks to \eqref{radialbbQ}.
While the original NP variables $\nps{}$ and $\bnps{}$ gather the SD and ASD parts of the data, we propose to interpret $\Q$ and $\bQ$ as \textit{a new notion of holomorphic and anti-holomorphic (in field space) split of the data}.

In addition, let us mention two features of the equations of motion written in terms of $(\Q,\bQ)$ (or equivalently \eqref{bbQevol} since the functional form is identical before and after projection on $\scri$, such that for the current discussion, statements about $\Q$ or $\bbQ$ are interchangeable).
We denote $(\Pat,\SD,\ASD,\ASDK)|_{\rho=0}\equiv (\sfPat,\sfSD,\sfASD,\sfASDK)$.

Firstly, $\ASD$ depends on the pattern $\Pat$.
This is a key aspect of the upcoming demonstrations and is highly non-trivial from the perspective of the EOM written à la NP \cite{Cresto:2025fbc}.
We refer the reader to the ``historical'' review in \autoref{app:historicalComparison}, and in particular to \eqref{phi0n} and \eqref{tQevol}, for a summary of \cite{Cresto:2025fbc}.
Stripping all the details, the main point of the latter is that the EOM have the structure (see \eqref{phi0n} for the actual expression)
\begin{equation} \label{pauphi0roughly}
    \pa_u\nps0+\bDYM\DYM\nps0\sim \big[\nps0,\nps0\big]_\g+ \big[\nps0,\bnps0\big]_\g+\big[\nps0,[\bnps0,\nps0]_\g\big]_\g.
\end{equation}
As we explain in \autoref{subsec:problem}, the issue for making the link to the $S$-algebra pattern \eqref{eq:basic_recursion} comes from the quadratic terms of the type $\big[\nps0,\bnps0\big]_\g \sim\big[\tQ,\tbQ\big]_\g$, (recall the definition \eqref{intro1}).
Let us then compare \eqref{pauphi0roughly} to \eqref{bbQevol}.
The LHS corresponds to the term $\Dbz^{s-1}\Pat_s$.
On the RHS, the commutator $[\nps0,\nps0]_\g$ is similar to the current $\SD$.
The major effect of the change of variable to $(\bbQ,\bbbQ)$ is to have been able to recast the commutators involving $\bnps0$ into a contribution proportional to $\Pat$.
As a result, the term $\ASD(\bbQ,\bbbQ;\Pat)$ (which precisely regroups the aforementioned contributions) can be moved to the LHS and regarded as a field-dependent linear operator acting on the tower of $\Pat$.
Although we work in YM theory, we point out the gravitational analysis of \cite{Geiller:2024bgf}, where in section 3, Geiller first pointed out the need to modify the relationship between the Weyl coefficients and the charge aspects.
We are explicitly implementing this intuition for Yang-Mills. 
We hope that our prescription of defining $\Q_s$ from the radial part of the Lax pair will bear fruit in the gravity case as well.
We see this field redefinition as a change of complex structure in field space.

To illustrate the previous paragraph with an example, consider the spin 3 charge, where the difference between $\Q$ and $\tQ$ as defined in \eqref{intro1} (or \eqref{ansatzcharge}) first appears.
In that case, the EOM for $\tQ_3$ is\footnote{We use \eqref{tASD2} and the fact that $\Q_s=\tQ_s$ for $s=-1,0,1,2$, cf.~\eqref{newQoldQ}.}
\bs
\begin{align}
    \bDYM^2\tPat_3 &=\tSD_2+\tASD_2 \label{evoltQ2}\\
    \textrm{where}\quad\qquad \tASD_2 &=\big[\bDYM\bQ_0,\Q_2\big]_\g+\big[\bQ_1,\DYM \Q_1\big]_\g \\
    &=\pa_u\big[\bQ_1,\Q_2\big]_\g-\big[\bQ_1,\sfPat_2\big]_\g. \nn
\end{align}
\es
$\tSD_2=\sfSD_2(\tQ,\tQ)$ is given by \eqref{tSD2}.
Denoting $\Delta_3=\Q_3-\tQ_3$, we deduce that $\sfSD_2-\tSD_2=\big[\Q_{-1},\bDYM\Delta_3\big]_\g+\bDYM\big[\Q_{-1},\Delta_3\big]_\g$.
Besides, $\pa_u\Delta_3=\sfPat_3-\tPat_3$.
Now notice the effect of the following change of variables:
\begin{align}
    \bDYM^2\Delta_3=-\big[\bQ_1,\Q_2\big]_\g \qquad &\Rightarrow\qquad \bDYM^2\pa_u\Delta_3 =\sfSD_2-\tSD_2-\tASD_2-\big[\bQ_1,\sfPat_2\big]_\g,
\end{align}
which simplifies to $\bDYM^2\sfPat_3+\big[\bQ_1,\sfPat_2\big]_\g=\sfSD_2$.
Comparing the latter with \eqref{evoltQ2}, we see that the SD-ASD interaction terms originally coming from $[\nps0,\bnps0]_\g$ have been entirely re-absorbed into a contribution proportional to $\sfPat_2$ (and the fact that $\Q_3$ depends on both $\nps0$ and $\bnps0$---see \eqref{Qnps0bnps0}).

The second feature of the EOM written in the $(\Q,\bQ)$ basis is that the number of interaction vertices grows linearly with $s$.
Indeed, first note that \eqref{pauphi0roughly} contains interactions with one commutator or two nested commutators.
From the perspective of the YM action, these naturally come from the cubic and quartic vertices, respectively.
In \eqref{bbQevol} however, there are interactions with order $s$ nested commutators, which would then correspond to vertices with order $s$ legs.
The recursive formulas \eqref{patternGJK} clearly show that they originate from the action of the operator $\Dwhite$ onto the previous current, which inserts new commutators within the ones already present.
Nevertheless, all the higher order interaction vertices contained in $\ASDK$ are recursively built from $\Pair{\bbQ,\bbQ}_s$, as one can also see from \eqref{patternGJK}.
We leave for future work the action formulation of this tower of interactions and the potential relationship with the YM action on $\scri$ of \cite{Opreij:2026bdx}.

The Yang-Mills equations are therefore reorganized as a linear, recursively structured problem for $\Pat_s$, sourced by interactions of higher holomorphic degree. 

In order to show how the decomposition \eqref{bbQevol} provides a natural starting point for a perturbative treatment, \emph{around the $S$-algebra pattern}, of the full Yang-Mills dynamics, we introduce a new notion of coupling constant in \autoref{sec:HoloCoulping}.

Before that, we restrict ourselves to SDYM and connect the charge aspects $\Q$ to the Leznov potential.
This provides a complementary viewpoint to the discussion in terms of NP scalars of \autoref{app:historicalComparison}.

\subsection{Characterization of SDYM \label{sec:Leznov}}

It is important to understand how the field space notion of holomorphicity in the new variables $(\Q,\bQ)$ relates to the self-dual and anti-self-dual solution spaces.
On the one hand, the calculation \eqref{bbQsn} makes explicit that the entirety of the radial dependence of $\bbQ$ is determined by $\Q$ (and $\bQ$).
Since the first three $\bbQ_s$, $s=-1,0,1$, are the usual Newman-Penrose scalars, it also means that
\begin{equation}
    \big(\bQ=0\quad\Leftrightarrow\quad\bbbQ=0\big) \quad\Rightarrow\quad \textrm{SD}.
\end{equation}
On the other hand, imposing self-duality means that $\bbbQ_s$, $s\geq 2$, vanishes up to the freedom of the kernel of the various $\DYM$ operators necessary to connect $\bbbQ_s$ to $\bnps0$, cf.~\eqref{bbQvsFmunu}.
Equivalently, using \eqref{Q3vstQ3}, we see that the SD conditions on $\bQ_2$ and $\bQ_3$ are $\DYM\bQ_2=0$ and $\DYM^2\bQ_3+[\Q_1,\bQ_2]_\g=0$.
The solutions $\bQ_s$ of such equations, cf.~\eqref{solInhomogeneousPathOrderedExp}, are thus built from the kernel of $\DYM$.
The SD condition is therefore weaker than $\bQ=0$.
It could be worth investigating such a sector of the solution space.
Besides, notice that, as a direct consequence of \eqref{radialbbQ} (see \eqref{bbQrecursion} and \eqref{bbQnslinear} for more detailed formulas), the NP scalars satisfy $\np{n}{s}=\bbQn{1-n}{s}\SDeq\frac{(-1)^s}{s!}\bDYM^s \Q_{s+1-n}$, for $n=0,1,2$.

Leaving these technicalities aside, we focus on SDYM setting $\bbbQ=0$ and connect the Leznov potential $\Lez$ \cite{Leznov:1986mx, parkes1992cubic, Chalmers:1996rq} to the charge aspects $\Q_s$.
This corresponds to yet another formulation of self-dual YM (see also the end of \autoref{sec:SalgebraCharges} for a comment about the $BF$ formulation), whose relation with higher-spin charges was already explored in \cite{Kmec:2025ftx}.
We point out in particular the proof that the $S$-algebra charges $\Qcal_s$ generate commuting flows of perturbation in the moduli space of SDYM gauge potentials.
In the following, we give a minimalist, self-contained presentation, which relates $\Lez,\bbQ,\Q$ and $\nps0$.

The equation we have to solve is \eqref{bbQevol} at $\bbbQ=0$, i.e.
\be \label{SDYMEOM}
    \Dbz^{s-1}\Pat_s=\SD_{s-1},
\ee 
where $\SD$ is explicitly given by \eqref{patternGclosed}:
\begin{equation}
    \SD_s=\sum_{n=0}^{s-1}\sum_{k=0}^n\binom{n}{k}\Big( \Dbz^{s-1-n}\Pair{\Dbz^k\bbQ,\Dbz^{n-k}\bbQ}\Big)_1.
\end{equation}
Let us use the Leznov gauge:
From the condition $\bbbQ_1 = 0$ (i.e.~$F_{\rho \bz} = 0$, cf.~\eqref{NPscalars2}), consider the local solution
\be 
    A_\rho = 0 ,\qquad A_{\bz} = 0.
\ee 
$A_{\bz} = 0$ can be relaxed by introducing a holomorphic frame; see below.
The second equation, $\bbbQ_0 = 0$, is solved by considering the Leznov potential $\Lez$ such that 
\be \label{eq:leznov_gauge}
A_u = -\bD \Lez, \quad A_z = \partial_\rho \Lez.
\ee 
The remaining condition, $\bbbQ_{-1}=0$, results in the Leznov equation for $\Lez$, and contains the evolution information of the charges:
\be \label{eq:Leznov_eq}
    \pa_u\pa_\rho \Lez  + \partial_{z}\bD \Lez + [\partial_\rho \Lez , \bD \Lez]_\g = 0 .
\ee 
Finding a solution to \eqref{SDYMEOM} is equivalent to solving \eqref{eq:Leznov_eq}, as we now show.
Since the radial recursion equation \eqref{radialbbQ} reduces to $\pa_\rho \bbQ_s = -\bD\bbQ_{s+1}$, we infer that
\be \label{eq:bbbQ_to_Lez}
    \bD^{s-1} \bbQ_{s} =(-1)^{s-1}\pa_\rho^{s-1}\bbQ_1= (-1)^{s} \pa_\rho^{s+1} \Lez,\qquad s\geq 1.
\ee
Furthermore,
\begin{equation}
    \bbQ_{-1}=-\bD^2\Lez\qquad\textrm{and}\qquad\bbQ_0 =\bD\pa_\rho\Lez.
\end{equation}
Therefore, at null infinity, defined by $\rho =0$, the Taylor expansion of the Leznov potential is given by\footnote{Keep in mind that $\Q$ here is associated with the Leznov gauge \eqref{eq:leznov_gauge}. 
See \eqref{eq:Full_Lez_null_inf} for the final result in radial gauge (we use the same notation $\Q$ in both cases, but it is clear from the context that they are related by the gauge transformation $U$).} 
\be \label{eq:Lez_null_inf}
    \Lez = \Lez^{(0)} + \rho \Lez^{(1)} -\rho^2 \sum_{s=0}^{\infty} \frac{(-1)^{s}\rho^{s}}{(s+2)!}\bD^s \Q_{s+1},
\ee 
where the initial data are related to $\Q$ by $\bD^2 \Lez^{(0)} = -\Q_{-1}$ and $\bD\Lez^{(1)} = \Q_0$. 
In other words, if $\Lez=\sum\rho^s\Lez^{(s)}$, then $\Lez^{(s)}=\frac{(-1)^{s-1}}{s!}\bD^{s-2}\Q_{s-1}$, $s\geq 0$.
Plugging \eqref{eq:Lez_null_inf} into \eqref{eq:Leznov_eq}, we compute without difficulty
\begin{equation}
    \eqref{eq:Leznov_eq}\quad\Leftrightarrow\quad \bD^{s-1}\big(\pa_u \Q_s-\pa_z \Q_{s-1}\big)=\sum_{k=0}^s\binom{s}{k}\big[\bD^{k-1}\Q_k,\bD^{s-k-1}\Q_{s-k-1}\big]_\g,
\end{equation}
which, when using $\Lez^{(1)}=A_z^{(0)}$, also takes the form\footnote{For $s=0$, we have $\pa_u \Q_0-\DYM \Q_{-1}=[\bD\Lez^{(0)},\Q_0]_\g$.}
\begin{equation}
    \bD^{s-1}\big(\pa_u \Q_s-\DYM \Q_{s-1}\big)=\mathsf{M}_{s-1},\qquad s\geq 1,
\end{equation}
where
\begin{equation}
    \mathsf{M}_{s-1}=\sum_{k=1}^s\binom{s}{k}\big[\bD^{k-1}\Q_k,\bD^{s-k-1}\Q_{s-k-1}\big]_\g -\sum_{k=1}^{s-1}\binom{s-1}{k}\big[\bD^{k-1}\Q_0,\bD^{s-k-1}\Q_{s-1}\big]_\g.
\end{equation}
The latter amounts to $\sfSD_{s-1}$ in the Leznov gauge, which has the simplification $\Dbz \to\bD$ due to the vanishing of $A_{\bz}$. 

To lift the restriction $A_{\bz}=0$ and come back to the radial gauge we used in full Yang-Mills, consider a general frame\footnote{We impose the radial gauge $A_\rho = 0$ on the dressed connection by assuming a frame $U$ which is $\rho$-independent.} $U(u,z,\bz)$, group-valued, and a solution $\Lez$ to the Leznov equation \eqref{eq:Leznov_eq}.
Then, 
\bs \label{newgauge}
\be 
A_\rho & = 0, & A_{\bz} &= - \bD U U^{-1}, \\
A_u &= -U\bD\Lez U^{-1} - \pa_u U U^{-1}, & A_z &= U\pa_{\rho}\Lez U^{-1} - \pa_z U U^{-1}, 
\ee
\es
is a SD connection in radial gauge. 
As we showed in \eqref{eq:M_integral_eq}, we can solve $U$ in terms of $A_{\bz}$. 
Then, the expression of the charges descends from a dressing of $\Lez$ via $U$. 
Indeed,
\be 
    \hat{\Lez} = U\Lez U^{-1}
\ee 
solves \eqref{eq:Leznov_eq} where $\pa_\mu\to D_\mu$ and $D_\mu$ is built from \eqref{newgauge}.
We also deduce that
\be 
    \boxed{D_{\bz}^{s-1} \bbQ_{s} = (-1)^{s} \partial_\rho^{s+1} \hat{\Lez}}, \qquad s\geq 1,
\ee 
such that
\be \label{eq:Full_Lez_null_inf}
    \boxed{\hat\Lez = \hat{\Lez}^{(0)} + \rho \hat{\Lez}^{(1)} -\rho^2 \sum_{s=0}^{\infty} \frac{(-1)^{s}\rho^{s}}{(s+2)!}\bDYM^s \Q_{s+1}},
\ee 
with initial data given by $\bDYM^2\hat{\Lez}^{(0)} =-\Q_{-1}$ and $\bDYM \hat{\Lez}^{(1)}= \Q_0$.

Hence, \textit{the asymptotic expansion of the Leznov potential encodes the charge aspects} $\Q_s$.
Therefore, a solution for $\Q$ determines a solution for $\hat\Lez$ (and for $\bbQ$) and vice versa.
In the SD case, $\Q_s \equiv \tQ_s$---see \autoref{app:QtQ}---and $\hat{\Lez}$ is closely related to $\nps0$ since $\hat{\Lez}^{(s+2)}=-\frac{1}{(s+1)(s+2)}\np{0}{s}$ for $s\geq 0$, as a direct consequence of $\np{0}{s}=\frac{(-1)^s}{s!}\bDYM^s\tQ_{s+1}$.

\subsection{Holomorphic coupling constants \label{sec:HoloCoulping}}

We evaluate the EOM \eqref{bbQevol} at $\rho=0$, where we introduce the notation
\be \label{scriProjection}
    (\Pat,\SD,\ASD,\ASDK)|_{\rho=0}\equiv (\sfPat,\sfSD,\sfASD,\sfASDK), \quad \bbQ_s|_{\rho=0}=\Q_s , \quad (\Dz,\Dbz)|_{\rho=0}= (\DYM,\bDYM).
\ee 
Since $A_u^{(0)}=0$, we also have that the covariant derivative in the $u$-direction is simply a partial derivative, $D_u|_{\rho=0}=\pa_u$. 
The projected equation \eqref{bbQevol} is thus 
\begin{equation} \label{EOMQcompact}
    \boxed{\sfPat_0=0} \qquad\textrm{and}\qquad \boxed{\bDYM^{s-1}\sfPat_s+\sfASD_{s-1}=\sfSD_{s-1} +\sfASDK_{s-1}},\quad s\geq 1.
\end{equation}

We introduce \emph{asymptotic holomorphic and anti-holomorphic couplings} $g$ and $\bg$ such that 
\be \label{defRescaling}
    \boxed{\Q_{-1} \mapsto g \Q_{-1} , \qquad  \bQ_{-1} \mapsto \bg \bQ_{-1}}.
\ee 
Via \eqref{NPscalars2}, we see that this implies the rescalings $\bA \mapsto g \bA$ and $\cA \mapsto \bg \cA$.
In particular, 
\begin{equation} \label{rescaledDYM}
    \DYM=\pa_z+\bg[\cA,\cdot]_\g, \qquad
    \bDYM =\bD+g[\bA,\cdot]_\g.
\end{equation}
These expressions determine the $g,\bg$ dependence of the subsequent charges. 
We emphasize that we take $g$ and $\bg$ to be independent, in the usual complexification of YM, by taking $\cA,\bA$, and thus $\Q,\bQ$, to be independent.

The crucial point is that $\Q$ is at least linear in $g$ (and $\bQ$ is at least linear in $\bg$).
Therefore, under the rescaling \eqref{defRescaling}, they satisfy 
\be \label{eq:Q_exp_g_bg}
    \Q\mapsto g\Q=g \sum_{p=0}^{\infty} g^p \Q^{(p)} \quad \text{ where }\quad \Q^{(p)}:=\sum_{q=0}^{s+1} \bg^{\bq} \Q{}{p,\bq}, 
\ee 
and $\overline{\Q{}{p,\bq}}=\bQ^{(q,\bar p)}$.
The superscript $^{(p,\bq)}$ indicates the order in the $g, \bg$ expansion.\footnote{Up to the fact that we factor out one power of $g$ and one power of $\bg$ for $\Q$ and $\bQ$, respectively.}
We emphasize that, once we use the rescaled quantities, then $g=0$ \emph{does not mean} $\Q=0$!
The exact ranges of $p$ and $\bar q$ as a function of $s$ are worked out in \autoref{app:gbgExp}.
They satisfy
\begin{align} \label{eq:Q_exp_g_bg_bis}
    \Q_s=\Q_s^{(0)}\quad\textrm{for}\quad s=-1,0,1,~\qquad \textrm{and}\qquad~ \Q_s =\sum_{p=0}^\infty g^p \Q{s}{p} \quad\textrm{for}\quad s\geq 2, 
\end{align}
together with
\begin{equation} \label{bound}
    \boxed{\deg_{\mkern1mu\bg} \Q_s\leq s+1}.
\end{equation}
This bound is a major feature of our double $g\bg$-expansion.
This triangular structure in the $(\bg,s)$ plane was already present for $\Qcal_s$, as originally emphasized by FPR \cite{Freidel:2023gue}.
It turns out to survive at any order in $g$.

\paragraph{Remark:} \label{remarkgYM}
The \textit{asymptotic} couplings should not be confused with the YM \textit{bulk} coupling constant $g_{\textsc{ym}}$.
Indeed, consider for example the bulk connection $A_z$, which, using \eqref{AsToPhis} and \eqref{Q3vstQ3}, reads
\begin{equation}
    A_z=\cA-\sum_{s=1}^\infty \frac{\rho^s}{s}\np{0}{s-1} =\cA-\rho \Q_1+\frac{\rho^2}{2}\bDYM \Q_2-\frac{\rho^3}{6}\left(\bDYM^2 \Q_3+\big[\bQ_1,\Q_2\big]_\g\right) +\ldots.
\end{equation}
$g_{\textsc{ym}}$ would simply rescale $A_z$ on the LHS, while $g,\bg$ appear on the RHS according to \eqref{eq:Q_exp_g_bg}.

\section{Perturbative approach} \label{sec:Perturbative}

After having introduced all the formalism in the previous section, in \autoref{sec:SalgebraCharges} we demonstrate the sought-after relationship between the asymptotic higher-spin charge aspects $\Q_s$ and the $S$-algebra charge aspects $\Qcal_s$, defined as the solutions of equation \eqref{EOMQcal}.
Then, \autoref{sec:gExpansion} shows how to solve $\Q$ at any order in $g$ assuming that $\bQ$ is a fixed background.
The algorithm for determining the perturbative solution in $(g,\bg)$ is finally given in \autoref{sec:PerturbativeConstruction}.

\subsection{$S$-algebra symmetry as holomorphic linearization \label{sec:SalgebraCharges}}

In this subsection, we show the connection between the asymptotic higher-spin charge aspects $\Q$ and the $S$-algebra generators $\Qcal$ studied in \cite{Freidel:2023gue, Cresto:2025bfo}.
As a reminder, the latter are solutions to the asymptotic equations
\begin{equation} \label{EOMQcal}
    \cPat_s:=\pa_u\Qcal_s-\DYM\Qcal_{s-1} = 0, \quad s\geq 0.
\end{equation}
We now show that after the rescaling defined in \eqref{eq:Q_exp_g_bg},
\begin{equation} \label{Qcal=Q0}
    \boxed{\Qcal=\Q{}{0}}.
\end{equation} 
The proof has two parts. Firstly, notice that \eqref{eq:Q_exp_g_bg} combined with the defining properties of $\sfSD$ and $\sfASDK$---namely quadratic in $\Q$ for the former and at least linear in $\bQ$ plus quadratic in $\Q$ for the latter, cf.~\eqref{bbQevol}, \eqref{patternGJK} and \eqref{spin3currentK}---immediately implies that
\begin{equation}
    \sfSD + \sfASDK \mapsto g^2\big(\sfSD+\bg\sfASDK\big).
\end{equation}
Besides, $\sfASD$ always contains a part involving one $\bQ$ and the pattern $\sfPat$---see \eqref{patternGJK} and \autoref{app:proof_recursive_formulas}---such that
\begin{equation}
    \sfASD\mapsto g\bg\sfASD.
\end{equation}
It is also clear that
\begin{equation}
    \bDYM^{s-1}\sfPat_s \mapsto g\bDYM^{s-1}\sfPat_s.
\end{equation}
In a similar fashion as \eqref{eq:Q_exp_g_bg}, we then use the notation\footnote{These are the quantities appearing on the RHS of the last three equations.}
\begin{align}
    \big(\sfPat,\sfASD,\sfSD,\sfASDK\big)= \sum_{p=0}^{\infty} g^p\big(\sfPat,\sfASD,\sfSD, \sfASDK\big)^{(p)},\quad\textrm{with}\quad \big(\sfPat,\sfASD,\sfSD, \sfASDK\big)^{(p)}= \sum_{\bq}\bg^{\bq} \big(\sfPat,\sfASD,\sfSD, \sfASDK\big)^{(p,\bq)}.
\end{align}
Therefore,
\begin{equation} \label{EOMQcompactgbg}
    \frac{1}{g}\cdot\eqref{EOMQcompact}\mapsto \bDYM^{s-1}\sfPat_s+\bg\sfASD_{s-1} =g\big(\sfSD_{s-1}+\bg\sfASDK_{s-1}\big).
\end{equation}
After rescaling, the RHS of the equality is $\cO(g)$ and thus vanishes in the $g\to 0$ limit.

Secondly, recall that $\sfASD_1=0$, cf.~\eqref{spin1currentBis}, such that $\sfPat_2 =g\bDYM^{-1}\sfSD_1$.
In other words, $\sfPat_2^{(0)}=0$.
Now, the key feature of the current $\sfASD$ comes into play: $\sfASD_2$ involves $\sfPat_2$ (see \eqref{spin2currentBis}), and in particular, $\sfASD_2^{(0)}$ involves $\sfPat_2^{(0)}$, which vanishes.
This means that $\sfPat_3^{(0)}=0$.
Since $\sfASD_{s-1}^{(0)}$ involves at most $\{ \sfPat_n^{(0)}\}_{n=2}^{s-1}$, we conclude by induction that
\begin{equation} \label{LeadingOrderSolEOM}
    \boxed{\sfPat_s^{(0)}=0},\qquad s\geq 0.
\end{equation}
The latter is the defining relation of the $S$-algebra charge $\Qcal$, so that we have proven \eqref{Qcal=Q0}.
Equivalently,\footnote{$\Q_s=\Qcal_s,\,s=-1,0,1,$ was already true exactly by the definitions \eqref{NPscalars2} and \eqref{NewChargeAnsatz}, i.e.~$\Q{s}{p}=0$ for $p\geq 1$ and $s=-1,0,1$.}
\be \label{eq:Q_linear_Qcal}
    \boxed{\Q_s = \Qcal_s + \cO(g)},\qquad s\geq -1.
\ee 
The crucial point is that $\Qcal$ still combines $\nps0$ and $\bnps0$, as is clear from \eqref{newQoldQ} and \eqref{Qnps0bnps0}.
We have reached one of the main conclusions of this work:
\smallskip

\emph{The leading order truncation in the asymptotic holomorphic coupling $g$ of the full Yang-Mills EOM projected on $\scri$ and written in terms of the holomorphic and anti-holomorphic charge aspects $\Q$ and $\bQ$ corresponds to the $S$-algebra defining recursive equations, $\cPat_s=0$, $s\in\N$.}
\smallskip

To emphasize $\sfPat_s^{(0)}=0$, we recast \eqref{Qcal=Q0} in the equivalent form
\begin{equation} \label{gExpFinal}
    \boxed{\bDYM^{s-1}\sfPat_s =g\big(\sfSD_{s-1}-\bg\overhat{\sfASD}_{s-1}+\bg\sfASDK_{s-1}\big)},\qquad s\geq 1,
\end{equation}
where
\begin{equation} \label{hatASDdef}
    \overhat{\sfASD}=\sum_{p=0}^{\infty} g^p \sfASD^{(p+1)}.
\end{equation}
The equation \eqref{gExpFinal} is nothing more than \eqref{Qcal=Q0} on-shell of \eqref{LeadingOrderSolEOM}.
Conversely, \eqref{gExpFinal} when $g\to 0$ trivially implies \eqref{LeadingOrderSolEOM}.

Importantly, in the limit $g\to 0 $, \textit{both} $\Q$ and $\bQ$ are non-vanishing. 
They reduce to $\Q^{(0)}=\Qcal$ and $\bQ^{(0)}$, whose dynamics decouple.
The EOM for $\Q^{(0)}$ and $\bQ^{(0)}$ take the form, cf.~\eqref{LeadingOrderSolEOM}, 
\bs \label{bQ0evol}
\begin{align} 
    \bDYM^{s-1}\big(\pa_u \Q^{(0)}_s-\DYM\Q^{(0)}_{s-1}\big) &= 0,\\
    \DYM^{s-1}\left(\pa_u\bQ^{(0)}_s-\bD\bQ^{(0)}_{s-1}\right) &=\bg \overbarT{\sfSD}^{(0)}_{s-1},
\end{align}
\es
with $\bQ^{(0)}= \sum_{q=0}^\infty \bg^{\bq}\bQ^{(0,\bq)}$.
Since the two sets of variables are decoupled, the connection $\cA$ (equal to $-\pui\bQ^{(0)}_{-1}$) can be thought of as a background for the equations for $\Qcal$.

We can now appreciate the distinction made in the introduction between setting $\Q=0$ and taking the limit $g\to 0$.
In both cases, we recover the ASD equations of motion, respectively for $\bQ$ and $\bQ^{(0)}$.\footnote{$\bQ^{(0)}$ is fully expressed in terms of the ASD scalar $\bnps0$ (obvious from \eqref{newQoldQ}).}$^,$\footnote{Except that the gauge covariant derivative $\bDYM$ collapses to $\bD$ in \eqref{bQ0evol}.}
However, taking $g\to 0$ allows us to retain in addition the whole tower of $S$-algebra charge aspects $\Qcal$ as \emph{perturbations} over a background: the above equation for $\bQ^{(0)}$ can be solved independently of $\Qcal$, while the latter evolves according to \eqref{EOMQcal} on the resulting ASD background.
The same discussion applies when taking the limit $\bg \to 0$, where $\Q|_{\bg=0}$ plays the role of a background, with $\bQcal$ as the perturbations.

This structure is similar to the $BF$ approach and viewpoint of \cite{Kmec:2025ftx}, where the authors revealed two towers of charges of opposite helicities: one called $R$, extracted from the $B$ field, whose evolution $\sfPat=0$ is the same as our $\Q$ and due to the Gauss law; another one called $\widetilde{R}$ extracted from the ASD connection $\cA$.
This structure is the same as the one that appears here in terms of $(\Q,\bQ)$. 
However, while the dynamics of $\Q$ and $R$ match, the EOM we get for $\bQ$ are non-linear and differ from the one for $\widetilde{R}$---see equation (1.2) of \cite{Kmec:2025ftx}.

In the next subsection, we investigate the case where $\bQ$ is a non-dynamical background and show that we can solve recursively for $\Q$ at any order in $g$ (and not just for $\Qcal$).

\subsection{Solution in the $g$-expansion \label{sec:gExpansion}}

We expand \eqref{EOMQcompactgbg} in $g$, assuming $\bQ$ as a fixed background.
Denoting $(\Lop\Pat)_s|_{\rho=0}\mapsto(\sfLop\sfPat)_s= \bDYM^{s-1}\sfPat_s+\bg\sfASD_{s-1}$, we get
\be \label{eq:pert_in_g_eom}
    0 &=\quad\,\,\sfLop^{(0)} \sfPat^{(0)} \nn\\
    &+\,g\, \left( \sfLop^{(0)} \sfPat^{(1)}+\sfLop^{(1)} \sfPat^{(0)} - \sfSD^{(0)}-\bg\sfASDK^{(0)} \right) \\
    &+g^2 \left( \sfLop^{(0)} \sfPat^{(2)} + \sfLop^{(1)} \sfPat^{(1)}+\sfLop^{(2)} \sfPat^{(0)} - \sfSD^{(1)}-\bg\sfASDK^{(1)} \right) + \ldots . \nn
\ee 
The key point is that these equations can be solved using only the inverse $\pa_{\bz}^{-1}$ given by \eqref{pabzInverse}, as we proceed to show.

From the evaluation of \eqref{LopTriangular} on $\scri$, we read off
\begin{equation}
    \sfLop^{(0)} = \left( \begin{matrix}
    1 \\
    0 & 1 \\
    0 & 0 & \bD \\
    0 & 0 & \bg\mkern2mu\text{ad}_{\bQ_1} & \bD^2 \\
    0 & 0 & \bg\mkern2mu\text{ad}_{\DYM \bQ_2} & 2 \bg\mkern2mu\text{ad}_{\bQ_1}\bD + \bg\mkern1mu\bD \text{ad}_{\bQ_1} & \bD^3 \\
    \vdots & \vdots & \vdots & \vdots & \vdots & \ddots
\end{matrix} \right).
\end{equation}
The general form of $\sfLop^{(n)}$ for $n\geq 1$ is complicated and follows from the recursive expression \eqref{patternGJK} for $\sfASD$. 
For the purpose of our argument, we do not need an explicit expression.
The inverse of a triangular matrix satisfies a general formula.
Take
\be 
    \sfLop^{(0)} = \mathfrak{d} + \mathfrak{n}, \quad \text{with} \quad \mathfrak{d} = \text{diag}(1,1,\bD,\ldots, \bD^{s-1},\ldots), \quad \mathfrak{n} = \sfLop^{(0)} - \mathfrak{d},
\ee 
then the formal inverse is given by
\be 
    \left( \sfLop^{(0)} \right)^{-1} = \left( \sum_{j=0}^{\infty} (-1)^j (\mathfrak{d}^{-1} \mathfrak{n})^j \right) \mathfrak{d}^{-1}.
\ee 
The sum over $j$ runs until $s$ when we truncate to the $(s+1)\times (s+1)$ sub-matrix, i.e.~when we want to solve for $\sfPat_s$.
Observe that we are using only expressions that involve $\mathfrak{d}^{-1}$. 
This allows us to solve \eqref{eq:pert_in_g_eom} iteratively, fixing $\bQ$ as a non-dynamical background.

At leading order in $g$,
\be 
\sfLop^{(0)} \sfPat^{(0)} = 0 \qquad \Rightarrow \qquad \boxed{\sfPat^{(0)} = 0},
\ee 
and we recover the result \eqref{LeadingOrderSolEOM} (and thus \eqref{eq:Q_linear_Qcal}).\footnote{As mentioned on several occasions, the kernel of $\bD$ is left implicit.}
At next-to-leading order, we have
\be 
\sfLop^{(0)} \sfPat^{(1)}=\sfSD^{(0)}+\bg\sfASDK^{(0)} \qquad \Rightarrow \qquad \sfPat^{(1)} = \big(\sfLop^{(0)}\big)^{-1} \left(\sfSD^{(0)}+\bg \sfASDK^{(0)} \right),
\ee 
where $\sfSD^{(0)}$ and $\sfASDK^{(0)}$ are built from the $\cO(g^0)$ components of the charges found before. 
As a reference, the explicit expression for $\sfASDK_3$ is given in \eqref{spin3currentK}. 
After solving for $\sfPat^{(1)}$, we solve for $\Q{}{1}$:\footnote{The reader may recall that $\sfSD_{s-1}$ contains the charge $\Q_s$, which means that $\sfPat^{(1)}_s$ on the RHS of \eqref{solQnexttoleading} also contains the charge $\Q_s$, although only at leading order, namely $\Q{s}{0}$. Since we are solving for $\Q{s}{1}$, we can indeed integrate over $u$ using $\pui$.}
\be \label{solQnexttoleading}
    \boxed{\Q{s}{1} = \pui\left(\DYM \Q{s-1}{1} + \sfPat^{(1)}_s\right)}.
\ee 
Since $\sfPat_{0} = \sfPat_{1}=0$ hold exactly, $\Q{0}{p}= \Q{1}{p}=0$ for $p\geq1$. 
Therefore, $\Q{2}{1}$ is the first $\cO(g)$ correction to the $S$-algebra charge, cf.~\eqref{eq:Q_linear_Qcal}.
It is clear that one can recursively solve to arbitrary $\cO(g^p)$ order.

\subsection{Perturbative construction \label{sec:PerturbativeConstruction}}

\begin{figure}[h!]
\centering
\begin{tikzpicture}[
    x=3cm, y=1.45cm,
    stage/.style={draw, rounded corners=3.25mm, minimum height=6.5mm,
                  minimum width=6.5mm, inner xsep=3.5pt, inner ysep=0pt,
                  font=\small, line width=.55pt},
    start/.style={fill=black,text=white},
    normal/.style={fill=white},
    next/.style={->, >=latex, line width=.75pt, shorten <=2pt, shorten >=2pt}
  ]
  \node[anchor=east,inner sep=1pt] (sd) at (-.44,0)
    {$\bg=0$};

  \foreach \xsep in {0.5,1.5,2.65}{
    \draw[gray!75, thin, dashed]
      (\xsep,-0.44) -- (\xsep, 0.68)
      (\xsep,-0.56) -- (\xsep,-1.68);
  }

  \foreach \col/\xpos/\up/\down/\tone in
    {0/0/0/1/start, 1/1/2/3/normal, 2/2/4/5/normal, q/3.3/2q/2q{+}1/normal}{
    \node[stage,\tone] (U\col) at (\xpos,0)  {$\up$};
    \node[stage]       (L\col) at (\xpos,-1) {$\down$};
    \node[above=1pt,font=\footnotesize] at (U\col.north)
      {$\Q^{(0,\bar{\col})},\ldots,\Q^{(p,\bar{\col})}$};
    \node[below=1pt,font=\footnotesize] at (L\col.south)
      {$\bQ^{(0,\bar{\col})},\ldots,\bQ^{(p, \bar{\col})}$};
    \draw[next] (U\col) -- (L\col);
  }

  \draw[next] (sd) -- (U0);
  \draw[next] (L0) -- (U1);
  \draw[next] (L1) -- (U2);
  \draw[next] (L2) -- node[midway,sloped,fill=white,inner xsep=4pt]
    {$\cdots$} (Uq);

\end{tikzpicture}
    \caption{Diagrammatic representation of the recursive procedure to obtain $\Q^{(p,\bq)}$ and $\bQ^{(p,\bq)}$.}
    \label{fig:diagram_bootstrap}
\end{figure}
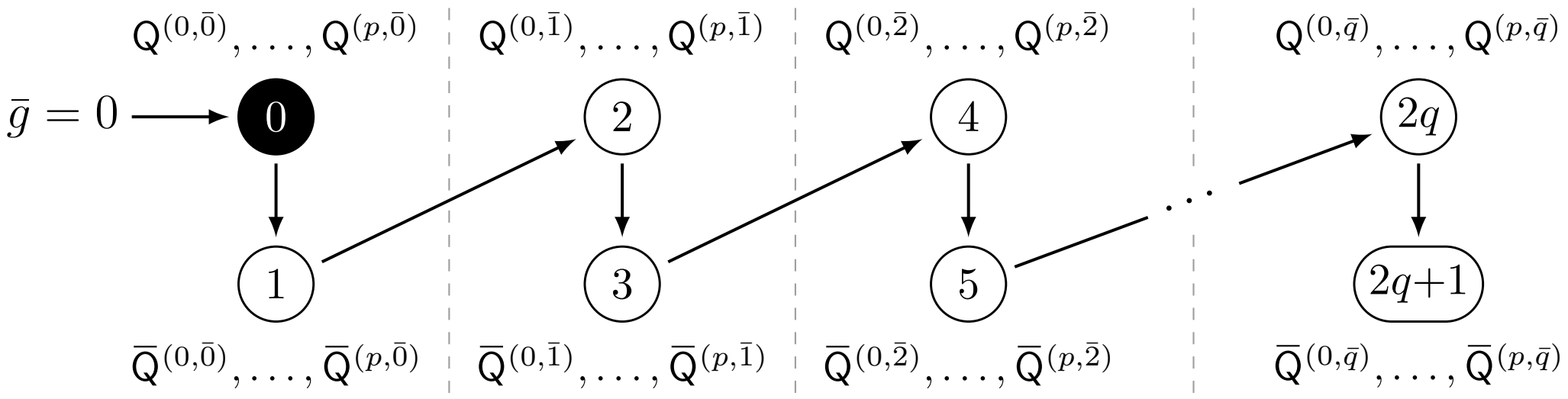

In general, $\Q{s}{p,\bq}$ and $\bQ_s^{(p,\bq)}$ appearing in \eqref{eq:Q_exp_g_bg} are solutions of
\bs
\be \label{eq:Q_p_q}
    \Q{s}{p,\bq} =
    \pui\!\left( \pa_z \Q{s-1}{p,\bq} +\big[\cA,\Q{s-1}{p,\bq-\bar 1}\big]_\g+\sfPat_s^{(p,\bq)} \right), \\
    \bQ_s^{(p,\bq)} = \pui\!\left(\bD\bQ_{s-1}^{(p,\bq)}
    +\big[\bA,\bQ_{s-1}^{(p-1,\bq)}\big]_\g + \bsfPat_s^{(p,\bq)} \right), \label{eq:bQ_p_q}
\ee
\es
and we already showed that $\sfPat^{(0,\bq)}=0$ and $\bsfPat^{(p,\bar 0)}=0$, for all $p,\bq\geq 0$.
Using \eqref{gExpFinal}, we see that, schematically,\footnote{In the second line, the contribution from $\sfASD^{(p,\bq-\bar 1)}$ potentially involving $\Q{}{p,\#}$, namely $[\Q{}{p,\#},[\bQ^{(0,\#)},\sfPat^{(0,\#)}]_\g]_\g$, vanishes on-shell of the leading order solution $\sfPat^{(0,\#)}=0$.} (understand $\subset$ as ``is at most determined in terms of'')
\begin{align}
    \sfPat_s^{(p,\bq)} 
    &\subset \sfSD_{s-1}^{(p-1,\bq)}-\sfASD_{s-1}^{(p,\bq-\bar 1)}+\sfASDK_{s-1}^{(p-1,\bq-\bar 1)} \nn\\
    &\subset \big([\Q,\Q]_\g\big)^{(p-1,\bq)}-\big([\bQ,\sfPat]_\g\big)^{(p,\bq-\bar 1)}+\big([\Q,[\Q,\bQ]_\g]_\g\big)^{(p-1,\bq-\bar 1)} \nn\\
    &\subset\left\{\begin{array}{llll}
        \Q{}{n,\bar k}, & & 0\leq n\leq p-1, & 0\leq \bar k\leq \bq, \\
        \bQ^{(n,\bar k)}, & & 0\leq n\leq p-1, & 0\leq \bar k\leq \bq-\bar 1, \\
        \sfPat^{(n,\bar k)}, & & 1\leq n\leq p, & 0\leq \bar k\leq \bq-\bar 1.
    \end{array}\right.
\end{align}
To solve order by order and obtain a solution built with the asymptotic $S$-algebra higher-spin charges $(\Qcal , \bQcal)$ as building blocks, we proceed as follows. 
For $p,\bq$ given,\footnote{If they are above the bound \eqref{bound} for the degree $s$ which we consider, the corresponding $\Q{s}{p,\bq}$ is 0.}
\begin{description}
    \item[Step 0:] for each spin, solve for $\Q^{(0,\bar 0)}$, then $\Q^{(1,\bar 0)}$, then $\Q^{(2,\bar 0)}$, until $\Q^{(p,\bar 0)}$, as explained in the previous subsection. 
    In this particular case, no knowledge of $\bQ$ is required.

    \item[Step 1:] use \eqref{eq:bQ_p_q} to solve for $\bQ^{(0,\bar 0)},\ldots,\bQ^{(p,\bar 0)}$. 
    In this particular case, $\bsfPat^{(n,\bar 0)}=0$ for $n\geq 0$.

    \item[] $\cdots$

    \item[Step $2k$:] solve for $\Q^{(0,\bar k)},...,\Q^{(p,\bar k)}$.

    \item[Step $2k+1$:] solve for $\bQ^{(0,\bar k)},...,\bQ^{(p,\bar k)}$.
\end{description}
Once $k=q$, we arrive at the desired solution. We refer the reader to \autoref{fig:diagram_bootstrap} for a schematic representation of the steps.

As an example, we construct the coefficients up to $p=1,\bq=2$ in \autoref{app:solution_perturbative_2}.
We have thus obtained a perturbative method to solve full YM to an arbitrary order in $g,\bg$. 
The starting point is the EOM \eqref{bbQevol}, combined with the relations \eqref{radialbbQ} (equivalently \eqref{bbQrecursion}) to reconstruct the complete curvature in terms of asymptotic data $(\Q,\bQ)$,\footnote{Plus in general corner data, e.g.~$(\Q,\bQ)|_{u=0}$.} themselves built recursively from the $S$-algebra charge aspects $(\Qcal,\bQcal)$.
It would be interesting to understand how this method is connected with standard perturbation theory (cf.~the short \hyperref[remarkgYM]{remark} on page \pageref{remarkgYM}), as well as the relation with perturbiner methods \cite{Rosly:1996vr, Mizera:2018jbh, Miller:2025wpq}.

\section{Outlook}

In this paper, we have introduced a new set of asymptotic higher-spin charge aspects for full YM, whose dynamics takes a particularly simple form when organized in terms of the two asymptotic coupling constants $g,\bg$. 
The introduction of these variables allows us to identify the $S$-algebra recursion pattern as the starting point of a perturbative expansion of the full theory, while retaining contributions from both the self-dual and anti-self-dual part of the YM curvature. 
Remarkably, the polynomial structure in $\bg$ of the $S$-algebra charge aspects extends to the full theory, with a bound on the degree in $\bg$ that holds to all orders in $g$.

Several questions naturally arise from this construction.
The first concerns the phase space analysis associated with our new charge aspects and, in particular, the relation between the higher-spin symmetry parameters and the parameters of overleading gauge transformations \cite{Nagy:2024jua, Nagy:2025hip}. 
Another important question is whether the $S$-algebra admits a consistent deformation at next-to-leading order in $g$, i.e.~how the corrections to the higher-spin evolution equations are potentially reflected at the level of the charge algebra.
Moreover, the connection to the evolution equation for the opposite helicity tower of charges (denoted $\widetilde{R}$ in \cite{Kmec:2025ftx}) remains to be sharpened.

It would also be interesting to understand the relation between our double perturbative expansion and the formulation of YM in light-cone gauge \cite{ChalmersSiegel1996, Mansfield2006, MonteiroOConnell2011, Monteiro2024}, where two independent coupling constants have been recently introduced \cite{SkvortsovVanDongen2026, Serrani2026}. 
Finally, given the close analogy between the higher-spin recursion relations in YM and gravity, a natural extension of this work is to investigate to what extent the structures uncovered here carry over to the full Einstein equations.

\section*{Acknowledgments}
\addcontentsline{toc}{section}{Acknowledgments}

NC thanks David Skinner, Romain Ruzziconi and Silvia Nagy for discussions over the past year. 
Research at Perimeter Institute is supported by the Government of Canada through the Department of Innovation, Science and Economic Development and by the Province of Ontario through the Ministry of Colleges and Universities. 
This work was supported by the Simons Collaboration on Celestial Holography.

\paragraph{AI Acknowledgments:}
This project predates recent AI advancements, in particular the stronger publicly available models released in November. 
GPT Astra 6.3 was used in the very last stage of the project to proof-read the manuscript and check the results. 
In particular, it helped us to strengthen the bound in the $\bg$-expansion in \autoref{app:gbgExp}. 
Symbolic manipulations, especially those involving closed patterns such as \eqref{patternGJK}, were checked using Mathematica. 
All computations were done by hand.

\newpage
\appendix

\section{Comparison with the historical charge aspects \label{app:historicalComparison}}

This appendix is mainly meant to the reader who has worked already with the historical construction of the higher-spin variables $\tQ_s$ à la FPR \cite{Freidel:2021dfs, Freidel:2021ytz, Freidel:2023gue}, and wishes to have the explicit link between the latter and the formalism developed in the main text.
We refrain from calling them `charge aspects' as they were previously referred to in \cite{Cresto:2025fbc} since the goal here is to point out in which sense these are not the appropriate objects to consider to connect with the $S$-algebra of \cite{Cresto:2025bfo}.
We recall the construction of the $\tQ_s$, their time evolution and explain why they are problematic, respectively in \autoref{sec:radialSol}, \ref{sec:EvolutionTildeQ} and \ref{subsec:problem}.
The \autoref{app:QtQ} gives a perturbative matching between $\tQ$ and the higher-spin charge aspects $\Q$ of \eqref{NewChargeAnsatz}, sufficient to prove non-trivial consistency checks between both descriptions.

\subsection{Summary of the FPR approach}

We summarize the main results of the third chapter of the thesis \cite{Cresto:2025fbc}, in order to understand why the naive field redefinition between NP scalars and $\tQ$ is not satisfactory. 
All the demonstrations of the expressions presented in this section can be found in chapter 3 and appendix A of the aforementioned thesis.

\subsubsection{Radial solution \label{sec:radialSol}}

We first deal with the radial evolution equations \eqref{YMr} and \eqref{YMbm}.
Once we plug the radial expansion \eqref{radialexp} into the latter, we get an expression for the NP scalars $\nps1$ and $\nps2$ in terms of $\nps0$, with the exception of two coefficients. 
We rename the part of $\nps2$ and $\nps1$ not determined by $\nps0$ and the dominant part of $\nps0$ respectively as 
\begin{align} 
 \tQ_{-1}&\equiv \np{2}{0}= F_{\bz u}^{(0)} = -\pa_u \bA,\cr
 \tQ_{0}&\equiv\np{1}{0}= \frac{1}{2}\big(F^{(0)}_{\bz z}-A_u^{(1)}\big), \label{leadingQs}\\
 \tQ_{1} &\equiv \np{0}{0}. \nn
\end{align}
We then introduce the set of higher-spin variables $\tQ_s$.
The relation with the asymptotic higher-spin charge aspects $\Q_s$ will be introduced in \autoref{app:QtQ}.

$\tQ_{s+1}$ relates to the $r^{-(3+s)}$ component of $\nps0$ according to\footnote{$\tQ$ captures only the ``local part'' of $\nps0$, cf.~the original discussion in section 3.2 of \cite{Freidel:2021ytz} for gravity, as well as section 5.2 of \cite{Geiller:2024bgf}, and the end of chapter 3 of \cite{Cresto:2025fbc} or section 3.2 of \cite{Kmec:2025ftx} for YM.}
\begin{equation}
\boxed{\np{0}{s}=\frac{(-1)^s}{s!}\bDYM^s\tQ_{s+1}}, \qquad s\geq 0. \label{ansatzcharge}
\end{equation}
Since $\np{0}{s}\in\Ccarg{s+2,1}$, this field redefinition is natural from the point of view of the Carrollian weight.\footnote{See the celestial diamond discussion of \cite{Freidel:2021ytz}:
The fact that we use $\bDYM^s: \Ccarg{2,s+1}\to \Ccarg{s+2,1}$ instead of $\bD^s$ allows us to regroup all the appearances of $\cA,\,\bA$ in \eqref{tQevol} in terms of gauge covariant derivatives and curvature terms (themselves equal to $\tQ_0-\tbQ_0$ since in flat Bondi coordinates, $[\bDYM,\DYM]O_s=\big[F_{\bz z}^{(0)}, O_s\big]_\g$, where $F^{(0)}_{\bz z}=\tQ_{0}-\tbQ_{0}$).}
The operator $\bDYM^s$ trades the tower of higher Carrollian weight objects $\np{0}{s}$ for a tower of higher-spin objects $\tQ_s\in\Ccarg{2,s}$. The radial gauge has a simple dictionary between the Newman-Penrose scalars and the gauge potential:
\bs \label{AsToPhis}
\begin{align}
-(s+1)A_u^{(s+1)} &=\np{1}{s}+\bnp{1}{s},\qquad s\geqslant 0, \nn\\
-(s+1)A_{z}^{(s+1)} &=\np{0}{s},\qquad ~~\qquad s\geqslant 0. 
\end{align}
\es
We can show that the solution of \eqref{YMr} and \eqref{YMbm} therefore takes the form
\bs
\label{phis0}
\begin{empheq}[box=\fbox]{align}
\nps0 &=\frac{\tQ_1}{r^3} +\sum_{s=1}^\infty\frac{\nps0^{(s)}}{r^{s+3}}, \\
\nps1 &=\frac{\tQ_{0}}{r^2}
-\frac{\bDYM\tQ_{1}}{r^3}-\sum_{s=1}^\infty\frac{1}{s+1}\frac{1}{r^{s+3}}\left(\bDYM\np{0}{s}-\sum_{p=0}^{s-1}\frac{1}{p+1}\big[\bnp{0}{p},\np{0}{s-1-p}\big]_\g\right), \label{phi10final}\\
\nps2 &=\frac{\tQ_{-1}}{r}-\frac{\bDYM\tQ_{0}}{r^2}-\sum_{s=1}^\infty\frac{1}{s+1}\frac{1}{r^{s+2}}\left(\bDYM\np{1}{s}-\sum_{p=0}^{s-1}\frac{1}{p+1}\big[\bnp{0}{p},\np{1}{s-1-p}\big]_\g\right). 
\end{empheq}
\es

\subsubsection{Time evolution of $\tQ_s$ \label{sec:EvolutionTildeQ}}

The order $1/r$ of the evolution equation \eqref{YMu} for $\nps1$ determines $\pa_u\tQ_0$ while the order $1/r^2$ of \eqref{YMm} determines the evolution of $\tQ_1$.
We also infer the time evolution of $\np{0}{s+1}$, $s\geq 0$:
\vspace{-5mm}

\begin{adjustwidth}{-0.3cm}{-0.1cm}
\begin{empheq}[box=\fbox]{align}
    &\qquad (s+1)\pa_u\np{0}{s+1}+\bDYM\DYM\np{0}{s} \nn\\
    &\quad -(s+3)\big[\tQ_{0},\np{0}{s}\big]_\g+\sum_{p=0}^{s-1}\frac{(s+1)(s+2)}{(p+1)(p+2)(s-p)}\big[\bDYM\np{0}{p},\np{0}{s-p-1}\big]_\g \label{phi0n}\\
    &=s\big[\tbQ_{0},\np{0}{s}\big]_\g+\sum_{p=0}^{s-1}\frac{1}{p+1}\DYM\big[\bnp{0}{p},\np{0}{s-1-p}\big]_\g-\sum_{p=0}^{s-1}\frac{s+1}{(p+1)(p+2)}\big[\DYM\bnp{0}{p},\np{0}{s-1-p}\big]_\g \nn\\
    &\quad+\sum_{p=0}^{s-1}\sum_{k=0}^{p-1}\frac{(s+1)\big[(s+2)(p-k)-(k+1)(s-p)\big]}{(p+1)(p+2)(p-k)(k+1)(s-p)}\big[[\bnp{0}{k},\np{0}{p-1-k}]_\g,\np{0}{s-1-p}\big]_\g.\nn 
\end{empheq}
\end{adjustwidth}
\textit{This is the full non-linear evolution equation for the NP scalar $\nps0$ (thus including the Bianchi identities by construction) in non-abelian gauge theory, under the assumption that the solution is analytic in $1/r$.}
Its derivation (not in the NP formalism) was first given in \cite{Nagy:2024jua}.
See otherwise Appendix A of \cite{Cresto:2025fbc}.

The equation of motion \eqref{phi0n} has the schematic structure
\begin{equation} \label{structureEOM}
    \textrm{[`free' evolution] } +\textrm{ [SD interactions] }=\textrm{ [ASD interactions]},
\end{equation}
where the `free' part (in the sense that the functional form would be the same as in electrodynamics upon changing the gauge covariant derivatives into flat $\pa_z,\bD$ derivatives) corresponds to the first line of \eqref{phi0n}, while the `SD interactions' stand for the $[\nps{},\nps{}]$ commutators (second line of \eqref{phi0n}) and the `ASD interactions' gather the terms involving $[\nps{},\bnps{}]$ commutators.
This separation is reminiscent of the partition in $\tPat$, $\tSD$ and $\tASD$ in \eqref{tQevol}.
In particular, the functional form of $\tPat$ (or $\Pat$ or $\sfPat$ in the main text) is in one-to-one correspondence with the $S$-algebra, and the main goal of this paper is precisely to design a perturbation theory around this $S$-algebra sector.
The whole point is that the latter is interacting but plays the usual role of free theory!

Using \eqref{ansatzcharge} in \eqref{phi0n}, we get the time evolution of $\tQ_s$, $s\geq 2$.
In order to emphasize the structure of the result, we define the quantity 
\begin{equation} \label{fundamentalPattern}
    \tPat_s:=\pa_u\tQ_s-\DYM\tQ_{s-1}
\end{equation}
and often refer to it as the \textit{pattern}.
This is the sector of the EOM which is in one-to-one correspondence with the non-linear realization of the $S$-algebra as Noether charges \cite{Cresto:2025bfo}.
Besides the initial condition $\tQ_{-1}=-\pa_u\bA$, we find that
\begin{equation} \label{Q01evol}
    \boxed{\tPat_0=0}\qquad\textrm{and}\qquad \boxed{\tPat_1=0}.
\end{equation}
The pattern breaks at spin 2, for which
\begin{equation} \label{Q2evol}
    \boxed{\bDYM\tPat_2=\tSD_1} \qquad\textrm{with}\qquad \tSD_1=\big[\tQ_{-1},\tQ_2\big]_\g -3\big[\tQ_{0},\tQ_{1}\big]_\g. 
\end{equation}
It is further modified at spin 3 by ASD sources according to
\bs \label{tQ3evol}
\begin{equation}
    \bDYM^2\tPat_3=\tSD_2+\tASD_2.
\end{equation}
$\tSD_2\big(\tQ,\tQ\big)$ depends on the SD components of the field strength, while $\tASD_2\big(\tQ,\tbQ\big)$ depends on the ASD components $\tbQ$:
\begin{align} 
     \tSD_2 &=\big[\tQ_{-1},\bDYM\tQ_3\big]_\g +\bDYM\big[\tQ_{-1},\tQ_3\big]_\g -5\big[\tQ_{0},\bDYM\tQ_{2}\big]_\g-3\big[\bDYM \tQ_1,\tQ_1\big]_\g-\big[\bDYM\tQ_0, \tQ_2\big]_\g, \label{tSD2} \\
     \tASD_2 &=[\bDYM\tbQ_0,\tQ_2 \big]_\g+\big[\tbQ_1,\DYM\tQ_1\big]_\g. \label{tASD2}
\end{align}
\es

For general $s$ the currents $\tSD_s$ contain only \textit{self-dual interaction} terms,  involving commutators $\big[\tQ,\tQ\big]_\g$.
Note that $\tSD_s$ is non-zero for $s\geq 1$.
On the other hand, the currents $\tASD_s$ gather all the \textit{anti-self-dual interaction} contributions, i.e.~those involving a commutator $\big[\tQ,\tbQ\big]_\g$.
$\tASD_s$ is non-trivial for $s\geq 2$.
The general case then goes as follows: for $s\geq 2$,
\begin{equation} \label{tQevol}
    \boxed{\bDYM^{s-1}\tPat_s=\tSD_{s-1}+\tASD_{s-1}},
\end{equation}
where\footnote{Sums are set to 0 if their range is empty.}
\begin{empheq}[box=\fbox]{align} \label{tSD}
    \tSD_s &=\sum_{p=0}^{s-1}\bDYM^p\big[ \tQ_{-1},\bDYM^{s-p-1}\tQ_{s+1}\big]_\g -(2s+1)\big[\tQ_0,\bDYM^{s-1}\tQ_{s}\big]_\g \\
    &-\sum_{p=0}^{s-2}\binom{s}{p+2}\big[\bDYM^{p+1} \tQ_{0},\bDYM^{s-p-2}\tQ_{s}\big]_\g -\sum_{p=0}^{s-2}\binom{s+1}{p+2}\big[\bDYM^{p+1} \tQ_{p+1},\bDYM^{s-p-2}\tQ_{s-p-1}\big]_\g \nn
\end{empheq}
and
\begin{adjustwidth}{-2mm}{0mm}
\begin{empheq}[box=\fbox]{align} \label{tASD}
    \tASD_s &=\sum_{p=0}^{s-2}\binom{s}{p+2}\big[\bDYM^{p+1}\tbQ_{0},\bDYM^{s-p-2} \tQ_{s}\big]_\g 
    -\sum_{p=0}^{s-3}\binom{s-1}{p}\big[\DYM^{s-p-2} \tbQ_{s-p-2},\bDYM^{p+1}\tQ_{p+2} \big]_\g \nn\\
    &+\sum_{p=0}^{s-2}\binom{s-1}{p}\big[\DYM^{s-p-2}\tbQ_{s-p-1} ,\DYM\bDYM^p\tQ_{p+1}\big]_\g \\
    &+\sum_{p=0}^{s-2}\sum_{k=0}^{p-1}\left\{\binom{s+1}{p+2}\binom{p}{k+1}-\binom{s}{p+2}\binom{p}{k}\right\}~\cdot \nn\\
    &\hspace{6.5cm}\cdot \big[\bDYM^{s-p-2}\tQ_{s-p-1},[\DYM^k\tbQ_{k+1},\bDYM^{p-1-k}\tQ_{p-k}]_\g\big]_\g. \nn
\end{empheq}
\end{adjustwidth}
We see that the radiation, namely $\tQ_{-1}$, serves as free data in the tower of recursion relations \eqref{tQevol}.
Notice that the first sum in the current $\tSD_s$, namely the terms involving $\tQ_{-1}$ are due to the commutation of $\pa_u$ and $\bDYM$ when recasting the EOM of $\np{0}{s}$, cf.~\eqref{phi0n}, into the EOM \eqref{tQevol} for $\tQ_s$.
In other words, this sum drops if in \eqref{tQevol} we consider the evolution $\pa_u\big(\bDYM^{s-1}\tQ_s\big)$ instead of $\bDYM^{s-1}(\pa_u\tQ_s)$.

\paragraph{Remark:}
The appearance of the commutators breaks the pattern initiated in \eqref{Q01evol}. 
This is not surprising in the sense that any commutator is at least made of two charges, and hence has a minimal Carrollian weight of 4, so that such a term could not appear at a lower order. 
Note that if we were in abelian theory, the commutators would not exist and $\DYM,\bDYM$ would reduce to $\pa_z,\bD$ so that we would recover the pattern $\pa_u \tQ_{s}=\pa_z\tQ_{s-1}$, $\forall\,s\in\N$, which was satisfied for $s=0,1$.\footnote{Modulo the kernel of $\bD^{-1}$, cf.~the discussion in \autoref{sec:holomorphicframe}.}

\paragraph{Remark [self-duality]:}
In the SD case, where $\bnps0=\bnps1=\bnps2=0$,\footnote{For solutions satisfying an analytic expansion around $\scri$, the conditions $\bnps1=\bnps2=0$ are redundant except for their leading value $\bnp{1}{0}=\bnp{2}{0}=0$, see \eqref{phis0}. 
To get \eqref{npsSD}, only $\bnps0=0$ is required.} the expressions \eqref{phis0} reduce to (using \eqref{ansatzcharge})
\begin{align} \label{npsSD}
    \nps{n}\SDeq\frac{1}{r^{3-n}}\sum_{s=0}^\infty \frac{(-1)^s}{s!}\frac{\bDYM^s\tQ_{s+1-n}}{r^s},\qquad n=0,1,2.
\end{align}
Moreover, $\tASD_s\SDeq 0$ by definition\footnote{Concerning the converse statement, namely ``if $\tASD=0$, is $F^-=0$?'', notice that $\eqref{tASD}=0$ does not impose any restriction on $\tbQ_{-1}$ and only requires $\bDYM\tbQ_0=0$, which technically leaves a holomorphic freedom in $\tbQ_0$, cf.~\eqref{solInhomogeneousPathOrderedExp}.
We know from \eqref{NPscalars} that $\tbQ_{-1}$ is the leading term in the asymptotic expansion of the ASD component $\bnps2$ and similarly for $\tbQ_0$ with $\bnps1$. 
Hence, the SD condition $F^-=0$ is slightly stronger than what we need to set $\tASD$ to 0. \label{foot:subtlety}}
such that
\begin{equation} \label{tQevolSD}
    \boxed{\bDYM^{s-1}\tPat_s \SDeq \tSD_{s-1}}.
\end{equation}

\subsubsection{Why is there room for improvement? \label{subsec:problem}}

It is complementary for the reader to go through \autoref{sec:HoloCoulping} before reading the following.

We proceed as in \autoref{sec:HoloCoulping} and rescale $\cA$ and $\bA$ according to
\begin{equation}
    \cA\mapsto\bg\cA\qquad\textrm{and}\qquad\bA\mapsto g\bA.
\end{equation}
Using the same reasoning as the one that led to \eqref{eq:Q_exp_g_bg}, we infer that one can always factor out one factor $g$ from $\tQ_s$ and one factor $\bg$ from $\tbQ_s$, $s\geq -1$.\footnote{Recall that this is a mere consequence of their initial condition being $\tQ_{-1}=-\pa_u\bA$ and $\tbQ_{-1}=-\pa_u\cA$, respectively.}
Hence, under rescaling and after an overall multiplication by $1/g$, \eqref{tQevol} maps to
\begin{equation} \label{tQevolRescaled}
    \bDYM^{s-1}\tPat_s=g\tSD_{s-1}+\bg\tASD_{s-1}.
\end{equation}
Manifestly, the RHS vanishes in the joint limit $g\to 0$ and $\bg\to 0$.
But by doing so, the LHS reduces to $\bD^{s-1}\big(\pa_u\tQ_s-\pa_z\tQ_{s-1}\big)$.
In other words, $\tQ$ reduces to the Maxwell charge in this double limit.
Another possibility is to impose the self-duality condition $\tbQ=0$ together with the limit $g\to 0$.
$\cA=\cA(z,\bz)$, i.e.~$\cA$ is $u$-independent, is still allowed in this case.\footnote{According to \autoref{foot:subtlety}, setting $\tASD=0$ and taking $g\to 0$ allow for a more general $\cA(u,z,\bz)$ if the kernel of $\bDYM|_{g=0}=\bD$ is not empty.}

\paragraph{Remark:}
This very last comment is not dissimilar to the twistor work \cite{Kmec:2025ftx} where the authors find the set of relations $\cPat_s=0$ by studying (first in twistor space) the equation\footnote{$\rd_A$ is the gauge exterior derivative in the bulk.} $\rd_A B^-=0$ where $B^-$ encodes an ASD \emph{perturbation} on a SD \emph{background}---i.e.~for which the curvature of $A$ satisfies $F^-=0$.
Despite the fact that they work in a different gauge, we can still draw a parallel:
In our case, we study equation \eqref{YMEOM}, namely $\rd_A F^+=0$.
To recover a setting similar to theirs, one imposes $F^-=0$---this gives in particular a time independent background connection $\cA$---and truncates the EOM projected on $\scri$ linearly in $g$, hence keeping only one appearance of the gauge potential $\bA$---playing the role of the initial perturbation.
In doing so, we recover the complex conjugate of their equation (1.2) for the charges $R_s$, which thus encodes the same information as our pattern $\cPat_s=0$.\\

In any case, two operations are needed to set the RHS of \eqref{tQevolRescaled} to 0.
\emph{The main characteristic of the asymptotic charge aspects $(\Q,\bQ)$ introduced in the present manuscript is that we only need to take the limit $g\to 0$ to extract the $S$-algebra pattern and build a perturbation theory around the latter, independently of the value of $\bg$ and without any SD restriction.}
See also the complementary comment around \eqref{pauphi0roughly}.

This summarizes the conceptual difference between the SD-ASD basis $(\tQ,\tbQ)$ and the holomorphic-antiholomorphic basis $(\Q,\bQ)$.

\subsection{Relation between $\tQ$ and $\Q$ \label{app:QtQ}}

We now connect the two notions of higher-spin objects used so far, namely $\tQ$ introduced in the previous subsection and $\Q$ used in \autoref{Sec:HigherSpin}.
This also amounts to the field redefinition between the NP scalars and $(\Q,\bQ)$.
The equation \eqref{bbQsn} clearly shows how $\nps0$ is a function of $\Q$ and $\bQ$.
Stated the other way around, $\Q$---i.e.~the \emph{field space holomorphic} charge---depends on both the NP scalars and their conjugate; unlike $\tQ$ which was constructed from the self-dual components of the curvature only, cf.~\eqref{ansatzcharge}.\footnote{If we were to express $\tQ$ out of $\nps1$ or $\nps2$, then we would see that their conjugate $\bnps1$ and $\bnps2$ are needed, cf.~\eqref{phis0}. But the point is that $\tQ$ \emph{can be} expressed solely in terms of the SD components $\np{2}{0}, \np{1}{0}$ and $\np{0}{s},\,s\geq 0$. For $\Q$, this is impossible: both $\nps0$ and $\bnps0$ are necessary, cf.~\eqref{Qnps0bnps0}.}
We interpret this `rotation' in field space as a change of complex structure in the Coulombic phase space.
It would be interesting to understand its properties more formally, especially its impact on the symplectic structure, but this goes beyond the scope of the present work.

The results of this subsection will be generalized in an upcoming work dealing with the relation between over-leading gauge transformations and higher-spin symmetry generators.
For the purpose of this appendix, it is enough to proceed perturbatively, as we now explain.

We introduce the notation
\bs \label{Opqbar}
\begin{equation}
    \tcO(p,\bq)\equiv\cO\big(\tQ^p,\tbQ{}^{\bq}\big)
\end{equation}
to denote terms containing at least $p$ instances of $\tQ$ and $\bq$ instances of $\tbQ$.\footnote{Not to be confused with the notation $\Q{}{p,\bq}$ of \eqref{eq:Q_exp_g_bg}.}
For convenience, we also define
\begin{equation}
    \tcO(n):=\sum_{k=1}^{n-1}\tcO(k,\overline{n-k}).
\end{equation}
\es 
$\cO(p,\bq)$ is defined the same way as $\tcO(p,\bq)$ but using $(\Q,\bQ)$ instead.\footnote{A term of order $\cO(p,\bq)$ is clearly of \emph{total} order $\cO(g^p\bg^{\bq})$, namely when including the factor of $g$ ($\bg$) which is factored out for $\Q$ ($\bQ$) in \eqref{eq:Q_exp_g_bg}.}
While the expansion in $g,\bg$ is adapted for a perturbation theory, the expansion in the number of $\Q,\bQ$ is more natural for the change of variables $(\tQ,\tbQ) \to(\Q,\bQ)$.

Let us then proceed by assuming an analytic expansion in $\rho$ as in \eqref{radialexp}, that is,
\begin{equation}
    \bbQ_s=\sum_{n=0}^\infty\rho^n\bbQn{s}{n},\quad \qquad A_z=\sum_{n=0}^\infty\rho^n A_z^{(n)}.
\end{equation}
We obtain from \eqref{radialbbQ} that (using the property of the radial gauge \eqref{AsToPhis})
\begin{equation} \label{bbQrecursion}
    \boxed{\bbQn{s}{n}=-\frac{1}{n}\left(\bDYM\bbQn{s+1}{n-1}-\sum_{k=1}^{n-1}\frac{1}{k} \big[\bbbQn{1}{k-1} ,\bbQn{s+1}{n-k-1}\big]_\g\right)}\quad \in\CcargM{2+n,s}.
\end{equation}
Recall that the higher-spin charge aspect of helicity $s$ is defined by \eqref{NewChargeAnsatz}, namely
\begin{equation} \label{NewChargeAnsatz2}
    \Q_s\equiv\bbQn{s}{0}.
\end{equation}
From \eqref{bbQrecursion}, one recursively obtains $\bbQn{s}{n}$ as a function of $(\Q,\bQ)$.
The first three solutions are
\bs \label{bbQsn}
\begin{align}
    \bbQn{s}{1} &=-\bDYM \Q_{s+1}, \\
    \bbQn{s}{2} &=\frac12\Big(\bDYM^2 \Q_{s+2}+\big[\bQ_1,\Q_{s+1}\big]_\g\Big), \label{bbQs2} \\
    \bbQn{s}{3} &=-\frac{1}{3!}\Big(\bDYM^3 \Q_{s+3}+\big[\bDYM\bQ_1,\Q_{s+2}\big]_\g +3\big[\bQ_1,\bDYM \Q_{s+2}\big]_\g +\big[\DYM\bQ_2,\Q_{s+1}\big]_\g\Big). \label{bbQs3}
\end{align}
\es

In order to make contact with $\tQ$, we need to solve for $\bbQn{1}{s}$---which is just another name for $\np{0}{s}$ and is thus related to $\tQ_{s+1}$ via \eqref{ansatzcharge}---as a function of the charges $(\Q,\bQ)$.
We proceed perturbatively in the number of $\Q$ and $\bQ$ using the notation \eqref{Opqbar}.
Solving for $\bbQn{1}{s}$ neglecting $\cO(3)$ terms leads to the following expression:
\begin{equation} \label{newQoldQ}
    \boxed{\bDYM^s\tQ_{s+1}=\bDYM^s \Q_{s+1}+\sum_{p=0}^{s-2}\sum_{k=1}^{s-p-1}\binom{s-p-1}{k}\bDYM^p\big[\DYM^{k-1}\bQ_k ,\bDYM^{s-k-p-1}\Q_{s-k+1}\big]_\g+ \cO(3)},
\end{equation}
for $s\geq 0$. 
See \autoref{app:QtQquadratic} for the proof.

By definition, we take $\Q_s:=\tQ_s$ for $s=-1,0,1$.
Notice that \eqref{newQoldQ} implies $\Q_2=\tQ_2$ as well.
The first correction coming from the double sum appears for spin 3:
\begin{equation} \label{Q3vstQ3}
    \bDYM^2\tQ_3=\bDYM^2 \Q_3+\big[\bQ_1,\Q_2\big]_\g.
\end{equation}
At spin 4 we get
\begin{equation} \label{Q4vstQ4}
    \bDYM^3\tQ_4=\bDYM^3 \Q_4+\big[\bDYM\bQ_1,\Q_3\big]_\g +3\big[\bQ_1,\bDYM \Q_3\big]_\g +\big[\DYM\bQ_2,\Q_2\big]_\g.
\end{equation}
These two relations are exact as proven in \eqref{bbQsn} (the first $\cO(3)$ correction appears at spin 5).
In general, the sub$^s$-leading component of the scalar $\nps0$, namely $\np{0}{s},\,s\geq 0$, is now a combination of $\big\{\Q_n\big\}_{n=\min(2,s+1)}^{s+1}$ and $\big\{ \bQ_n\big\}_{n=1}^{s-1}$.
Conversely, this means that $\Q_s,\,s\geq 1$ is a combination of $\big\{\np{0}{n}\big\}_{n=\min(1,s-1)}^{s-1}$ and $\big\{\bnp{0}{n}\big\}_{n=0}^{s-3}$.
For instance,
\begin{equation} \label{Qnps0bnps0}
    \Q_2=-\bDYM^{-1}\np{0}{1}, \qquad \Q_3=\bDYM^{-2}\Big(2\np{0}{2}+\big[\bnp{0}{0},\bDYM^{-1}\np{0}{1}\big]_\g\Big).
\end{equation}

In \autoref{APPQevol}, starting from the EOM \eqref{tQevol} and using the field redefinition \eqref{newQoldQ}, we provide the proof that the equation of motion for the charge aspect $\Q_s$ up to quadratic order in $(\Q,\bQ)$ takes the simplified form, for $s\geq 3$,\footnote{At lower spins we have by construction (since $\Q_s=\tQ_s$ for $s=-1,0,1,2$) $\sfPat_0=\sfPat_1=0$ and $\bDYM\sfPat_2=\sfSD_1$, cf.~\eqref{Q01evol} and \eqref{Q2evol}, which obviously matches with the more general result of \autoref{Sec:HigherSpin}.} 
\begin{equation} \label{Qevol}
    \boxed{\bDYM^{s-1}\sfPat_s\heq\sfSD_{s-1}+\cO(3)}.
\end{equation}
$\sfPat_s:=\pa_u \Q_s-\DYM \Q_{s-1}$ is the usual pattern as defined in \eqref{fundamentalPattern}, \eqref{Edef} or \eqref{scriProjection}, but for the variable $\Q$.
$\heq$ means that we used the leading order EOM, namely that \eqref{newQoldQ} implies that $\pa_u \Q_s=\DYM \Q_{s-1}+\cO(2,\bar 0)+\cO(1,\bar 1)$.
The current $\sfSD_s$ gathers all the interaction terms quadratic in $\Q$. 
It is thus defined by the same criterion as were $\tSD_s$ and $\SD_s$.
From the demonstration in \autoref{APPQevol}, we infer that $\sfSD_s$ has the same functional form as $\tSD_s$, cf.~\eqref{tSD}, with the \emph{formal} replacement of $\tQ$ in $\Q$:
\begin{empheq}[box=\fbox]{align} \label{sfSD}
    \sfSD_s &=\!\sum_{p=0}^{s-1}\bDYM^p\big[ \Q_{-1},\bDYM^{s-p-1}\Q_{s+1}\big]_\g -(2s+1)\big[\Q_0,\bDYM^{s-1}\Q_{s}\big]_\g \\
    &-\!\sum_{p=0}^{s-2}\binom{s}{p+2}\big[\bDYM^{p+1} \Q_{0},\bDYM^{s-p-2}\Q_{s}\big]_\g -\sum_{p=0}^{s-2}\binom{s+1}{p+2}\big[\bDYM^{p+1} \Q_{p+1},\bDYM^{s-p-2}\Q_{s-p-1}\big]_\g. \nn
\end{empheq}
A non-trivial consistency check is to verify that \eqref{sfSD} is equal to the value \eqref{patternGclosed} of $\SD_s$ on $\scri$, i.e. that
\begin{equation} \label{eq:bbG_eval}
    \boxed{\SD_s\big|_{\rho=0}=\sfSD_s}.
\end{equation}
We prove the latter equation in \autoref{app:CurrentMatching}.
This in turn shows that \eqref{Qevol} matches with the general results \eqref{bbQevol}, \eqref{EOMQcompact} and \eqref{gExpFinal}, where $(\ASDK-\ASD)\big|_{\rho=0}=:\sfASDK-\sfASD\heq\cO(3)$.\footnote{As explained in \autoref{sec:SalgebraCharges}, to conclude that $\sfASD_s\mapsto\cO(g^2\bg)\subset\cO(3)$, we have to recursively leverage the fact that $\sfASD_s$ involves $\sfPat_n$ at lower degrees $n\leq s$.
This is thus a partial on-shell statement, cf.~\eqref{gExpFinal}.}
Notice that in the proof of \eqref{Qevol}, we are unable to demonstrate that $\cO(3)$ reduces to $\cO(2,\bar 1)$, which is the essential property allowing us to show the validity of the holomorphic perturbation in $g$.
The latter result is only accessible from the general approach of \autoref{Sec:HigherSpin} and \ref{sec:Perturbative}, cf.~\eqref{gExpFinal}.

\paragraph{Remark:}
All mixed quadratic terms $\tcO(1,\bar 1)$ present in the $\tASD$ current \eqref{tASD} have been reabsorbed by the change of variables $\tQ\to(\Q,\bQ)$ (and the partial on-shell condition $\heq$ described above).
The functional form of the quadratic terms $\tcO(2,\bar 0)$ present in the $\tSD$ current \eqref{tSD} is preserved, since the corrections induced by the field redefinition \eqref{newQoldQ} appear at first as $\cO(2,\bar 1)$ contributions.
To phrase it yet in another way, we have replaced the quadratic interactions in $\tASD$ in terms of higher order nested commutators such that the $\sfASDK$ and $\sfASD$ currents are of cubic and higher orders (see also the comment around \eqref{pauphi0roughly}):
\begin{equation}
    \boxed{\sfASDK-\sfASD\,\heq\,\cO(3)\qquad \textrm{instead of} \qquad \tASD=\tcO(2)}.
\end{equation}

\subsection{Proof of formula \eqref{newQoldQ} \label{app:QtQquadratic}}

From \eqref{bbQrecursion}, we first note that
\begin{align} \label{bbQnslinear}
    \bbQn{s}{n}=\frac{(-1)^n}{n!}\bDYM^n \Q_{n+s}+\cO(2).
\end{align}
Solving for $\bbQn{1}{n}$ neglecting cubic terms leads to the following expression: 
\begin{align}
    \bbQn{1}{n} &=-\frac{1}{n}\bDYM\bbQn{2}{n-1} +\sum_{k=1}^{n-1}\frac{1}{kn} \big[\bbbQn{1}{k-1} ,\bbQn{2}{n-k-1}\big]_\g \nn\\
    &=\frac{(-1)^2}{n(n-1)}\bDYM^2\bbQn{3}{n-2}+ \bDYM\left(\sum_{k=1}^{n-2}\frac{(-1)}{kn(n-1)} \big[\bbbQn{1}{k-1} ,\bbQn{3}{n-k-2}\big]_\g\right) \nn\\
    &+\sum_{k=1}^{n-1}\frac{(-1)^n(n-1)!}{k!n!(n-k-1)!} \big[\DYM^{k-1}\bQ_k ,\bDYM^{n-k-1}\Q_{n-k+1}\big]_\g +\cO(3) \nn\\
    &=\frac{(-1)^3}{n(n-1)(n-2)}\bDYM^3\bbQn{4}{n-3}+ \bDYM^2\left(\sum_{k=1}^{n-3}\frac{(-1)^2}{kn(n-1)(n-2)} \big[\bbbQn{1}{k-1} ,\bbQn{4}{n-k-3}\big]_\g\right) \nn\\
    &+\bDYM\left(\sum_{k=1}^{n-2}\frac{(-1)^n(n-2)!}{k!n!(n-k-2)!} \big[\DYM^{k-1}\bQ_k ,\bDYM^{n-k-2}\Q_{n-k+1}\big]_\g\right) \\
    &+\sum_{k=1}^{n-1}\frac{(-1)^n(n-1)!}{k!n!(n-k-1)!} \big[\DYM^{k-1}\bQ_k ,\bDYM^{n-k-1}\Q_{n-k+1}\big]_\g+\cO(3) \nn\\
    &=\frac{(-1)^n}{n!}\left(\bDYM^n \Q_{n+1}+\sum_{p=0}^{n-2}\sum_{k=1}^{n-p-1}\binom{n-p-1}{k}\bDYM^p\big[\DYM^{k-1}\bQ_k ,\bDYM^{n-k-p-1}\Q_{n-k+1}\big]_\g\right) +\cO(3). \nn
\end{align}
This implies that the higher-spin variables $\tQ_s$ are related to the higher-spin charge aspects $\Q_s$ according to \eqref{newQoldQ}.

\section{Time evolution of $\Q_s$: complementary approach \label{APPQevol}}

In this appendix, we give the demonstration of \eqref{Qevol}.
For convenience, we rewrite \eqref{newQoldQ}:
\begin{equation} \label{newQoldQapp}
    \boxed{\bDYM^s\tQ_{s+1}=\bDYM^s \Q_{s+1}+\sum_{p=0}^{s-2}\sum_{k=1}^{s-p-1}\binom{s-p-1}{k}\bDYM^p\big[\DYM^{k-1}\bQ_k ,\bDYM^{s-k-p-1}\Q_{s-k+1}\big]_\g+ \cO(3)}.
\end{equation}
The goal is to find the EOM for $\Q_s$ starting from the EOM \eqref{tQevol} for $\tQ_s$ and using the field redefinition \eqref{newQoldQapp}.

In the following, we will make use of the relation between $\bDYM^s\DYM\tQ_s$ and $\bDYM^s\DYM \Q_s$.
Using
\begin{align} \label{ethcommutnYM}
\DYM\bDYM^n O_{s}=\bDYM^n \DYM O_{s}-\sum_{k=0}^{n-1}\bDYM^k\big[F_{\bz z}^{(0)},\bDYM^{n-1-k} O_{s}\big]_\g
\end{align}
in the second step, \eqref{newQoldQapp} in the third and \eqref{ethcommutnYM} again in the fourth step, we find that
\begin{align}
    \bDYM^s\DYM\tQ_s &= \bDYM\big(\bDYM^{s-1} \DYM\tQ_s\big) \nn\\
    &=\bDYM\DYM\bDYM^{s-1}\tQ_s +\bDYM\left( \sum_{k=0}^{s-2}\bDYM^k\big[\tQ_0-\tbQ_0, \bDYM^{s-k-2}\tQ_s\big]_\g\right) \nn\\
    &=\bDYM\DYM\bDYM^{s-1}\Q_s+\bDYM\DYM\left( \sum_{p=0}^{s-3}\sum_{k=1}^{s-p-2}\binom{s-p-2}{k}\bDYM^p\big[\DYM^{k-1}\bQ_k ,\bDYM^{s-k-p-2}\Q_{s-k}\big]_\g\right) \nn\\
    &+\bDYM\left( \sum_{k=0}^{s-2}\bDYM^k\big[\tQ_0-\tbQ_0, \bDYM^{s-k-2}\tQ_s\big]_\g\right)+ \cO(3) \nn\\
    &=\bDYM^s\DYM \Q_s -\bDYM\left( \sum_{k=0}^{s-2}\bDYM^k\big[\Q_0-\bQ_0, \bDYM^{s-k-2}\Q_s \big]_\g\right) \label{step23}\\
    &+\bDYM\DYM\left( \sum_{p=0}^{s-3}\sum_{k=1}^{s-p-2}\binom{s-p-2}{k}\bDYM^p\big[\DYM^{k-1}\bQ_k ,\bDYM^{s-k-p-2}\Q_{s-k}\big]_\g\right) \nn\\
    &+\bDYM\left( \sum_{k=0}^{s-2}\bDYM^k\big[\tQ_0-\tbQ_0, \bDYM^{s-k-2}\tQ_s\big]_\g\right) +\cO(3). \nn
\end{align}
Since $\Q_s=\tQ_s$ for $s=-1,0,1,2$ and $\Q_s=\tQ_s+\cO(2)$ for $s\geqslant 3$, we deduce that in the last term of \eqref{step23}, we can turn $\tQ\to \Q$ within the approximation we consider, thus canceling the second term.
Hence,
\begin{equation} \label{newQoldQDYM}
    \boxed{\bDYM^s\DYM\tQ_s=\bDYM^s\DYM \Q_s+\!\sum_{p=0}^{s-3}\sum_{k=1}^{s-p-2}\binom{s-p-2}{k}\bDYM^{p+1}\DYM\big[\DYM^{k-1}\bQ_k ,\bDYM^{s-k-p-2}\Q_{s-k}\big]_\g \!+\cO(3)}.
\end{equation}
In this last step, we also took advantage that $\big[\DYM,\bDYM\big]\Q_n =\cO(2)$ in flat Bondi coordinates, cf.~\eqref{ethcommutnYM}.
Concretely, this means that one can commute $\DYM$ and $\bDYM$ at will if they act onto a commutator of $\Q$'s.

The next step is to rewrite \eqref{tQevol} neglecting $\cO(3)$ terms. 
We find that\footnote{$\sfSD$ has the same functional form as $\tSD$, with the formal replacement $\tQ\to \Q$.}
\begin{align} \label{QnevolTruncated}
    &\quad\bDYM^s\big(\pa_u\tQ_{s+1}\big) =\bDYM^s\DYM\tQ_s+\sfSD_{s} +\sum_{k=0}^{s-2}\binom{s-1}{k+1}\big[\DYM^k\bQ_{k+1},\DYM\bDYM^{s-k-2}\Q_{s-k-1}\big]_\g \\
    &  +\sum_{k=0}^{s-2}\binom{s}{k+2} \big[\bDYM^{k+1}\bQ_0,\bDYM^{s-k-2}\Q_s\big]_\g-\sum_{k=0}^{s-3}\binom{s-1}{k+2}\big[\DYM^{k+1}\bQ_{k+1},\bDYM^{s-k-2}\Q_{s-k-1}\big]_\g +\cO(3). \nn
\end{align}

We are now able to compute the time evolution of the charges $\Q_s$, using successively \eqref{newQoldQapp}, \eqref{QnevolTruncated} and \eqref{newQoldQDYM}, plus the facts that $\big[\pa_u,\DYM\big]\Q_n= \cO(2)$ and $\pa_u \Q_s=\DYM \Q_{s-1}+\cO(2,\bar 0)+\cO(1,\bar 1)$.\footnote{We use $\heq$ to emphasize the use of the latter.}
\begin{align} \label{eomQ}
    \bDYM^s\big(\pa_u \Q_{s+1}\big) &=\pa_u\big(\bDYM^s \Q_{s+1}\big) +\sum_{p=0}^{s-1}\bDYM^p\big[\Q_{-1} ,\bDYM^{s-p-1}\Q_{s+1}\big]_\g \nn\\
    &=\pa_u\left( \bDYM^s\tQ_{s+1}-\sum_{p=0}^{s-2}\sum_{k=1}^{s-p-1}\binom{s-p-1}{k}\bDYM^p\big[\DYM^{k-1}\bQ_k ,\bDYM^{s-k-p-1}\Q_{s-k+1}\big]_\g\right) \nn\\
    &+\sum_{p=0}^{s-1}\bDYM^p\big[\Q_{-1} ,\bDYM^{s-p-1}\Q_{s+1}\big]_\g +\cO(3) \nn\\
    &\heq\bDYM^s\DYM \Q_s+\sum_{p=0}^{s-3}\sum_{k=1}^{s-p-2}\binom{s-p-2}{k}\bDYM^{p+1}\DYM\uline{\big[\DYM^{k-1}\bQ_k ,\bDYM^{s-k-p-2}\Q_{s-k}\big]_\g} \nn\\
    & +\sfSD_{s}+\sum_{k=0}^{s-2}\binom{s}{k+2} \big[\aunderbrace[l1r]{\bDYM^{k+1}\bQ_0,\bDYM^{s-k-2}\Q_s}\big]_\g \nn\\
    &+\sum_{k=0}^{s-2}\binom{s-1}{k+1}\dotuline{\big[\DYM^k\bQ_{k+1},\DYM\bDYM^{s-k-2}\Q_{s-k-1}\big]_\g} \nn\\
    &-\sum_{k=0}^{s-3}\binom{s-1}{k+2}\big[\underbrace{\DYM^{k+1}\bQ_{k+1},\bDYM^{s-k-2}\Q_{s-k-1}}\big]_\g \\
    &-\sum_{p=0}^{s-2}\sum_{k=1}^{s-p-1}\binom{s-p-1}{k}\bDYM^p\uuline{\big[\DYM^{k-1}\bDYM\bQ_{k-1} ,\bDYM^{s-k-p-1}\Q_{s-k+1}\big]_\g} \nn\\
    &-\sum_{p=0}^{s-2}\sum_{k=1}^{s-p-1}\binom{s-p-1}{k}\bDYM^p\dotuline{\big[\DYM^{k-1}\bQ_k ,\bDYM^{s-k-p-1}\DYM \Q_{s-k}\big]_\g} +\cO(3). \nn
\end{align}
The underlined term splits into two:
\begin{align} \label{underline1}
    \uline{~\cdots~}&= \sum_{p=0}^{s-3}\sum_{k=1}^{s-p-2}\binom{s-p-2}{k}\bDYM^{p+1}\uwave{\big[\DYM^k\bQ_k ,\bDYM^{s-k-p-2}\Q_{s-k}\big]_\g} \nn\\
    &+\sum_{p=1}^{s-2}\sum_{k=1}^{s-p-1}\binom{s-p-1}{k}\bDYM^p\dotuline{\big[\DYM^{k-1}\bQ_k ,\bDYM^{s-k-p-1}\DYM \Q_{s-k}\big]_\g},
\end{align}
where in the second term, we changed $p\to p-1$ for convenience.
Gathering the dotted-underlined terms from \eqref{eomQ} and \eqref{underline1}, we get the following:
\begin{align}
    \dotuline{~\,\cdots\,~}&=\sum_{k=0}^{s-2}\binom{s-1}{k+1}\big[\DYM^k\bQ_{k+1} ,\DYM\bDYM^{s-k-2}\Q_{s-k-1}\big]_\g-\sum_{k=1}^{s-1}\binom{s-1}{k}\big[\DYM^{k-1}\bQ_k ,\bDYM^{s-k-1}\DYM \Q_{s-k}\big]_\g \nn\\
    &=0+\cO(3).
\end{align}

We massage the wavy-underlined term by first expanding the total derivative and then extracting the $\ell=0$ contribution:
\begin{align}
    \uwave{~\cdots~}&=\sum_{p=0}^{s-3}\sum_{k=1}^{s-p-2}\sum_{\ell=0}^{p+1}\binom{s-p-2}{k}\binom{p+1}{\ell}\big[\DYM^k\bDYM^\ell\bQ_k ,\bDYM^{s-k-\ell-1}\Q_{s-k}\big]_\g \nn\\
    &=\sum_{p=0}^{s-3}\sum_{k=1}^{s-p-2}\sum_{\ell=1}^{p+1}\binom{s-p-2}{k}\binom{p+1}{\ell}\big[\DYM^k\bDYM^\ell\bQ_k ,\bDYM^{s-k-\ell-1}\Q_{s-k}\big]_\g \nn\\
    &+\sum_{p=0}^{s-3}\sum_{k=1}^{s-p-2}\binom{s-p-2}{k}\big[\DYM^k\bQ_k ,\bDYM^{s-k-1}\Q_{s-k}\big]_\g.
\end{align}
The independence of the commutators from the index $p$ suggests commuting the sums.
Using that
\begin{equation}
    \sum_{p=0}^{s-3}\sum_{k=1}^{s-p-2}\sum_{\ell=1}^{p+1}=\sum_{k=1}^{s-2}\sum_{\ell=1}^{s-k-1}\sum_{p=\ell-1}^{s-k-2} \qquad\textrm{and}\qquad \sum_{p=0}^{s-3}\sum_{k=1}^{s-p-2}=\sum_{k=1}^{s-2}\sum_{p=0}^{s-k-2},
\end{equation}
we get that
\begin{align}
    \uwave{~\cdots~}&=\sum_{k=1}^{s-2}\sum_{\ell=1}^{s-k-1}\big[\DYM^k \bDYM^\ell\bQ_k ,\bDYM^{s-k-\ell-1}\Q_{s-k}\big]_\g \sum_{p=\ell-1}^{s-k-2}\binom{s-p-2}{k}\binom{p+1}{\ell} \nn\\
    &+\sum_{k=1}^{s-2}\big[\DYM^k\bQ_k ,\bDYM^{s-k-1}\Q_{s-k}\big]_\g \sum_{p=0}^{s-k-2}\binom{s-p-2}{k} \nn\\
    &=\sum_{k=1}^{s-2}\sum_{\ell=1}^{s-k-1}\big[\DYM^k \bDYM^\ell\bQ_k ,\bDYM^{s-k-\ell-1}\Q_{s-k}\big]_\g \binom{s-\ell-1}{k}{}_2F_1 \big( -(s-k-\ell-1),\ell+1,\ell+1-s;1\big) \nn\\
    &+\sum_{k=1}^{s-2}\binom{s-1}{k+1}\big[\DYM^k\bQ_k ,\bDYM^{s-k-1}\Q_{s-k}\big]_\g, \label{uwave}
\end{align}
where the hypergeometric function is defined as\footnote{We use the falling factorial convention where $(a)_p=a(a-1)\ldots(a-p+1)$.
Recall that $(a)^{(p)}=(-1)^p(-a)_p$ where $(a)^{(p)}=a(a+1)\ldots(a+p-1)$ is the rising factorial.}
\begin{equation} \label{hypergeo}
    {}_2F_1(-s,b;c;1)=\sum_{p=0}^s(-1)^p\binom{s}{p} \frac{(-b)_p}{(-c)_p}=\frac{(b-c)_s}{(-c)_s}.
\end{equation}
In the last step we used that
\begin{align}
    \sum_{p=\ell-1}^{s-k-2}\binom{s-p-2}{k}\binom{p+1}{\ell} &=\sum_{p=0}^{s-k-\ell-1}\binom{s-p-\ell-1}{k}\binom{p+\ell}{\ell} \\
    &=\sum_{p=0}^{s-k-\ell-1}(-1)^p\binom{s-k-\ell-1}{p}\frac{(s-p-\ell-1)!(p+\ell)!(-1)^p}{k!(s-k-\ell-1)!\ell!} \nn\\
    &=\sum_{p=0}^{s-k-\ell-1}(-1)^p\binom{s-k-\ell-1}{p}\frac{(-\ell-1)_p(s-\ell-1)!}{(s-\ell-1)_p k!(s-k-\ell-1)!} \nn\\
    &=\binom{s-\ell-1}{k}{}_2F_1\big(-(s-k-\ell-1), \ell+1;\ell+1-s;1\big), \nn
\end{align}
together with
\begin{align}
    \sum_{p=0}^{s-k-2}\binom{s-p-2}{k} &= \sum_{p=0}^{s-k-2}(-1)^p\binom{s-k-2}{p}\frac{(s-p-2)!p!(-1)^p}{k!(s-k-2)!} \nn\\
    &=\sum_{p=0}^{s-k-2}(-1)^p\binom{s-k-2}{p}\frac{(s-2)!(-1)_p}{k!(s-k-2)!(s-2)_p} \\
    &=\binom{s-2}{k}\frac{(s-1)_{s-k-2}}{(s-2)_{s-k-2}}=\binom{s-2}{k}\frac{s-1}{k+1}=\binom{s-1}{k+1}. \nn
\end{align}

We apply a similar set of manipulations to the double-underlined term.
\begin{align}
    \uuline{~\cdots~}&=-\sum_{p=0}^{s-2}\sum_{k=1}^{s-p-1}\sum_{\ell=0}^p\binom{s-p-1}{k}\binom{p}{\ell}\big[\DYM^{k-1}\bDYM^{\ell+1} \bQ_{k-1},\bDYM^{s-k-\ell-1}\Q_{s-k+1}\big]_\g \nn\\
    &=-\sum_{p=0}^{s-2}\sum_{k=0}^{s-p-2}\sum_{\ell=1}^{p+1}\binom{s-p-1}{k+1}\binom{p}{\ell-1}\big[\DYM^k\bDYM^\ell\bQ_k,\bDYM^{s-k-\ell-1}\Q_{s-k}\big]_\g \nn\\
    &=-\sum_{p=0}^{s-3}\sum_{k=1}^{s-p-2}\sum_{\ell=1}^{p+1}\binom{s-p-1}{k+1}\binom{p}{\ell-1}\big[\DYM^k\bDYM^\ell\bQ_k,\bDYM^{s-k-\ell-1}\Q_{s-k}\big]_\g \\
    &\quad -\sum_{p=0}^{s-2}\sum_{\ell=1}^{p+1}(s-p-1)\binom{p}{\ell-1}\big[\bDYM^\ell\bQ_0,\bDYM^{s-\ell-1}\Q_s\big]_\g. \nn
\end{align}
Commuting the sums and rearranging the binomial coefficients in terms of hypergeometric functions in a way analogous to the treatment of $\uwave{~\cdots~}$, we find that
\begin{align}
    \uuline{~\cdots~}&= -\sum_{k=1}^{s-2}\sum_{\ell=1}^{s-k-1}\big[\DYM^k \bDYM^\ell\bQ_k ,\bDYM^{s-k-\ell-1}\Q_{s-k}\big]_\g \sum_{p=\ell-1}^{s-k-2}\binom{s-p-1}{k+1}\binom{p}{\ell-1}\nn\\
    &\quad -\sum_{\ell=1}^{s-1}\big[\bDYM^\ell\bQ_0 ,\bDYM^{s-\ell-1}\Q_s\big]_\g\sum_{p=\ell-1}^{s-2} \frac{p!(s-p-1)}{(\ell-1)!(p-\ell+1)!} \nn\\
    &= -\sum_{k=1}^{s-2}\sum_{\ell=1}^{s-k-1}\big[\DYM^k \bDYM^\ell\bQ_k ,\bDYM^{s-k-\ell-1}\Q_{s-k}\big]_\g \binom{s-\ell}{k+1}{}_2F_1 \big( -(s-k-\ell-1),\ell,\ell-s;1\big) \nn\\*
    &\quad -\sum_{\ell=1}^{s-1}\binom{s}{\ell+1}\big[\bDYM^\ell\bQ_0 ,\bDYM^{s-\ell-1}\Q_s\big]_\g \label{uuline}
\end{align}
Comparing the hypergeometric functions in \eqref{uwave} and \eqref{uuline}, we notice that they cancel each other.
Indeed, this follows from the property (cf.~7.3.5.2 in \cite{HyperGmathbook})
\begin{equation}
    \frac{c}{c-a}~{}_2F_1(a,b;c;1)={}_2F_1(a,b+1;c+1;1)
\end{equation}
upon identifying $a=-(s-k-\ell-1)$, $b=\ell$ and $c=\ell-s$.

Hence, the sum of the wavy- and double-underlined terms boils down to
\begin{equation} \label{uwave&uuline}
    \uwave{~\cdots~}+\uuline{~\cdots~}=\sum_{k=0}^{s-3}\binom{s-1}{k+2}\big[\underbrace{\DYM^{k+1} \bQ_{k+1} ,\bDYM^{s-k-2}\Q_{s-k-1}}\big]_\g -\sum_{k=0}^{s-2}\binom{s}{k+2}\big[\aunderbrace[l1r]{\bDYM^{k+1}\bQ_0 ,\bDYM^{s-k-2}\Q_s}\big]_\g,
\end{equation}
where we change $k-1\to k$ and set $\ell-1=k$ in the first and second sum respectively.
Straightforwardly, we see that the underbraced terms cancel between \eqref{eomQ} and \eqref{uwave&uuline}, namely
\begin{equation}
    \underbrace{~\cdots~}=0\quad\qquad\textrm{and} \quad\qquad \aunderbrace[l1r]{~\cdots~}=0.
\end{equation}

Therefore, the equations of motion for the charge aspects $\Q_s$ truncated at quadratic order take the simplified form \eqref{Qevol},\footnote{All the sums in \eqref{eomQ} which are underlined in some way vanish.}
\begin{equation}
    \boxed{\bDYM^s\sfPat_{s+1}\heq\sfSD_s+\cO(3)}.
\end{equation}

\section{Proof of the recursive formulas for the $\SD$, $\ASD$ and $\ASDK$ currents} \label{app:proof_recursive_formulas}

In order to tackle the proof of \eqref{patternGJK}, we start by computing the first few terms in order to derive recursion patterns. Here, the action defined in \eqref{eq:defWhiteBlackActions} is particularly useful since we have $-\pa_\rho\Dbz=-\Dbz\pa_\rho+\bbbQ\blacktriangleright$.

Acting with $-\pa_\rho$ onto \eqref{paRhoPat}, we get that
\begin{align} \label{paRho2Pat}
    \pa_\rho^2\Pat &= -\pa_\rho \big(\Dbz \Pat- \Pair{\bbQ,\bbQ}\big) = \big(\!- \Dbz \pa_\rho + \bbbQ\blacktriangleright\!\big) \Pat + \pa_\rho  \Pair{\bbQ,\bbQ} \nn\\
    &= \Dbz^2 \Pat - \Dbz \Pair{\bbQ,\bbQ} + \bbbQ \blacktriangleright \Pat + \Pair{\pa_\rho\bbQ,\bbQ}+\Pair{\bbQ,\pa_\rho\bbQ} \\
    &= \Dbz^2\Pat-\Dbz\Pair{\bbQ,\bbQ}+ \Dblack(\Dbz\Pat)-\Pair{\Dbz\bbQ,\bbQ}-\Pair{\bbQ,\Dbz\bbQ}, \nn
\end{align}
where we introduced the operator $\Dblack$ which replaces every instance of $\Dbz$ by a new term with $\bbbQ\blacktriangleright$ instead of that particular $\Dbz$.
For example,
\begin{equation} \label{defDblack}
    \Dblack\big(\Dbz\bbQ\vartriangleright\Dbz^2\Pat\big)= (\bbbQ\blacktriangleright\bbQ)\vartriangleright \Dbz^2\Pat+\Dbz\bbQ\vartriangleright(\bbbQ \blacktriangleright\Dbz\Pat)+\Dbz\bbQ\vartriangleright \Dbz(\bbbQ\blacktriangleright\Pat).
\end{equation}
Notice the structure which appears when acting with $-\pa_\rho$ on $\Dbz^n\Pat$:\footnote{We can also write $\Dblack(\Dbz^n\Pat)=\SymProd{\bbbQ \blacktriangleright,\Dbz}_1^n\,\Pat$, where 
\begin{equation} \label{symmetricProduct}
    \big\{\bbbA\blacktriangleright,\Dbz\big\}^k_{\ell}\,\cdot =\sum_{P=k-\ell} \Dbz^{p_0}\big(\bbbA\blacktriangleright \Dbz^{p_1}\big(\bbbA\blacktriangleright\ldots \Dbz^{p_{\ell-1}}\big(\bbbA\blacktriangleright \Dbz^{p_\ell}\cdot\big)\big)\big)
\end{equation}
and $P=\sum_{i=0}^\ell p_i$.
In this expression, $k$ is the total number of $\Dbz$ and $\bbbA\blacktriangleright$ operators, while $\ell$ is the number of $\bbbA\blacktriangleright$.
Such a symmetrized product naturally arises when considering the following product of non-commuting operators:
\begin{equation}
    \big(\Dbz+\bbbA\blacktriangleright\!\big)^k= \sum_{\ell=0}^k \SymProd{\bbbA\blacktriangleright,\Dbz}^k_{\ell}.
\end{equation}}
\begin{equation} \label{paRhoDbznPat}
    -\pa_\rho(\Dbz^n\Pat)=\Dbz^{n+1}\Pat-\uline{\Dbz^n\Pair{\bbQ,\bbQ}}+\dotuline{\Dblack (\Dbz^n\Pat)}.
\end{equation}
In our case, the underlined term always contributes to the current $\SD$ while the dot-underlined one contributes to $\ASD$.
From \eqref{paRho2Pat}, we thus get that
\begin{equation} \label{spin2current}
    \SD_2=\Big(\Dbz\Pair{\bbQ,\bbQ}+ \Pair{\Dbz\bbQ,\bbQ}+\Pair{\bbQ,\Dbz\bbQ}\Big)_1,\qquad \ASD_2=\big(\bbbQ\blacktriangleright\Pat\big)_1, \qquad \ASDK_2=0. 
\end{equation}
The pattern for $\SD_2$, namely
\begin{equation} \label{patternG}
    \boxed{\SD_s( \bbQ, \bbQ)= \Dbz^{s-1} \Pair{\bbQ,\bbQ}_s +\SD_{s-1}(\Dbz\bbQ,\bbQ)+\SD_{s-1}(\bbQ,\Dbz\bbQ)},
\end{equation}
holds for higher degrees $s\geq 1$ as well, as shall become clear in the following.

Deriving \eqref{paRho2Pat} one more time with respect to $\rho$, we find that\footnote{Regardless of the number of $\rho$ derivatives we take, the expressions are always evaluated at degree 1, cf.~\eqref{paRhosPat}. 
Hence, we make a slight abuse of notation in \eqref{paRho3Pat} by using $\SD_2$, although the equation has not yet been evaluated at degree 1.}
\begin{align} \label{paRho3Pat}
    -\pa_\rho^3\Pat &=\Dbz^3\Pat-\uline{\Dbz^2\Pair{\bbQ,\bbQ}}+\Dblack(\Dbz^2\Pat)-\uline{\SD_2(\Dbz\bbQ,\bbQ)}-\uline{\SD_2(\bbQ,\Dbz\bbQ)} \\
    &-\Dblack\SD_2(\bbQ,\bbQ)+\Dz\bbbQ\blacktriangleright \Pat+\bbbQ\blacktriangleright\Dbz\Pat -\bbbQ\blacktriangleright\Pair{\bbQ,\bbQ}. \nn
\end{align}
The underlined terms (once evaluated at degree 1) recombine into $-\SD_3(\bbQ,\bbQ)$ as anticipated.
We see that
\begin{align} \label{spin3currentJ}
    \ASD_3 &=\Big(\Dblack(\Dbz^2\Pat)+\Dz\bbbQ \blacktriangleright \Pat+\bbbQ\blacktriangleright \Dbz\Pat\Big)_1 \\
    &=2\big[\bbbQ_1,\Dbz\Pat_3\big]_\g+\Dbz\big[\bbbQ_1, \Pat_3\big]_\g+\big[\Dz\bbbQ_2,\Pat_2\big]_\g. \nn
\end{align}
Despite the fact that $\ASD_3$ does not yet depend on $\bbQ$, notice already the following relation:
\begin{equation} \label{patternJbis}
    \ASD_3(\bbbQ;\Pat)=\big(\Dblack(\Dbz^2\Pat)\big)_1+ \ASD_2(\Dz\bbbQ;\Pat)+\ASD_2(\bbbQ;\Dbz\Pat).
\end{equation}
From \eqref{paRho3Pat}, we also see that
\begin{align} \label{spin3currentK}
    \ASDK_3(\bbbQ;\bbQ,\bbQ) &=\Big(\Dblack\SD_2(\bbQ,\bbQ)+\bbbQ \blacktriangleright\Pair{\bbQ,\bbQ}\Big)_1 \\
    &=2\big[\bbbQ_1,\Pair{\bbQ,\bbQ}_2\big]_\g+ \Pair{\bbbQ\blacktriangleright\bbQ,\bbQ}_1+ \Pair{\bbQ,\bbbQ\blacktriangleright\bbQ}_1, \nn
\end{align}
where we used \eqref{defDblack} and \eqref{spin2current} to get the second line.

Taking one more derivative of \eqref{paRho3Pat}, we straightforwardly apply the various replacement rules built from \eqref{radialbbQ}, \eqref{paRhoPat}, \eqref{paRhoDbznPat}, \eqref{patternG}, \eqref{defDblack} and \eqref{patternJbis}:
\begin{align} \label{spin4current}
    \pa_\rho^4\Pat_1 &= \Dbz^4\Pat_5-\Dbz^3\Pair{\bbQ,\bbQ}_4+\big(\Dblack(\Dbz^3\Pat)\big)_1-\SD_3(\Dbz\bbQ,\bbQ)-\SD_3(\bbQ,\Dbz\bbQ) \nn\\
    &-\Dblack\SD_3(\bbQ,\bbQ)+\ASD_3(\Dz\bbbQ;\Pat) +\ASD_3(\bbbQ;\Dbz\Pat)+\Dwhite\ASD_3(\bbbQ;\Pat) \\
    &-\ASD_3\big(\bbbQ;\Pair{\bbQ,\bbQ}\big)-\ASDK_3(\Dz \bbbQ;\bbQ,\bbQ)-\ASDK_3(\bbbQ;\Dbz\bbQ,\bbQ)-\ASDK_3(\bbbQ;\bbQ,\Dbz\bbQ), \nn
\end{align}
where $\Dwhite$ is the operator which replaces $\Dz$ by $\bbQ\vartriangleright$ and $\Dbz$ by $\bbbQ\blacktriangleright$, in the same fashion as $\Dblack$ in \eqref{defDblack}.
Notice that $\ASD_4$ now depends on $\bbQ$ too, due to the term $\Dwhite\ASD_3(\bbbQ;\Pat)$.
The recursive pattern for $\ASDK$ is taking shape as well but we need one more derivative to fully extract it.

Deriving \eqref{spin4current}, we finally get that
\begin{align} \label{spin5current}
    -\pa_\rho^5\Pat_1 &= \Dbz^5\Pat_6+\big(\Dblack(\Dbz^4\Pat)\big)_1-\SD_5(\bbQ,\bbQ)-\Dblack\SD_4(\bbQ,\bbQ)+ \ASD_4(\Dbz\bbQ,\bbbQ;\Pat) \nn\\
    &+\ASD_4(\bbQ,\Dz\bbbQ; \Pat)+\ASD_4(\bbQ,\bbbQ;\Dbz\Pat)+ \Dwhite\ASD_4(\bbQ,\bbbQ;\Pat)-\ASD_4\big(\bbQ,\bbbQ;\Pair{\bbQ,\bbQ}\big) \\
    &-\ASDK_4(\Dz \bbbQ;\bbQ,\bbQ)-\ASDK_4(\bbbQ;\Dbz\bbQ,\bbQ)-\ASDK_4(\bbbQ;\bbQ,\Dbz\bbQ) -\Dwhite\ASDK_4(\bbbQ;\bbQ,\bbQ). \nn
\end{align}
From there we extract the recursive pattern for $\ASD_s$ and $\ASDK_s$, $s\geq 2$.
They take the form
\begin{empheq}[box=\fbox]{align} \label{patternJ}
    \ASD_s(\bbQ,\bbbQ;\Pat)&=\big(\Dblack(\Dbz^{s-1}\Pat)\big)_1+\ASD_{s-1}(\Dbz\bbQ,\bbbQ;\Pat)+\ASD_{s-1}(\bbQ,\Dz\bbbQ;\Pat) \\
    & +\ASD_{s-1}(\bbQ,\bbbQ;\Dbz\Pat)+\Dwhite\ASD_{s-1}(\bbQ,\bbbQ;\Pat) \nn
\end{empheq}
and
\begin{empheq}[box=\fbox]{align} \label{patternK}
    \ASDK_s(\bbbQ;\bbQ,\bbQ) &= \ASDK_{s-1}(\Dz \bbbQ;\bbQ,\bbQ)+\ASDK_{s-1}(\bbbQ;\Dbz\bbQ,\bbQ) +\ASDK_{s-1}(\bbbQ;\bbQ,\Dbz\bbQ) \\
    &+\ASD_{s-1}\big(\bbQ,\bbbQ;\Pair{\bbQ,\bbQ}\big) +\Dblack\SD_{s-1}(\bbQ,\bbQ)+\Dwhite\ASDK_{s-1}(\bbbQ;\bbQ,\bbQ). \nn
\end{empheq}

\paragraph{Remark:}
Writing the first few terms of the pattern \eqref{patternG} for small $s$, it is not hard to infer the closed form formula, given by
\begin{equation} \label{patternGclosed}
    \SD_s=\sum_{n=0}^{s-1}\sum_{k=0}^n\binom{n}{k}\Big( \Dbz^{s-1-n}\Pair{\Dbz^k\bbQ,\Dbz^{n-k}\bbQ}\Big)_1.
\end{equation}
Checking the value on $\scri$ of the latter, i.e.~$\SD|_{\rho=0}$, against the computation of $\sfSD$ from Appendix A of \cite{Cresto:2025fbc} is a non-trivial consistency check (cf. the discussion in \autoref{sec:EvolutionTildeQ} and the end of \autoref{app:QtQ}). 
We prove the matching of the two quantities in \autoref{app:CurrentMatching}.

\section{Matching of the currents \label{app:CurrentMatching}}

We evaluate the `bulk' current $\SD_s$ on $\scri$ and check that it matches with the expression \eqref{sfSD} for $\sfSD_s$.
We thus evaluate \eqref{patternGclosed} at $\rho=0$ and use the definitions \eqref{eq:def_pairing_spin} and \eqref{NewChargeAnsatz} of $\Pair{\bbQ,\bbQ}\big|_{\rho=0}$:
\begin{align}
    \SD_s\big|_{\rho=0} &=\sum_{n=0}^{s-1}\sum_{k=0}^n\binom{n}{k}\bDYM^{s-n-1}\Pair{\bDYM^k \Q,\bDYM^{n-k}\Q}_{s-n} \nn\\
    &=\sum_{n=0}^{s-1}\sum_{k=0}^n\binom{n}{k}\bDYM^{s-n-1}\Big(\big[\bDYM^k \Q_{k-1},\bDYM^{n-k} \Q_{s-k+1}\big]_\g-2\big[\bDYM^k \Q_k,\bDYM^{n-k}\Q_{s-k} \big]_\g \nn\\
    &\hspace{8.8cm}+\big[\bDYM^k \Q_{k+1},\bDYM^{n-k}\Q_{s-k-1}\big]_\g\Big) \nn\\
    &=\sum_{n=0}^{s-1}\bDYM^{s-n-1}\Big(\uwave{\big[\Q_{-1},\bDYM^n \Q_{s+1}\big]_\g} -2\uline{\big[\Q_0,\bDYM^n \Q_s\big]_\g} +n\uuline{\big[\bDYM \Q_0,\bDYM^{n-1}\Q_s\big]_\g}\Big) \nn\\*
    &+\sum_{n=2}^{s-1}\sum_{k=2}^n\binom{n}{k}\bDYM^{s-n-1}\dotuline{\big[\bDYM^k \Q_{k-1},\bDYM^{n-k} \Q_{s-k+1}\big]_\g} \\
    &-\sum_{n=1}^{s-1}\sum_{k=1}^n 2\binom{n}{k}\bDYM^{s-n-1}\dotuline{\big[\bDYM^k \Q_k,\bDYM^{n-k} \Q_{s-k}\big]_\g} \nn\\
    &+\sum_{k=0}^{s-2}\sum_{n=k}^{s-1}\binom{n}{k}\bDYM^{s-n-1}\dotuline{\big[\bDYM^k \Q_{k+1},\bDYM^{n-k} \Q_{s-k-1}\big]_\g}+\uline{\big[\bDYM^{s-1}\Q_s,\Q_0\big]_\g}. \nn
\end{align}
In the last step, we extracted from the various sums all the terms involving $\Q_{-1}$ or $\Q_0$.
Setting $s-n-1=p$, we immediately get that
\begin{equation} \label{uwave2}
    \uwave{~\cdots~}=\sum_{p=0}^{s-1}\bDYM^p\big[\Q_{-1},\bDYM^{s-p-1}\Q_{s+1}\big]_\g.
\end{equation}
Concerning the underlined terms, we find that
\begin{align}
    \uline{~\cdots~} &=-\big[\Q_0,\bDYM^{s-1}\Q_s\big]_\g-\sum_{p=0}^{s-1}\sum_{k=0}^p2\binom{p}{k}\big[\bDYM^k \Q_0,\bDYM^{s-k-1}\Q_s\big]_\g \nn\\
    &=-\big[\Q_0,\bDYM^{s-1}\Q_s\big]_\g-\sum_{k=0}^{s-1}2\big[\bDYM^k \Q_0,\bDYM^{s-k-1}\Q_s\big]_\g\sum_{p=k}^{s-1}\binom{p}{k} \\
    &=-(2s+1)\big[\Q_0,\bDYM^{s-1}\Q_s\big]_\g-2\sum_{k=1}^{s-1}\binom{s}{k+1}\big[\bDYM^k \Q_0,\bDYM^{s-k-1}\Q_s\big]_\g. \nn
\end{align}
Next,
\begin{align}
    \uuline{~\cdots~} &=\sum_{p=0}^{s-2}\sum_{k=0}^p(s-p-1)\binom{p}{k}\big[\bDYM^{k+1}\Q_0,\bDYM^{s-k-2}\Q_s\big]_\g=\sum_{k=0}^{s-2}\binom{s}{k+2}\big[\bDYM^{k+1}\Q_0,\bDYM^{s-k-2}\Q_s\big]_\g,
\end{align}
where we used that, cf.~\eqref{hypergeo},
\begin{equation}
    \sum_{p=k}^{s-2}(s-p-1)\binom{p}{k}=\sum_{p=0}^{s-k-2}(-1)^p\binom{s-k-2}{p}\frac{(s-k-1)(-k-1)_p}{(s-k-1)_p}=\binom{s}{k+2}.
\end{equation}
We then easily see that
\begin{equation} \label{uuuline}
    \uline{~\cdots~}+\uuline{~\cdots~}=-(2s+1)\big[\Q_0,\bDYM^{s-1}\Q_s\big]_\g-\sum_{k=1}^{s-1}\binom{s}{k+1}\big[\bDYM^k \Q_0,\bDYM^{s-k-1}\Q_s\big]_\g.
\end{equation}
We still have to deal with the dot-underlined terms, which upon expanding the derivatives take the form
\begin{align}
    \dotuline{\,~\cdots\,~}&=\sum_{n=2}^{s-1}\sum_{k=1}^{n-1}\sum_{\ell=0}^{s-n-1}\binom{n}{k+1}\binom{s-n-1}{\ell}\big[\bDYM^{k+\ell+1} \Q_{k},\bDYM^{s-k-\ell-2} \Q_{s-k}\big]_\g \nn\\
    &-\sum_{n=1}^{s-1}\sum_{k=1}^n\sum_{\ell=0}^{s-n-1} 2\binom{n}{k}\binom{s-n-1}{\ell}\big[\bDYM^{k+\ell} \Q_k,\bDYM^{s-k-\ell-1} \Q_{s-k}\big]_\g \\
    &+\sum_{k=1}^{s-1}\sum_{n=k-1}^{s-1}\sum_{\ell=0}^{s-n-1}\binom{n}{k-1}\binom{s-n-1}{\ell} \big[\bDYM^{k+\ell-1} \Q_{k},\bDYM^{s-k-\ell} \Q_{s-k}\big]_\g. \nn
\end{align}
The three lines have the same structure.
The main point is to notice that the commutators are independent of $n$.
We can thus permute the sums such that the innermost is the sum over $n$, and then evaluate the binomial coefficients.
As an example, let us focus on the last line.
We have to compute
\begin{align}
    \sum_{n=k-1}^{s-1}\sum_{\ell=0}^{s-n-1}\binom{n}{k-1}\binom{s-n-1}{\ell}&=\sum_{n=0}^{s-k} \sum_{\ell=0}^n\binom{s-n-1}{k-1}\binom{n}{\ell} \nn\\
    &=\sum_{\ell=0}^{s-k}\sum_{n=0}^{s-k-\ell}\binom{s-n-\ell-1}{k-1}\binom{n+\ell}{\ell} \\
    &=\sum_{\ell=0}^{s-k}\sum_{n=0}^{s-k-\ell}(-1)^n \binom{s-k-\ell}{n}\frac{(-\ell-1)_n(s-\ell-1)!}{(s-k-\ell)!(k-1)!(s-\ell-1)_n} \nn\\
    &=\sum_{\ell=0}^{s-k}\binom{s-\ell-1}{k-1}\frac{(s)_{s-k-\ell}}{(s-\ell-1)_{s-k-\ell}}=\sum_{\ell=0}^{s-k}\binom{s}{k+\ell}. \nn
\end{align}
Therefore,
\begin{align}
    \dotuline{\,~\cdots\,~}&=\sum_{k=1}^{s-2}\sum_{\ell=0}^{s-k-2}\binom{s}{k+\ell+2}\big[\bDYM^{k+\ell+1} \Q_{k},\bDYM^{s-k-\ell-2} \Q_{s-k}\big]_\g \nn\\
    &-\sum_{k=1}^{s-1}\sum_{\ell=0}^{s-k-1}2\binom{s}{k+\ell+1}\big[\bDYM^{k+\ell} \Q_{k},\bDYM^{s-k-\ell-1} \Q_{s-k}\big]_\g \label{udot}\\
    &+\sum_{k=1}^{s-1}\sum_{\ell=0}^{s-k}\binom{s}{k+\ell} \big[\bDYM^{k+\ell-1} \Q_{k},\bDYM^{s-k-\ell} \Q_{s-k}\big]_\g. \nn
\end{align}
After the change of variable $p=k+\ell$, we obtain that\footnote{In the last line of \eqref{udot}, we need to extract the term $\ell=0$.}
\begin{align}
    \dotuline{\,~\cdots\,~}&=\sum_{p=1}^{s-2}\sum_{k=1}^{p}\binom{s}{p+2}\big[\bDYM^{p+1} \Q_{k},\bDYM^{s-p-2} \Q_{s-k}\big]_\g \nn\\
    &-\sum_{p=1}^{s-1}\sum_{k=1}^{p}2\binom{s}{p+1}\big[\underbrace{\bDYM^{p} \Q_{k},\bDYM^{s-p-1} \Q_{s-k}}\big]_\g \\
    &+\sum_{k=1}^{s-1}\binom{s}{k} \big[\bDYM^{k-1} \Q_{k},\bDYM^{s-k} \Q_{s-k}\big]_\g+\sum_{p=2}^{s} \sum_{k=1}^{p-1}\binom{s}{p}\big[\bDYM^{p-1} \Q_{k},\bDYM^{s-p} \Q_{s-k}\big]_\g. \nn
\end{align}
To emphasize the cancellation, we write the underbraced term as
\begin{equation}
    2\sum_{p=1}^{s-1}\sum_{k=1}^{p}=\sum_{p=1}^{s-1}\sum_{k=1}^{p}+\sum_{p=1}^{s-1}[k=p]+\sum_{p=2}^{s-1}\sum_{k=1}^{p-1}~,
\end{equation}
namely,
\begin{align}
    \underbrace{~\cdots~}&=-\sum_{p=1}^{s-1}\sum_{k=1}^{p}\binom{s}{p+1}\big[\bDYM^{p} \Q_{k},\bDYM^{s-p-1} \Q_{s-k}\big]_\g-\sum_{p=1}^{s-1} \binom{s}{p+1}\big[\bDYM^{p} \Q_{p},\bDYM^{s-p-1} \Q_{s-p}\big]_\g \nn\\
    &\quad -\sum_{p=2}^{s-1}\sum_{k=1}^{p-1}\binom{s}{p+1}\big[\bDYM^{p} \Q_{k},\bDYM^{s-p-1} \Q_{s-k}\big]_\g.
\end{align}
Adjusting the range of the sums, all the double sums cancel each other and the dot-underlined contributions simplify to
\begin{align}
    \dotuline{\,~\cdots\,~}&=-\sum_{p=1}^{s-1} \binom{s}{p+1}\big[\bDYM^{p} \Q_{p},\bDYM^{s-p-1} \Q_{s-p}\big]_\g+\sum_{k=1}^{s-1}\binom{s}{k} \big[\bDYM^{k-1} \Q_{k},\bDYM^{s-k} \Q_{s-k}\big]_\g \nn\\
    &=-\sum_{p=1}^{s-1} \binom{s}{p+1}\big[\bDYM^{p} \Q_{p},\bDYM^{s-p-1} \Q_{s-p}\big]_\g+\sum_{k=1}^{s-1}\binom{s}{k}\bDYM\big[\bDYM^{k-1} \Q_{k},\bDYM^{s-k-1} \Q_{s-k}\big]_\g \nn\\
    &\quad -\sum_{k=1}^{s-1}\binom{s}{k} \big[\bDYM^{k} \Q_{k},\bDYM^{s-k-1} \Q_{s-k}\big]_\g \nn\\
    &=-\sum_{p=1}^{s-1} \binom{s+1}{p+1}\big[\bDYM^{p} \Q_{p},\bDYM^{s-p-1} \Q_{s-p}\big]_\g. \label{udot2}
\end{align}
In the last step we used that
\begin{equation}
    \sum_{k=1}^{s-1}\binom{s}{k}\bDYM\big[\bDYM^{k-1} \Q_{k},\bDYM^{s-k-1} \Q_{s-k}\big]_\g=0,
\end{equation}
since it is equal to its opposite (apparent upon changing $s-k\to k$).
Summing \eqref{uwave2}, \eqref{uuuline} and \eqref{udot2}, we conclude that
\begin{align}
    \SD_s\big|_{\rho=0}&=\uwave{~\cdots~}+ \uline{~\cdots~}+\uuline{~\cdots~}+ \dotuline{\,~\cdots\,~} \nn\\
    &=\sum_{p=0}^{s-1}\bDYM^p\big[\Q_{-1},\bDYM^{s-p-1}\Q_{s+1}\big]_\g-(2s+1)\big[\Q_0,\bDYM^{s-1}\Q_s\big]_\g \\
    &-\sum_{k=1}^{s-1}\binom{s}{k+1}\big[\bDYM^k \Q_0,\bDYM^{s-k-1}\Q_s\big]_\g-\sum_{p=1}^{s-1} \binom{s+1}{p+1}\big[\bDYM^{p} \Q_{p},\bDYM^{s-p-1} \Q_{s-p}\big]_\g, \nn
\end{align}
which indeed matches the expression \eqref{sfSD} for $\sfSD_s$.

\section{Expansion of $\Q$ in $g,\bg$ \label{app:gbgExp}}

To work out the allowed terms in the expansion in $g,\bg$ of $\Q$, first recall that $\pa_u\Q_s=\DYM\Q_{s-1}$ for $s=0,1$. 
Using \eqref{rescaledDYM} and starting from $\Q_{-1}\mapsto g\Q_{-1}=g\Q{-1}{0,\bar 0}$, we deduce that
\begin{equation} \label{bound01}
    \Q_s\mapsto g\sum_{\bq=0}^{s+1}\bg^{\bq}\Q{s}{0,\bq},\qquad s=-1,0,1.
\end{equation}
In what follows, we count the \emph{total} powers of $g$ and $\bg$, i.e.~including the respective factors of $g$ and $\bg$ factored out in the expansion of $\Q$ and $\bQ$ in \eqref{eq:Q_exp_g_bg}.\footnote{The integration constants in $u$ are assumed to respect the bounds in the couplings of the quantities being integrated.
We also leave implicit the kernels of the angular covariant derivatives, cf.~\autoref{sec:holomorphicframe}, assuming that they do not introduce additional powers of the couplings.}

We start by studying the expansion of the NP scalars $\nps0$ and $\bnps0$ in $g,\bg$, and then make contact with $\Q$ and $\bQ$ via the radial equations \eqref{bbQrecursion}. 
We shall prove by induction on $n$ that
\begin{equation} \label{app:boundNP}
    \boxed{\deg_{\mkern1mu\bg}\np{0}{n}\leq n+2,\qquad \deg_{\mkern1mu\bg}\bnp{0}{n}\leq n+1},\qquad n\geq 0.
\end{equation}
For $n=0$, the bounds follow from $\np{0}{0}=\Q_1$ and the complex conjugate of \eqref{bound01}. 
To prove the recursion, suppose that \eqref{app:boundNP} holds up to order $n$. 
Note that under the rescaling \eqref{rescaledDYM}, the action of $\DYM$ on a given quantity increases its degree in $\bg$ by at most 1, whereas the action of $\bDYM$ does not change it. 
Let us then look at the various terms present in the evolution equation for $\np{0}{n+1}$, namely \eqref{phi0n} with $s=n$. 
The term $\bDYM\DYM\np{0}{n}$ is of order at most $n+3$ in $\bg$, and so are the commutators of $\np{0}{n}$ with $\Q_0$ or $\bQ_0$. 
The other quadratic terms satisfy (since $p\leq n-1$)
\begin{align}
    \deg_{\mkern1mu\bg}\big[\bDYM\np{0}{p},\np{0}{n-p-1}\big]_\g &\leq (p+2)+(n-p+1)=n+3, \\
    \deg_{\mkern1mu\bg}\DYM\big[\bnp{0}{p},\np{0}{n-p-1}\big]_\g=\deg_{\mkern1mu\bg}\big[\DYM\bnp{0}{p},\np{0}{n-p-1}\big]_\g &\leq 1+(p+1)+(n-p+1)=n+3, \nn
\end{align}
while for the cubic terms, we have ($k\leq n-2$)
\begin{equation}
    \deg_{\mkern1mu\bg}\big[[\bnp{0}{k},\np{0}{p-1-k}]_\g,\np{0}{n-p-1}\big]_\g
    \leq (k+1)+(p+1-k)+(n-p+1)=n+3.
\end{equation}
In the conjugate of \eqref{phi0n}, the same counting gives a bound of $n+2$ for all the terms sourcing $\pa_u\bnp{0}{n+1}$.
Integrating both equations over $u$ does not affect the degree in $\bg$, therefore \eqref{app:boundNP} holds at order $n+1$ as well.

We now capitalize on \eqref{bbQrecursion}, which we recast as
\begin{equation} \label{app:invBBQrecursion}
    \bDYM\bbQn{s+1}{n}=-(n+1)\bbQn{s}{n+1}+\sum_{k=1}^n\frac{1}{k}\big[\bnp{0}{k-1},\bbQn{s+1}{n-k}\big]_\g,\qquad n\geq 0,
\end{equation}
where we used $\bbbQn{1}{k-1}=\bnp{0}{k-1}$. 
Remarkably, the bounds \eqref{app:boundNP} allow us to infer the following bound at any spin and at any order in the radial expansion:
\begin{equation} \label{app:boundBBQ}
    \boxed{\deg_{\mkern1mu\bg}\bbQn{s}{n}\leq s+n+1},\qquad s\geq 1,\quad n\geq 0.
\end{equation}
Indeed, for $s=1$ we have $\bbQn{1}{n}=\np{0}{n}$, such that \eqref{app:boundBBQ} is an immediate consequence of \eqref{app:boundNP}. 
Suppose that \eqref{app:boundBBQ} holds at spin $s$ for any $n$, we prove it at spin $s+1$ by induction on $n$. 
The first term on the RHS of \eqref{app:invBBQrecursion} is of order at most $s+n+2$ in $\bg$. 
The sum vanishes for $n=0$, and for $n\geq 1$ it only contains coefficients $\bbQn{s+1}{n-k}$ of lower order in the radial expansion. 
Using \eqref{app:boundNP} and the induction hypothesis, we get
\begin{equation}
    \deg_{\mkern1mu\bg}\big[\bnp{0}{k-1},\bbQn{s+1}{n-k}\big]_\g
    \leq k+(s+1+n-k+1)=s+n+2.
\end{equation}
As $\bDYM^{-1}$ is independent of $\bg$, cf.~\eqref{bDYMinverse} and \eqref{rescaledDYM}, solving \eqref{app:invBBQrecursion} for $\bbQn{s+1}{n}$ preserves this bound, thereby proving \eqref{app:boundBBQ}. 
Evaluating the latter at radial order $n=0$, we deduce that
\begin{equation}
    \boxed{\deg_{\mkern1mu\bg}\Q_s\leq s+1},\qquad s\geq -1,
\end{equation}
where the cases $s=-1,0$ were already dealt with above.

On the other hand, the expansion in $g$ behaves differently: as soon as we deal with $\Q_s$ for $s\geq 2$, solving \eqref{app:invBBQrecursion} involves the inverse of $\bDYM$. 
The latter is constructed out of the holomorphic frame $U$, which involves an infinite number of $\bA$, cf.~\autoref{sec:holomorphicframe}, and thus arbitrarily high degree in $g$ after the rescaling $\bA\mapsto g\bA$. 
Hence, as announced in \eqref{eq:Q_exp_g_bg_bis}, the general structure of the expansion is
\bs
\begin{align} \label{gbgExpGeneral}
    \Q_s &\mapsto g\sum_{\bq=0}^{s+1}\bg^{\bq}\Q{s}{0,\bq},\qquad s=-1,0,1, \\
    \Q_s &\mapsto g\sum_{p=0}^\infty\sum_{\bq=0}^{s+1}g^p\bg^{\bq}\Q{s}{p,\bq},\qquad s\geq 2.
\end{align}
\es

\section{Perturbative approach: $p=1,\bq=2$} \label{app:solution_perturbative_2}

In this appendix, we construct $\Q^{(1,\bar 2)}_s$ and $\bQ^{(1,\bar 2)}_s$ for a general spin $s$.
The starting point is the radiative data, given by
\be 
\Q{-1}{0,\bar 0} = -\pa_u \bA , \quad \bQ_{-1}^{(0,\bar 0)} = -\partial_u \cA.
\ee 
Recall that equations \eqref{eq:Q_p_q} and \eqref{eq:bQ_p_q} are solved in ascending spin, starting from $s=0$. 
At any order of perturbation, $\sfPat_{0} = \sfPat_{1} =\bsfPat_{0} = \bsfPat_{1} = 0$.

\paragraph{Solve for $\Q^{(0,\bar 0)},\Q^{(1,\bar 0)}$:} 
Firstly,
\be
\sfPat_s^{(0,\bar 0)}=0 \quad\Rightarrow\quad \Q{s}{0,\bar 0} = \pui\pa_z \Q{s-1}{0,\bar 0}.
\ee
Next, at order $g$,
\be
\sfPat_s^{(1,\bar 0)} = \bD^{-(s-1)}\sfSD_{s-1}^{(0,\bar 0)}, \qquad s\ge2.
\ee
$\sfSD^{(0,\bar 0)}$ is quadratic in the already known  $\Q^{(0,\bar 0)}$ ; $\sfASD$ and $\sfASDK$ vanish because $\bg=0$. Then
\be
\Q{s}{1,\bar 0} = \pui\!\left(\pa_z \Q{s-1}{1,\bar 0}+\sfPat_s^{(1,\bar 0)}
\right).
\ee

\paragraph{Solve for $\bQ^{(0,\bar 0)},\bQ^{(1,\bar 0)}$:}
Equation \eqref{eq:bQ_p_q} clearly gives
\bs
\be
    \bQ_s^{(0,\bar 0)} &= \pui\bD\bQ_{s-1}^{(0,\bar 0)},\\
    \bQ_s^{(1,\bar 0)} &= \pui\!\left(\bD\bQ_{s-1}^{(1,\bar 0)}
    +\big[\bA,\bQ_{s-1}^{(0,\bar 0)}\big]_\g \right).
\ee
\es

\paragraph{Solve for $\Q^{(0,\bar 1)}$ and $\Q^{(1,\bar 1)}$:} 
$\Q^{(0,\bar 1)}$ is the conjugate of $\bQ^{(1,\bar 0)}$, so
\be
\Q_s^{(0,\bar 1)} = \pui\!\left(\pa_z \Q_{s-1}^{(0,\bar 1)} +\big[\cA,\Q_{s-1}^{(0,\bar 0)}\big]_\g \right),
\ee
Moreover,
\be 
\sfPat_s^{(1,\bar 1)} = \bD^{-(s-1)} \left(\sfSD_{s-1}^{(0,\bar 1)} -\sfASD_{s-1}^{(1,\bar 0)} +\sfASDK_{s-1}^{(0,\bar 0)} \right).
\ee
The sources use already known coefficients: $\sfSD^{(0,\bar 1)}$ is bilinear in $\Q^{(0,\bar 0)},\Q^{(0,\bar 1)}$; $\sfASD^{(1,\bar 0)}$ involves $\bQ^{(0,\bar 0)},\Q^{(0,\bar 0)}$ and $\sfPat^{(1,\bar 0)}$; and $\sfASDK^{(0,\bar 0)}$ contains two $\Q^{(0,\bar 0)}$ and one $\bQ^{(0,\bar 0)}$. 
In general, this is a mere matter of plugging the general form \eqref{eq:Q_exp_g_bg} (and \eqref{rescaledDYM}) into the recursive relations \eqref{patternGJK} and extracting the desired order $g^p\bg^q$.
Hence,
\be
\Q_s^{(1,\bar 1)} = \pui\!\left(\pa_z \Q_{s-1}^{(1,\bar 1)} +\big[\cA,\Q_{s-1}^{(1,\bar 0)}\big]_\g +\sfPat_s^{(1,\bar 1)} \right).
\ee

\paragraph{Solve for $\bQ^{(0,\bar 1)}$ and $\bQ^{(1,\bar 1)}$:} 
$\bQ^{(0,\bar 1)}$ is simply the conjugate of $\Q^{(1,\bar 0)}$, that is
\be
    \bQ_s^{(0,\bar 1)} = \pui\!\left(\bD \bQ_{s-1}^{(0,\bar 1)}+\bsfPat_s^{(0,\bar 1)}\right),\qquad \bsfPat_s^{(0,\bar 1)} = \pa_z^{-(s-1)}\overbarT{\sfSD}_{s-1}^{(0,\bar 0)},
\ee
and $\bQ_s^{(1,\bar 1)}$ is the conjugate of $\Q_s^{(1,\bar 1)}$, i.e.
\be
    \bQ_s^{(1,\bar 1)} = \pui\!\left(\bD \bQ_{s-1}^{(1,\bar 1)} +\big[\bA,\bQ_{s-1}^{(0,\bar 1)}\big]_\g +\bsfPat_s^{(1,\bar 1)} \right),
\ee
where
\be 
    \bsfPat_s^{(1,\bar 1)} = \pa_z^{-(s-1)} \left(\overbarT{\sfSD}_{s-1}^{(1,\bar 0)} -\overbarJ{\sfASD}_{s-1}^{(0,\bar 1)} +\overbarT{\sfASDK}_{s-1}^{(0,\bar 0)} \right).
\ee

\paragraph{Solve for $\Q^{(0,\bar 2)}$ and $\Q^{(1,\bar 2)}$:}
Since $\sfPat^{(0,\bar 2)}=0$, 
\be 
\Q^{(0,\bar 2)}_s = \pui\!\left(\pa_z \Q^{(0,\bar 2)}_{s-1} +\big[\cA , \Q_{s-1}^{(0,\bar 1)}\big]_\g\right).
\ee 
Besides,
\be 
 \sfPat^{(1,\bar 2)}_s = \bD^{-(s-1)} \left(\sfSD^{(0,\bar 2)}_{s-1} - \sfASD^{(1,\bar 1)}_{s-1} +\sfASDK^{(0,\bar 1)}_{s-1} \right),
\ee 
where it is easy to check that the currents are expressed in terms of known quantities.
Therefore,
\be 
\Q^{(1,\bar 2)}_s = \pui\!\left(\pa_z \Q^{(1,\bar 2)}_{s-1} +\big[\cA , \Q_{s-1}^{(1,\bar 1)}\big]_\g+ \sfPat^{(1,\bar 2)}_s \right).
\ee

\paragraph{Solve for $\bQ^{(0,\bar 2)}$ and $\bQ^{(1,\bar 2)}$:}
By the previous terms found, we have determined
\be 
\bsfPat^{(0,\bar 2)}_s &= \pa_z^{-(s-1)}\left( \overbarT{\sfSD}^{(0,\bar 1)}_{s-1}-\big\{\adA,\pa_z\big\}^{s-1}_1\bsfPat_s^{(0,\bar 1)}\right), \\
\bsfPat^{(1,\bar 2)}_s &= \pa_z^{-(s-1)} \left(\overbarT{\sfSD}^{(1,\bar 1)}_{s-1} -\overbarJ{\sfASD}^{(0,\bar 2)}_{s-1} +  \overbarT{\sfASDK}^{(0,\bar 1)}_{s-1}-\big\{\adA,\pa_z \big\}^{s-1}_1\bsfPat_s^{(1,\bar 1)} \right),
\ee 
where $\{\cdot\,,\cdot\}$ is defined in \eqref{symmetricProduct}.
The charge aspects $\bQ^{(0,\bar 2)}$ and $\bQ^{(1,\bar 2)}$ follow from \eqref{eq:bQ_p_q}.

\newpage
\addcontentsline{toc}{section}{References}

\bibliographystyle{JHEP}
\bibliography{sources}
\end{document}